\documentclass[journal]{IEEEtran}
\usepackage[T1]{fontenc}
\usepackage{cite}
\usepackage{amsmath,amssymb,amsfonts,amsthm}
\usepackage{bm}
\usepackage{graphicx}
\usepackage{booktabs}
\usepackage{multirow}
\usepackage{algorithm}
\usepackage{algpseudocode}
\usepackage{tikz}
\usetikzlibrary{positioning,arrows.meta,fit,shapes.geometric}
\usepackage{xcolor}
\usepackage{pdfpages}
\usepackage[colorlinks=true,linkcolor=blue!50!black,citecolor=blue!50!black,urlcolor=blue!50!black]{hyperref}
\graphicspath{{figures/}}

\theoremstyle{remark}

\newcommand{\RealNevents}{339{,}043}
\newcommand{\RealRandFrac}{0.128}
\newcommand{\RealRandFracCI}{[0.127, 0.129]}
\newcommand{\RealRandFracML}{0.127}

\newcommand{\RealCqeML}{0.92}
\newcommand{\RealCqeMLse}{0.012}

\newcommand{\RealDAIC}{133}

\newcommand{\SimNevents}{153{,}709}

\newcommand{\SimMLIt}{300}

\newcommand{\SensBase}{0.97}

\newcommand{\SensGammaThree}{0.91}

\newcommand{\SensFoot}{1.09}

\newcommand{\RepNrmseRatioMin}{0.38}

\newcommand{\RepHalfCML}{0.532}

\newcommand{\RepHalfCB}{0.527}

\newcommand{\RepHalfCcovB}{0.70}

\newcommand{\RepWaterNrmseML}{0.875}

\newcommand{\RepWaterNrmseMAP}{0.368}

\newcommand{\RepWaterNrmseB}{0.329}

\newcommand{\RepWaterCML}{0.891}

\newcommand{\RepWaterCB}{0.882}

\newcommand{\RepWaterCcovB}{0.95}

\newcommand{\RepFullCML}{0.990}

\newcommand{\RepFullCB}{0.986}

\newcommand{\RepMixHotCB}{0.863}

\newcommand{\RepMixWarmCrmseML}{0.178}

\newcommand{\RepMixWarmCrmseB}{0.031}

\newcommand{\BgSeventyTwelveNrmseB}{0.453}

\newcommand{\BgSeventyTwelveRfB}{0.498}

\newcommand{\BgGainMin}{-0.2}
\newcommand{\BgGainMax}{0.1}
\newcommand{\BgRatioMin}{0.37}
\newcommand{\BgRatioMax}{0.44}

\newcommand{\DiagRhatMax}{1.017}
\newcommand{\DiagEssMin}{137}

\newcommand{\BudRideal}{2.84}
\newcommand{\BudRang}{1.86}
\newcommand{\BudRkap}{1.49}
\newcommand{\BudRmodel}{1.40}
\newcommand{\BudRfit}{1.41}

\newcommand{\SimRandTrueN}{10{,}760}
\newcommand{\SimRandBayesN}{7{,}496}
\newcommand{\SimRandMLN}{10{,}759}

\newcommand{\SFThirtyTwelveC}{0.897}

\newcommand{\SFThirtyTwelveCML}{0.881}

\newcommand{\SFFiftyTwelveC}{0.910}

\newcommand{\SFFiftyTwelveCML}{0.876}
\newcommand{\SFSeventyTwelveNrmse}{0.503}
\newcommand{\SFSeventyTwelveRf}{0.696}
\newcommand{\SFSeventyTwelveC}{0.917}

\newcommand{\SFSeventyTwoC}{0.911}

\newcommand{\SFSeventyTwentyC}{0.908}

\newcommand{\BgThirtyTwelveCB}{0.809}

\newcommand{\BgFiftyTwelveCB}{0.715}

\newcommand{\BgSeventyTwelveCB}{0.552}
\newcommand{\BgSeventyTwelveCML}{0.870}

\newcommand{\BgThirtyTwoCB}{0.877}

\newcommand{\BgSeventyTwoCB}{0.748}

\newcommand{\EscaleShift}{4.5}

\newcommand{\GfourNrmseML}{0.16}

\newcommand{\GfourNrmseB}{0.14}
\newcommand{\CalEta}{0.875}
\newcommand{\CalEtaCI}{[0.854, 0.896]}

\newcommand{\CalMeas}{1.05}
\newcommand{\CalMeasCI}{[1.02, 1.08]}

\newcommand{\CalMeasRaw}{0.917}
\newcommand{\CalMeasRawCI}{[0.900, 0.933]}

\newcommand{\CalHeldMaxErr}{0.017}

\newcommand{\CalMixExpected}{0.76}
\newcommand{\CalEntOneB}{0.878}

\newcommand{\CalSepOneB}{0.430}

\newcommand{\CalEntTwoB}{0.883}
\newcommand{\CalEntTwoCal}{1.009}

\newcommand{\CalSepTwoB}{0.423}
\newcommand{\CalSepTwoCal}{0.483}

\newcommand{\CalMixB}{0.773}
\newcommand{\CalMixCal}{0.884}

\newcommand{\ClsMeasStd}{1.017}
\newcommand{\ClsMeasStdCI}{[0.988, 1.046]}
\newcommand{\ClsMeasCls}{1.024}
\newcommand{\ClsMeasClsCI}{[0.990, 1.059]}

\newcommand{\ClsMaxErrAgg}{0.017}
\newcommand{\ClsMaxErrStd}{0.017}
\newcommand{\ClsMaxErrCls}{0.020}
\newcommand{\ClsRzRtMeas}{0.66}
\newcommand{\ClsRzRtMeasCI}{[0.60, 0.73]}

\newcommand{\ClsRzRtEta}{0.65}
\newcommand{\ClsRoRoMeas}{0.99}
\newcommand{\ClsRoRtMeas}{0.99}
\newcommand{\ClsRoRoEta}{0.97}
\newcommand{\ClsRoRtEta}{0.98}
\newcommand{\ClsFracRzRtMeas}{21.9}
\newcommand{\ClsFracRzRtGfour}{30.6}
\newcommand{\ClsFracRoRoMeas}{41.3}
\newcommand{\ClsFracRoRoGfour}{26.1}
\newcommand{\ClsOm}{1.02}
\newcommand{\ClsOmCI}{[0.74, 1.36]}

\newcommand{\GfourClsRhatMax}{1.009}

\newcommand{\GfourTauCorrMax}{0.20}
\newcommand{\TfMeasAgg}{1.048}
\newcommand{\TfMeasStd}{1.018}

\newcommand{\CalStabSpread}{0.001}

\newcommand{\FFHalfC}{0.536}

\newcommand{\FFHalfCcov}{9/20}

\newcommand{\FFWaterC}{0.895}

\newcommand{\FFWaterCcov}{15/20}

\newcommand{\FFWaterCrc}{1.31}

\newcommand{\FFFullC}{0.990}

\newcommand{\FFMixHotC}{0.873}

\newcommand{\FFBgSeventyC}{0.930}

\newcommand{\FFBgSeventyCcov}{11/20}

\newcommand{\FFGainMin}{-0.5}
\newcommand{\FFGainMax}{+0.4}

\newcommand{\RandAzText}{modelling the Geant4 random-pair law, a density $\propto1+0.18\cos2\dphi$, raised the Geant4 ML estimates by 2--4\% and lowered the aggregate-calibrated ML coefficient of the measurement from 1.058 to 1.035; Supplementary Section~\Sref{sec:randaz}}
\newcommand{\OffAggOne}{0.990}
\newcommand{\OffAggOneCI}{[0.951, 1.029]}
\newcommand{\OffAggZero}{0.035}
\newcommand{\OffAggZeroCI}{[0.016, 0.062]}

\newcommand{\ThPhiSigScanner}{21}

\newcommand{\ThPhiSigIdeal}{12}

\newcommand{\RealRandFracStd}{0.096}\newcommand{\GRIrf}{9.2\%}

\newcommand{\ThEmTwo}{0.043}
\newcommand{\ThNfive}{18{,}800}
\newcommand{\ThNten}{4{,}700}
\newcommand{\ThKLphi}{0.009}
\newcommand{\ThKLt}{0.47}
\newcommand{\ThKLratio}{53}

\newcommand{\ThSDpost}{0.0083}
\newcommand{\ThSDpred}{0.0126}

\newcommand{\Sref}[1]{\ifcsname S@#1\endcsname\csname S@#1\endcsname\else\textbf{??}\fi}
\expandafter\def\csname S@app:theory\endcsname{S11}
\expandafter\def\csname S@cor:contam\endcsname{S1}
\expandafter\def\csname S@cor:phitime\endcsname{S2}
\expandafter\def\csname S@eq:gphi\endcsname{S4}
\expandafter\def\csname S@eq:identifiedset\endcsname{S9}
\expandafter\def\csname S@eq:kappa\endcsname{S3}
\expandafter\def\csname S@fig:dag\endcsname{S1}
\expandafter\def\csname S@fig:diag\endcsname{S4}
\expandafter\def\csname S@fig:g4\endcsname{S3}
\expandafter\def\csname S@fig:realimg\endcsname{S6}
\expandafter\def\csname S@fig:realtrace\endcsname{S5}
\expandafter\def\csname S@fig:simimg\endcsname{S2}
\expandafter\def\csname S@lem:signed\endcsname{S1}
\expandafter\def\csname S@prop:accept\endcsname{S3}
\expandafter\def\csname S@prop:dilution\endcsname{S2}
\expandafter\def\csname S@prop:emg\endcsname{S1}
\expandafter\def\csname S@prop:gmrf\endcsname{S7}
\expandafter\def\csname S@prop:ident\endcsname{S4}
\expandafter\def\csname S@prop:kl\endcsname{S5}
\expandafter\def\csname S@prop:pcg\endcsname{S8}
\expandafter\def\csname S@prop:transfer\endcsname{S6}
\expandafter\def\csname S@rem:incr\endcsname{S2}
\expandafter\def\csname S@rem:mlem\endcsname{S3}
\expandafter\def\csname S@rem:partial\endcsname{S1}
\expandafter\def\csname S@sec:addres\endcsname{S12}
\expandafter\def\csname S@sec:addsim\endcsname{S5}
\expandafter\def\csname S@sec:classcal\endcsname{S16}
\expandafter\def\csname S@sec:code\endcsname{S8}
\expandafter\def\csname S@sec:extbg\endcsname{S9}
\expandafter\def\csname S@sec:extdisc\endcsname{S19}
\expandafter\def\csname S@sec:ffA\endcsname{S15}
\expandafter\def\csname S@sec:g4detail\endcsname{S13}
\expandafter\def\csname S@sec:gibbs\endcsname{S4}
\expandafter\def\csname S@sec:mcmc\endcsname{S6}
\expandafter\def\csname S@sec:moddetail\endcsname{S10}
\expandafter\def\csname S@sec:offaxis\endcsname{S17}
\expandafter\def\csname S@sec:order\endcsname{S2}
\expandafter\def\csname S@sec:params\endcsname{S1}
\expandafter\def\csname S@sec:randaz\endcsname{S18}
\expandafter\def\csname S@sec:realdetail\endcsname{S14}
\expandafter\def\csname S@sec:related\endcsname{S7}
\expandafter\def\csname S@sec:sim\endcsname{S3}
\expandafter\def\csname S@tab:budget\endcsname{S17}
\expandafter\def\csname S@tab:calstab\endcsname{S24}
\expandafter\def\csname S@tab:class\endcsname{S21}
\expandafter\def\csname S@tab:classcal\endcsname{S22}
\expandafter\def\csname S@tab:contrast\endcsname{S7}
\expandafter\def\csname S@tab:data\endcsname{S13}
\expandafter\def\csname S@tab:delta\endcsname{S5}
\expandafter\def\csname S@tab:ess\endcsname{S9}
\expandafter\def\csname S@tab:ffcov\endcsname{S18}
\expandafter\def\csname S@tab:ffimg\endcsname{S19}
\expandafter\def\csname S@tab:floor\endcsname{S8}
\expandafter\def\csname S@tab:g4\endcsname{S16}
\expandafter\def\csname S@tab:g4class\endcsname{S23}
\expandafter\def\csname S@tab:g4rhat\endcsname{S20}
\expandafter\def\csname S@tab:mlem\endcsname{S4}
\expandafter\def\csname S@tab:offaxis\endcsname{S25}
\expandafter\def\csname S@tab:params\endcsname{S1}
\expandafter\def\csname S@tab:randaz\endcsname{S26}
\expandafter\def\csname S@tab:related\endcsname{S12}
\expandafter\def\csname S@tab:rhat\endcsname{S10}
\expandafter\def\csname S@tab:roi\endcsname{S6}
\expandafter\def\csname S@tab:sens\endcsname{S2}
\expandafter\def\csname S@tab:sim\endcsname{S14}
\expandafter\def\csname S@tab:thin\endcsname{S11}
\expandafter\def\csname S@tab:truth\endcsname{S15}
\expandafter\def\csname S@tab:variants\endcsname{S3}
\expandafter\def\csname S@thm:info\endcsname{S1}

\newcommand{\CQE}{C_{\mathrm{QE}}}
\newcommand{\dphi}{\Delta\phi}
\newcommand{\EMG}{\mathrm{EMG}}

\newcommand{\E}{\mathbb{E}}

\begin{document}

\title{Detector-Aware Bayesian Reconstruction for Quantum-Entanglement PET: Activity Imaging, Polarization Quantification, and Calibration Limits}

\author{Hsin-Hsiung~Huang,~\IEEEmembership{Senior Member,~IEEE},
        Koki~Nakamura,
        Mizuki~Uenomachi,
        and~Kenji~Shimazoe%
\thanks{This work has been submitted to the IEEE for possible publication. Copyright may be transferred without notice, after which this version may no longer be accessible.}%
\thanks{This work did not involve human subjects or animals in its research. (Corresponding authors: Hsin-Hsiung Huang; Kenji Shimazoe.)}%
\thanks{H.-H. Huang is with the Dr.\ Yvette Kanouff School of Data, Mathematical, and Statistical Sciences, University of Central Florida, Orlando, FL 32816, USA (e-mail: Hsin-Hsiung.Huang@ucf.edu).}%
\thanks{K. Nakamura and K. Shimazoe are with the Graduate School of Engineering, The University of Tokyo, Tokyo, Japan (e-mail: nakamura-koki0626@g.ecc.u-tokyo.ac.jp; shimazoe@g.ecc.u-tokyo.ac.jp).}%
\thanks{M. Uenomachi is with the Future Intelligence Visionary Initiative and the Institute of Integrated Research, Institute of Science Tokyo, Japan (e-mail: uenomachi.m.4403@m.isct.ac.jp).}}

\markboth{Preprint submitted to IEEE Transactions on Radiation and Plasma Medical Sciences}%
{Huang \MakeLowercase{\textit{et al.}}: Detector-aware Bayesian reconstruction for quantum-entanglement PET}

\maketitle

\begin{abstract}
Quantum-entanglement PET (QE-PET) exploits polarization correlations between annihilation photons, but detector acceptance, interaction-order ambiguity and backgrounds complicate quantitative inference. We develop a detector-aware hierarchical Bayesian list-mode working likelihood for activity and an effective polarization coefficient, using coincidence timing, the Pryce--Ward azimuthal modulation and a latent Compton order; the coefficient is a parameter of the assumed photon-state and detector models, not a general entanglement measure. In simulations the standard gamma Markov random field prior acts as about twelve pseudo-counts per voxel, inflating activity, absorbing randoms and diluting the coefficient. Held-out likelihood on Poisson-thinned data selected the floor-free member of a prior family, our primary estimator. In 20 replicates per setting its mean true-event allocations were within 1.2\% of truth, and it matched ML for the coefficient at 7\% randoms (\FFHalfC{} and \FFWaterC{} for 0.50 and 0.867; ML \RepHalfCML{} and \RepWaterCML), but overestimated it at high random fractions (\FFBgSeventyC{} at 70\%), over-recovered lesion contrast, and its credible intervals undercovered; the azimuthal mark gave no resolved image gain. On Geant4 data one analyzing-power scale recovered held-out subsets to within \CalHeldMaxErr{} and, in a blind off-axis test, gave \OffAggOne{} and \OffAggZero{} for true 1 and 0. In a measured F-18 acquisition the coefficient differed strongly between ring-pair classes, as in Geant4, whose class mix differs: one aggregate scale gave an above-bound \CalMeas{} \CalMeasCI, and calibration on the measured class composition reduced it to \ClsMeasStd{} \ClsMeasStdCI, a mean still above one. The results define requirements for quantitative QE-PET, class-resolved calibration and calibrated uncertainty.
\end{abstract}


\section{Introduction}
\IEEEPARstart{T}{he} two 511-keV photons from positron annihilation are entangled in polarization. When both photons Compton-scatter, the angle $\dphi$ between the two scattering planes follows the Pryce--Ward distribution~\cite{pryce1947,snyder1948}
\begin{equation}
F(\dphi\mid\theta_A,\theta_B)\propto 1-\CQE\,A(\theta_A)A(\theta_B)\cos 2\dphi ,\label{eq:pw}
\end{equation}
with the modulation factor for 511-keV photons
\begin{equation}
A(\theta)=\frac{\sin^2\theta\,(2-\cos\theta)}{2+(1-\cos\theta)^3}, \label{eq:A}
\end{equation}
where $\CQE=1$ for the ideal annihilation Bell-state model and $1/2$ for an isotropically oriented ensemble of orthogonally polarized separable pairs~\cite{moskal2026roadmap,moskal2026bams}. A measured modulation ratio $R=F(90^\circ)/F(0^\circ)$ is much lower than the ideal 2.85, because the scattering angles spread around $82^\circ$, the crystals blur $\dphi$ and random pairs dilute the modulation; $\CQE$ is what remains after these factors are divided out. In this paper $\CQE$ is an effective, detector-corrected entanglement degree under the Pryce--Ward photon-state model, not a general entanglement measure of the two-photon state~\cite{caradonna2026}. Quantum-entanglement PET (QE-PET) uses this modulation to suppress random and scattered coincidences~\cite{mcnamara2014,watts2021,kim2023,kozuljevic2026}, and measurements of $\CQE$ below one~\cite{moskal2025sciadv} have led to the proposal that it could serve as a tissue biomarker, for example of hypoxia~\cite{moskal2026bams}: assuming that pick-off pairs are separable, predicted values range from 0.784 to 0.890 across materials, with 0.867 for water, and a first-in-human preprint reported $0.79\pm0.21$ in the liver~\cite{moskal2026human}.

Radiotheranostics relies on quantitative imaging for patient selection, treatment planning and dosimetry~\cite{sgouros2020,bodei2022}, and several of its positron emitters are far from ideal for PET: non-pure emitters such as $^{124}$I, $^{86}$Y and $^{89}$Zr emit prompt gammas~\cite{lubberink2011,conti2016}, and post-therapy $^{90}$Y PET works with few true coincidences and a high random fraction~\cite{lhommel2010,carlier2015}. QE information may help to discriminate such backgrounds, but event-by-event discrimination on $\dphi$ alone performs poorly and hard thresholds cost much of the sensitivity~\cite{romanchek2024,bharathi2026}. QE-PET imaging with the GAGG/SiPM Compton-PET systems of the University of Tokyo~\cite{shimazoe2020,uenomachi2021,kim2023,nakamura2026mc} and with the Zagreb demonstrator~\cite{kozuljevic2024,kozuljevic2026} has mostly selected events by a hard window (for example $70^\circ<\dphi<110^\circ$) and reconstructed the survivors by maximum-likelihood expectation maximization (MLEM)~\cite{shepp1982}. Whether such events improve the image depends on the detector, the selection and the randoms correction. Makek \emph{et al.} found that polarization-correlated Compton events had a 12--18\% higher signal-to-random ratio than single-pixel events in the coincidence-time spectrum, and estimated a potential sensitivity gain of up to 10\% from merging the two event classes~\cite{makek2026clinical}. Whether information this weak for a single event becomes useful when aggregated over many events inside a joint statistical reconstruction, and how accurately $\CQE$ can then be recovered under detector-response uncertainty, are the questions of this paper.

We develop a hierarchical Bayesian reconstruction that jointly estimates the activity distribution and effective entanglement degrees from list-mode Compton coincidence data, accounting for the latent interaction order, the detector response, random coincidences and spatial heterogeneity of $\CQE$. It extends likelihood-based reconstructions for positronium lifetime, three-photon and cascade-gamma imaging~\cite{qi2022,huangb2024,huang2025,huang2026tgamma,huang2026cascade}. Our contributions are:
\begin{enumerate}
\item a marked-Poisson list-mode working likelihood~\cite{barrett1997,parra1998} in which every event contributes through its line of response (LOR), a folded exponentially modified Gaussian (EMG) time mark and a Pryce--Ward azimuthal mark, with Klein--Nishina priors on the unknown Compton order, a per-event crystal-size dilution and a hierarchical prior on $\CQE$, so that no $\dphi$ window is needed;
\item an image prior family indexed by a floor exponent, chosen by held-out likelihood on Poisson-thinned data, which substantially reduces a bias of the standard gamma Markov random field (MRF) prior~\cite{dikmen2010} in the activity scale, the random fraction and $\CQE$;
\item theory: identifiability and information of $\CQE$, a count rule, the per-event information of the azimuthal mark and the invariance of a partially collapsed Gibbs sampler~\cite{vandyk2008} with joint moves for the random rate, the timing and the image scale; and
\item replicate simulation studies over entanglement settings, random fractions up to 70\% and timing resolutions of 2--20~ns, a validation and calibration on Geant4 simulations of a 2-h F-18 measurement with entangled and separable photons and known truth, an analysis of how detector classes limit calibration transfer, and an application to that measurement.
\end{enumerate}
Proofs, extended background and the detailed Geant4 and measurement analyses are in the Supplementary Material (Sections~S9--S15).

\section{Scanner and data}
\label{sec:data}
The scanner has three rings of eight flat modules; each module holds $8\times8$ GAGG(Ce) crystals of $2.5\times2.5\times9$~mm$^3$ at 3.2-mm pitch, with crystal centres 42.2~mm from the axis (Supplementary Table~\Sref{tab:data}). A conical vial with 0.317~mL of F-18 solution (2.86~MBq at the start) was placed on the axis, and data were acquired for 2~h. Within each module, two hits in different crystals with each energy $\geq120$~keV, $|\Delta t|\le15$~ns, an energy sum of 459.9--562.1~keV and a scattering angle of 70--121$^\circ$ formed a stage-1 Compton event; two stage-1 events in different modules within $|\Delta t|\le20$~ns formed a QE-PET event, with no $\dphi$ cut. For each of the \RealNevents{} events we use the four crystal positions, the four energies and $|\Delta t|$ between the two scatter hits.

\section{Bayesian hierarchical model}
\label{sec:model}

\subsection{Latent Compton order}
On side $X\in\{A,B\}$ the two hits have energies $E_X^{\mathrm{hi}}\ge E_X^{\mathrm{lo}}$, and either the high-energy hit is the Compton site ($o_X=H$, scattered energy $E'=E^{\mathrm{lo}}$) or the low-energy hit is ($o_X=L$, $E'=E^{\mathrm{hi}}$). With $E_0=E^{\mathrm{hi}}+E^{\mathrm{lo}}$, $\cos\theta_X(o)=1-m_ec^2(1/E'-1/E_0)$, and we use the prior
\begin{equation}
\pi(o_X\mid \bm E_X)\propto \frac{d\sigma_{\mathrm{KN}}}{d\Omega}\big(\theta_X(o)\big)\,\frac{m_ec^2}{E'^2}\,E'^{-\gamma},\label{eq:order}
\end{equation}
the Klein--Nishina cross section~\cite{klein1929} times the Jacobian from solid angle to scattered energy and a photoabsorption term, with $\gamma=9$ for scanner data, chosen on Geant4 simulations with known $\CQE$ (Section~\ref{sec:g4}), and $\gamma=0$ for our simulator. Each event therefore has four ordering combinations $o=(o_A,o_B)$, each fixing the LOR $k_i(o)$, the angles $\theta_A(o),\theta_B(o)$ and $\dphi_i(o)$; the posterior integrates over them.

\subsection{Marked Poisson list-mode likelihood}
Let $\lambda_j$ be the voxel intensity, $P_{kj}$ the path length of LOR $k$ through voxel $j$ and $s_j=\sum_k P_{kj}$ the sensitivity. Random coincidences arrive with total mean $R$ and LOR distribution $q_k\propto c_ac_b$, where $c_a$ is the hit count of crystal $a$. We approximate the selected events by a marked-Poisson model with event factor
\begin{align}
\ell_i=\sum_{o}\pi_i(o)\Big[&f_T(|\Delta t_i|)\,g_T\big(\dphi_i(o)\mid o\big)\textstyle\sum_j P_{k_i(o)j}\lambda_j \nonumber\\
&+ f_R(|\Delta t_i|)\,g_R\big(\dphi_i(o)\big)\,R\,q_{k_i(o)}\Big],\label{eq:lik}
\end{align}
and the list-mode likelihood~\cite{barrett1997,parra1998}
\begin{equation}
p(\mathcal D\mid\bm\lambda,R,\bm\eta)=\exp\Big(-\textstyle\sum_j s_j\lambda_j-R\Big)\prod_{i=1}^{N}\ell_i ,\label{eq:pois}
\end{equation}
with $\bm\eta$ the mark parameters. Because the four orderings are interpretations of the same hits, \eqref{eq:pois} is a working likelihood, and its intervals are conditional on the fixed sensitivity (Supplementary Section~\Sref{sec:moddetail}). Object scatter and prompt gammas are not modelled separately, which is adequate for the small in-air source used here but not for patients.

\emph{Coincidence time.} With Gaussian jitter and exponential time-walk delays of mean $\tau$ on both sides, the signed time difference of a true pair is $\tfrac12\EMG(x)+\tfrac12\EMG(-x)$ (Supplementary Proposition~\Sref{prop:emg}), where $\EMG(x;\sigma,\tau)=\frac{1}{2\tau}\exp\!\big(\frac{\sigma^2}{2\tau^2}-\frac{x}{\tau}\big)\operatorname{erfc}\!\big(\frac{\sigma^2/\tau-x}{\sqrt2\,\sigma}\big)$~\cite{grushka1972,huang2025}. The data give $|\Delta t|\in[0,W]$, $W=20$~ns, so
\begin{equation}
f_T(d)=\frac{\EMG(d)+\EMG(-d)}{\int_{-W}^{W}\EMG(x)\,dx},\qquad f_R(d)=\frac1W .\label{eq:emg}
\end{equation}

\emph{Azimuthal angle.} The finite crystals multiply the modulation by the per-event dilution (Supplementary Proposition~\Sref{prop:dilution})
\begin{equation}
\kappa_i=\E\big[\cos 2(\dphi^{\mathrm{true}}-\dphi_i^{\mathrm{obs}})\big],\label{eq:kappa}
\end{equation}
which we compute by Monte Carlo for each ordering with signed azimuth differences (Supplementary Lemma~\Sref{lem:signed}). With $m_i(o)=\kappa_{io}A(\theta_A(o))A(\theta_B(o))$,
\begin{align}
g_T(\dphi\mid o)&=\frac{\varepsilon_{io}(\dphi)\,[1-C_{c(i)}m_i(o)\cos2\dphi]}{\bar\varepsilon_{io}\,[1-C_{c(i)}m_i(o)\rho_{io}]},\nonumber\\
g_R(\dphi)&=\frac{\varepsilon_{io}(\dphi)}{\bar\varepsilon_{io}},\label{eq:gphi}
\end{align}
where $\varepsilon_{io}$ is the acceptance, $\rho_{io}$ its $\cos2\dphi$ moment and $c(i)$ the ring-pair class of the event. For our simulator, $\rho_{io}$ is computed per event and side by a single-side Monte Carlo, and an analyzing-power scale $\eta_c$ per ring-pair class, fitted on independent data sets with $\CQE=0$, corrects the dilution; for scanner data we set $\rho_{io}=0$ and absorb the acceptance into a Geant4 calibration (Section~\ref{sec:g4}). Supplementary Section~\Sref{sec:moddetail} gives the details and the checks against simulation truth. Two approximations matter for what~\eqref{eq:pois}--\eqref{eq:gphi} and Algorithm~1 implement: dropping the acceptance factor outside the modulation ratio is exact only when all orderings share a common acceptance reference, and the path-length sensitivity $s_j$ is not a fully normalized response for selected hit pairs. The likelihood is therefore a working likelihood; its physical intensity scale and the scale of $\CQE$ are not validated by the derivations and must be calibrated.

\subsection{Priors and hierarchy}
\emph{Image.} For each edge $e=(a,b)$ of the 6-neighbour voxel graph we introduce $w_e>0$ and set
\begin{multline}
p(\bm\lambda,\bm w)\propto\prod_j\lambda_j^{(\delta/2+\nu)d_j+a_0-1}e^{-\epsilon\lambda_j}\\
\times\prod_e w_e^{-\delta-1}\exp\!\Big(-\frac{\lambda_a+\lambda_b}{w_e}\Big),\label{eq:gmrf}
\end{multline}
where $d_j$ is the number of neighbours of voxel $j$, $\delta>0$ the strength of the edge penalty, $\nu\ge0$ a floor exponent and $a_0,\epsilon$ small constants. Integrating out $\bm w$ (Supplementary Proposition~\Sref{prop:gmrf}) gives
\begin{equation}
p(\bm\lambda)\propto\prod_j\lambda_j^{\nu d_j+a_0-1}e^{-\epsilon\lambda_j}\prod_e\{2\cosh(u_e/2)\}^{-\delta},\label{eq:floor}
\end{equation}
with $u_e=\log(\lambda_a/\lambda_b)$: a penalty on the log-ratio of neighbouring voxels, quadratic near zero and linear for large jumps, times a voxel factor $\lambda_j^{\nu d_j}$ that acts like $\nu d_j$ pseudo-counts. The gamma-MRF prior of Dikmen and Cemgil~\cite{dikmen2010} is the member $\nu=\delta/2$; we call it the standard prior and use $\delta=4$. The member $\nu=0$ is floor-free. For every $\nu$ the full conditionals stay Gamma and inverse-Gamma, so the sampler is unchanged.

\emph{Entanglement degree.} For ring-pair classes $c=1,\dots,6$,
\begin{align}
\operatorname{logit}C_c&\sim\mathcal N(\operatorname{logit}\CQE,\omega^2),\nonumber\\
\CQE&\sim\mathrm{Beta}(8.67,1.33),\qquad \omega\sim\mathcal N^+(0,0.3^2).\label{eq:Cprior}
\end{align}
The Beta prior has mean 0.867, the hypothetical value for water when pick-off annihilations are assumed separable~\cite{moskal2026bams}, and standard deviation 0.10; we report the event-weighted degree $\bar C_{\mathrm{QE}}=\sum_c n_cC_c/\sum_cn_c$. When regions $r=1,\dots,G$ of a given segmentation may differ in entanglement, a true event from voxel $j$ instead has degree $C_{r(j)}$, with the same hierarchy over regions. The timing parameters have log-normal priors centred on the measured 12.1-ns resolution, and $R\sim\mathrm{Gamma}(0.5,10^{-9})$ (Supplementary Fig.~\Sref{fig:dag}).

\subsection{What the azimuthal mark can and cannot do}
A true event with effective modulation $m$ carries leading-order Fisher information $m^2/2$ about $\CQE$ (Supplementary Theorem~\Sref{thm:info}), so a precision $\sigma_C$ needs
\begin{equation}
N_T\approx \frac{2}{\sigma_C^2\,\E m^2}\label{eq:countrule}
\end{equation}
true events. On the measured data $\E m^2=\ThEmTwo$, so $\sigma_C=0.05$ needs about \ThNfive{} true events, for a whole image or for each region of a $\CQE$ map. The information that $\dphi$ carries about whether a single event is true or random is only $\CQE^2m^2/4$ nats (Supplementary Proposition~\Sref{prop:kl}), \ThKLphi{} nats on these data, against \ThKLt{} nats from the time mark. The azimuthal mark can thus be weak for classifying events yet informative about the ensemble coefficient.

\subsection{Posterior computation}
We augment each event with its latent origin $z_i\in\{\mathrm{random}\}\cup\{(o,j)\}$~\cite{tanner1987}. Because the event labels carry most of the information about the scalar parameters, Algorithm~\ref{alg:gibbs} updates $(C_c,\CQE,\omega,\sigma,\tau)$ by Metropolis steps with $\bm z$ integrated out, then draws $\bm z$ and the conjugate image, edge and randoms blocks, with joint moves along the slow direction of the hierarchy. Two further Metropolis moves on the same collapsed target update $(\sigma,\tau,R)$ together with a common scale of the image and its edge auxiliaries, and exchange random pairs with the activity of a fixed low-activity region (outside the object); without them the random rate and the timing parameters mixed slowly. The sampler leaves the full posterior invariant (Supplementary Proposition~\Sref{prop:pcg}); invariance does not imply convergence in a given run, which we check with four chains from dispersed image and scalar starts. The Geant4 and measured fits use 1200 iterations per chain after 10 maximum-likelihood initializing iterations, discarding 400; the replicate studies use 250 and 100.

\begin{algorithm}[!t]
\caption{Partially collapsed Gibbs sampler}\label{alg:gibbs}
\begin{algorithmic}[1]
\For{iteration $t=1,\dots,T$}
\State $V_{io}\gets\sum_jP_{k_i(o)j}\lambda_j$ for every event and ordering
\State Target with $\bm z$ integrated out: $\tilde\pi=\prod_i\big[f_T\sum_o\pi_i(o)h_i(o)V_{io}+Rf_R\bar q_i\big]\,e^{-\sum_js_j\lambda_j-R}\,p(\bm\lambda,\bm w)\,p(R,\sigma,\tau,\bm C,\omega)$, $h_i(o)=\frac{1-C_{c(i)}m_i(o)\cos2\dphi_i(o)}{1-C_{c(i)}m_i(o)\rho_{io}}$, $\bar q_i=\sum_o\pi_i(o)q_{k_i(o)}$
\State Metropolis updates of $(\sigma,\tau)$, each $C_c$, $\CQE$ and $\omega$, and the hierarchy's joint moves: symmetric proposals on the log or logit scale, accepted with probability $\min\{1,\tilde\pi'\mathcal J'/(\tilde\pi\mathcal J)\}$, $\mathcal J$ the Jacobian of that scale
\State Joint moves on $\tilde\pi$ with the same rule: $(\log\sigma,\log\tau,\log R,\log c)$ with $\bm\lambda\to c\bm\lambda$, $\bm w\to c\bm w$ (Jacobian $c^{J+|E|}$), and $(\log R,\log c_M)$ with $\lambda_j\to c_M\lambda_j$ on a fixed low-activity mask $M$ and $w_e\to c_Mw_e$ on edges inside it; proposal covariances adapted in burn-in only
\State Draw $z_i$: $\Pr(z_i{=}(o,j))\propto\pi_i(o)h_i(o)f_TP_{k_i(o)j}\lambda_j$, $\Pr(z_i{=}\mathrm{rand})\propto R f_R\bar q_i$
\State $\lambda_j\sim\mathrm{Gamma}\big((\delta/2+\nu)d_j+a_0+n_j,\ s_j+\epsilon+\sum_{e\ni j}w_e^{-1}\big)$
\State $w_e\sim\mathrm{Inv\text{-}Gamma}(\delta,\lambda_a+\lambda_b)$; $R\sim\mathrm{Gamma}(0.5+n_R,1+10^{-9})$
\EndFor
\end{algorithmic}
\end{algorithm}

\subsection{Choosing the floor exponent}\label{sec:cv}
We do not estimate the floor exponent jointly with the image, because its normalizing constant is intractable in the implemented approach; we choose it by cross-validation. Independent thinning of a Poisson process gives independent Poisson processes~\cite{kingman1993}: assigning each event to one of two halves with probability $1/2$ gives two independent realizations with intensities $\bm\lambda/2$ and $R/2$. For each candidate $\nu$ we fit one half, with $\delta$ and $\nu$ halved (a regularization-scaling convention: thinning halves the data but not the prior), score the other half by~\eqref{eq:pois} at the posterior means, swap the halves and add the scores~\cite{leiner2025,neufeld2024}. The score rewards a fit that predicts where and when new events fall, including how many are random pairs.

\subsection{Comparison methods}\label{sec:compare}
To hold the likelihood fixed, the main comparator is the maximum-likelihood (ML) estimate under exactly~\eqref{eq:pois}, computed by an expectation--conditional-maximization algorithm~\cite{dempster1977} without early stopping (\SimMLIt{} iterations). \emph{Penalized ML} adds the log of the standard prior (joint MAP of $\bm\lambda$ and $\bm w$)~\cite{qi2006,wang2012}; \emph{Bayes (no $\dphi$)} switches the azimuthal mark off ($m_i\equiv0$); and, for mixed populations, \emph{Bayes (no pooling)} replaces the hierarchy by independent Beta priors. Conventional list-mode MLEM with a $\dphi$ window~\cite{kim2023,kozuljevic2026} uses different data and is reported only as a reference (Supplementary Table~S4). The image grid is $25\times25\times31$ voxels of 1.6~mm (Supplementary Section~\Sref{sec:moddetail}).

\section{Simulation study}
\label{sec:sim}
\subsection{Design}
An event-level simulator of the same geometry (Supplementary Section~S3) drew emission points from a phantom with a uniform background cylinder (radius 12~mm, relative activity 1), a hot rod (radius 3~mm, total 4) and a warm rod (radius 2~mm, total 2.5), drew Klein--Nishina Compton angles and their azimuthal difference from~\eqref{eq:pw}, pixelated the hits, blurred the energies and applied the measured selection, with Gaussian plus time-walk timing and a 7\% random fraction. \emph{Study~A} varies the entanglement: 20 data sets of about 150{,}000 events in each of four settings, $\CQE=0.50$, 0.867 and 1.00 for the whole phantom and a mixed population (background 0.867, hot rod 0.79, warm rod 0.890) with the segmentation given. \emph{Study~B} varies the random fraction (30\%, 50\% and 70\%, 20 replicates each) at $\CQE=0.867$ with about the same total number of events, the regime of non-pure positron emitters. \emph{Study~C} crosses the timing resolution (2 and 20~ns FWHM) with 30\% and 70\% randoms (10 replicates each). Every data set was reconstructed by all comparators; the first data set of study A at $\CQE=0.867$ is the main data set (\SimNevents{} events). Images are compared after one least-squares calibration per setting and method, shared by its replicates (also for the floor-free study A), as normalized RMSE (NRMSE) inside the phantom cylinder, hot-rod contrast recovery (CRC) and background coefficient of variation (CoV); the contribution of the azimuthal mark is the paired relative gain $G_{\mathrm{QE}}=1-\mathrm{NRMSE}_{\mathrm{Bayes}}/\mathrm{NRMSE}_{\mathrm{Bayes,\,no}\,\dphi}$ (Supplementary Section~\Sref{sec:moddetail}).

\subsection{Results}
\begin{figure*}[!t]
\centering
\includegraphics[width=0.80\textwidth]{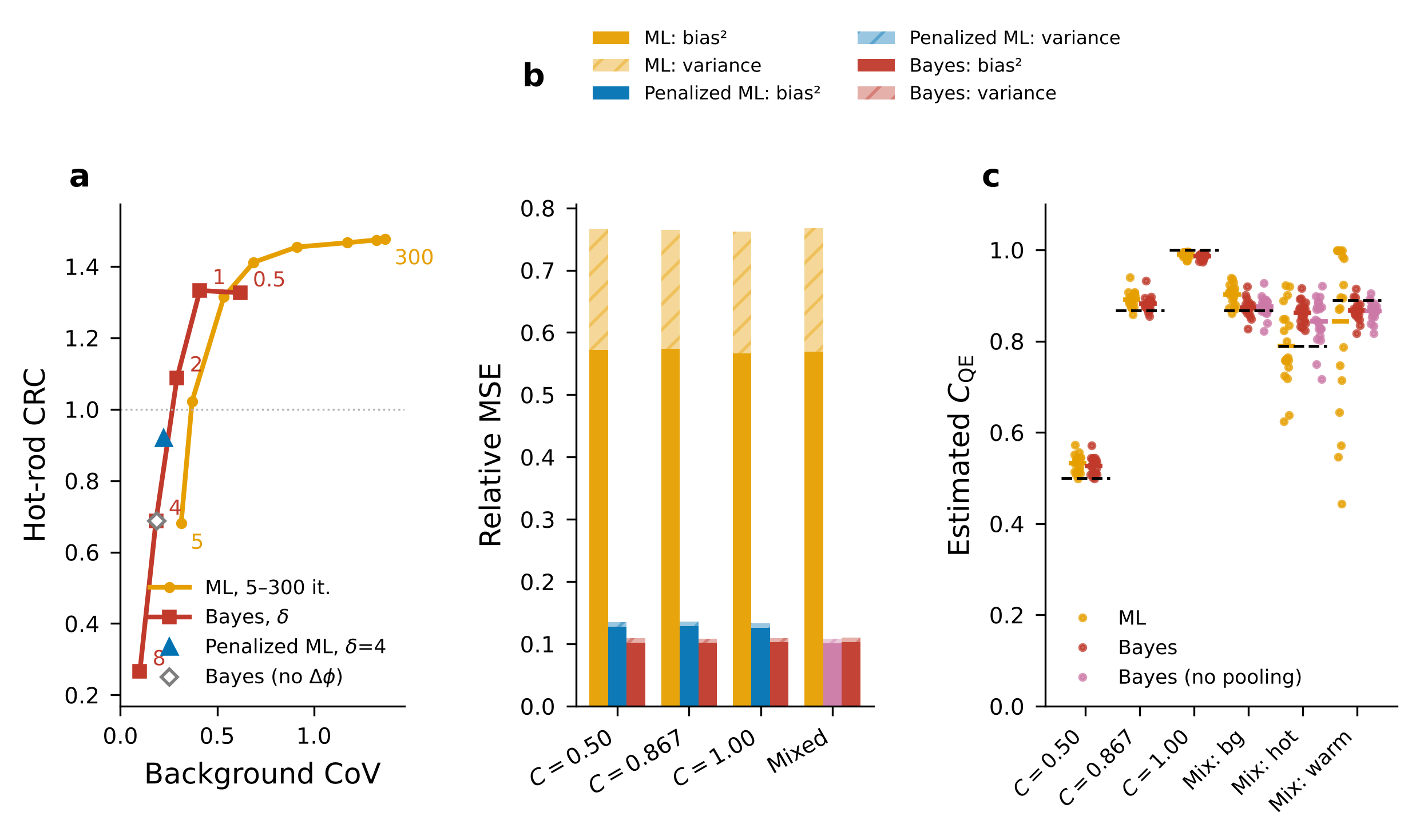}
\caption{Simulation. (a) Main data set ($\CQE=0.867$): hot-rod contrast recovery against background coefficient of variation along the ML iteration path (5--\SimMLIt{} iterations), for the posterior mean at $\delta=0.5$--8 (labels), for penalized ML and for the posterior mean without the $\dphi$ mark. (b) Study A: image MSE inside the phantom cylinder relative to the squared mean activity, split into squared bias (solid) and variance (hatched). (c) $\CQE$ estimates of each replicate (points) and their mean (short bars); dashed: true values. Mixed setting: background (bg, 0.867), hot rod (0.79) and warm rod (0.890).}
\label{fig:simcqe}
\end{figure*}

\emph{Study A, standard prior (diagnostic comparison).} Run to convergence, ML traded contrast for noise (Fig.~\ref{fig:simcqe}a); over the replicates the posterior mean had \RepNrmseRatioMin{} times the image RMSE of ML in every setting (\RepWaterNrmseB{} against \RepWaterNrmseML{} at $\CQE=0.867$) and penalized ML \RepWaterNrmseMAP, mostly through a lower variance (Fig.~\ref{fig:simcqe}b; Supplementary Table~\Sref{tab:sim} and Fig.~\Sref{fig:simimg}). Switching off the azimuthal mark left the image unchanged. The posterior means of $\CQE$ averaged \RepHalfCB, \RepWaterCB{} and \RepFullCB{} for true degrees 0.50, 0.867 and 1.00 (ML \RepHalfCML, \RepWaterCML{} and \RepFullCML; Fig.~\ref{fig:simcqe}c), with standard deviations of about 0.02; the 95\% credible intervals covered the truth in \RepHalfCcovB{} and \RepWaterCcovB{} of the replicates at 0.50 and 0.867. These results required two corrections of the model as first specified: an acceptance moment computed per event, and the class scales $\eta_c$ (Supplementary Section~\Sref{sec:addres}). In the mixed population the hierarchy lowered the RMSE of the small warm rod from \RepMixWarmCrmseML{} (ML) to \RepMixWarmCrmseB{} but pulled the hot rod toward the common degree (\RepMixHotCB{} for a true 0.79).

The standard prior has a cost that calibrated figures of merit hide. Its voxel factor acts like $\nu d_j=12$ pseudo-counts in each of the 19{,}375 voxels, against about eight events per voxel, so the posterior mean predicted 2.59 times as many true events as the data contained (penalized ML 2.06, ML 1.00), and random pairs whose LORs cross the field of view were explained as true events (\SimRandBayesN{} expected random pairs against \SimRandTrueN{} true ones; ML \SimRandMLN).

\begin{figure*}[!t]
\centering
\includegraphics[width=0.78\textwidth]{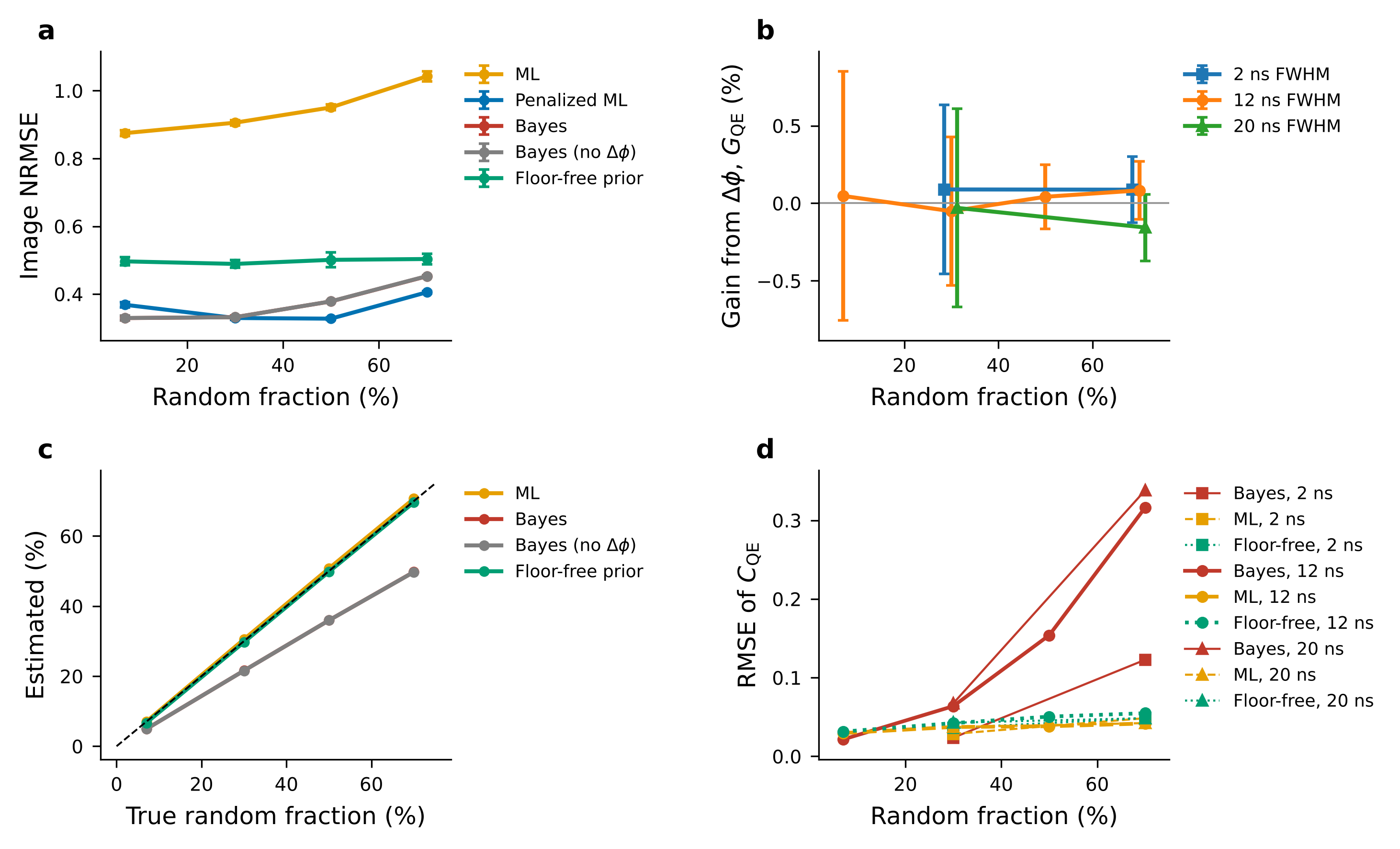}
\caption{Studies B and C ($\CQE=0.867$; 20 replicates per condition in study B and at 7\% randoms, 10 in study C). (a) Image NRMSE against the random fraction (12-ns timing), with the standard deviation over replicates. (b) Paired gain $G_{\mathrm{QE}}$ of the azimuthal mark on the image with its 95\% interval. (c) Estimated against true random fraction. (d) RMSE of $\CQE$ over replicates for ML, Bayes with the standard image prior and Bayes with the floor-free prior ($\nu=0$, $\delta=8$), for each timing resolution.}
\label{fig:bg}
\end{figure*}

\emph{Studies B and C.} With 30--70\% randoms (Table~\ref{tab:bg}, Fig.~\ref{fig:bg}) the posterior mean kept \BgRatioMin--\BgRatioMax{} times the image error of ML, but from 50\% on penalized ML had the lower error. The azimuthal mark did not resolve an image-error improvement in any condition: $G_{\mathrm{QE}}$ stayed between \BgGainMin\% and \BgGainMax\%, with intervals that include zero. ML recovered the random fraction and $\CQE$ (\BgSeventyTwelveCML{} at 70\% randoms), but the standard prior attributed only \BgSeventyTwelveRfB{} of the events to random pairs at 70\% and diluted $\CQE$ to \BgThirtyTwelveCB, \BgFiftyTwelveCB{} and \BgSeventyTwelveCB{} at 30, 50 and 70\%, as its posterior predicted 3.19, 4.18 and 6.52 times the true events. The floor-free prior ($\nu=0$, $\delta=8$) predicted 1.01--1.03 times the true events, recovered the random fraction (\SFSeventyTwelveRf{} at 70\%) but overestimated $\CQE$ (\SFThirtyTwelveC, \SFFiftyTwelveC{} and \SFSeventyTwelveC, against \SFThirtyTwelveCML, \SFFiftyTwelveCML{} and \BgSeventyTwelveCML{} for ML). Its images had a higher error than those of the standard prior (NRMSE \SFSeventyTwelveNrmse{} against \BgSeventyTwelveNrmseB{} at 70\%), though less than half that of ML, because the standard prior's lower error is bought by flattening: its hot-rod CRC fell from 0.70 at 7\% to 0.12 at 70\% randoms, whereas the floor-free prior kept 1.21--1.33 in every condition (ML 1.50--1.60; Table~\ref{tab:bg}), with a background CoV of 0.30--0.38. Better timing reduced the bias of the standard prior (2~ns: \BgThirtyTwoCB{} and \BgSeventyTwoCB{} at 30 and 70\%), whereas the floor-free prior overestimated $\CQE$ by about 0.04 at both resolutions (\SFSeventyTwoC{} and \SFSeventyTwentyC{} at 70\%).

\emph{Choice of the floor exponent.} The cross-validation of Section~\ref{sec:cv}, run on the first data set at 7, 30 and 70\% randoms, chose $\nu=0$ in every case by wide margins (Supplementary Table~S8): at 70\% randoms the summed held-out log-likelihood fell steadily with $\nu$, by $2.2\times10^3$ at $\nu=0.05$, $3.3\times10^4$ at 0.5 and $1.6\times10^5$ for the standard prior, and the choice held when the score was conditioned on the number of held-out events. Intermediate floors trade the two errors: $\nu=0.5$ lowered the NRMSE at 70\% randoms from 0.466 to 0.328, below penalized ML, but lowered the CRC from 1.09 to 0.56 and $\CQE$ from 0.940 to 0.699. The held-out score scores the whole predicted intensity, including its split into true and random pairs, whereas the calibrated NRMSE scores only the shape of the image. For the edge exponent, the score preferred the weakest smoothing tested ($\delta=2$), whereas the NRMSE preferred stronger smoothing, so the held-out likelihood settles the floor but not the resolution--noise trade-off (Supplementary Table~S8). We therefore recommend the floor-free prior with $\delta$ set by the image-quality aim, and the standard prior only as a display smoother.

\emph{The floor-free method in study A.} Refitted with the floor-free prior and the joint moves (Supplementary Section~\Sref{sec:ffA}), the 20 replicates per setting gave posterior means of $\CQE$ of \FFHalfC, \FFWaterC{} and \FFFullC{} for 0.50, 0.867 and 1, as ML did (\RepHalfCML{} and \RepWaterCML), so the upward bias of about 0.03 at low $\CQE$ comes from the working likelihood, not the prior; at 70\% randoms the floor-free posterior read \FFBgSeventyC{} against \BgSeventyTwelveCML{} for ML. In the mixed population the hot rod read \FFMixHotC{} against 0.79, pooled towards the background. The 95\% credible intervals for $\CQE$, about 0.07 wide, covered the truth in \FFHalfCcov, \FFWaterCcov{} and \FFBgSeventyCcov{} replicates (equal-tailed intervals under the continuous prior exclude the endpoint $\CQE=1$), and those for the ROI contrasts in at most 4 of 20, because the image over-recovers the hot rod (CRC \FFWaterCrc) and underestimates the warm rod. These intervals are thus dispersions under the working model, not calibrated uncertainties. The posterior mean number of events allocated to true pairs was within 1.2\% of the true number, and the azimuthal mark changed the image NRMSE by \FFGainMin{} to \FFGainMax\%, with intervals that include zero.

\begin{table*}[!t]
\caption{Studies A--C ($\CQE=0.867$): image NRMSE, hot-rod contrast recovery coefficient (CRC; truth 1), estimated over true random fraction and RMSE of $\CQE$ for ML, penalized ML, Bayes with the standard image prior (Standard) and Bayes with the floor-free prior (Floor-free; $\nu=0$, $\delta=8$), and the paired gain $G_{\mathrm{QE}}$ of the $\dphi$ mark on the Bayes image with its 95\% interval over replicates}
\label{tab:bg}
\centering
\scriptsize
\setlength{\tabcolsep}{2.6pt}
\begin{tabular}{@{}cccccccccccccccccc@{}}
\toprule
 & & & \multicolumn{4}{c}{Image NRMSE} & \multicolumn{4}{c}{Hot-rod CRC} & \multicolumn{3}{c}{Random fraction / true} & \multicolumn{3}{c}{RMSE of $\CQE$} & \\
\cmidrule(lr){4-7}\cmidrule(lr){8-11}\cmidrule(lr){12-14}\cmidrule(lr){15-17}
Randoms & FWHM & $n$ & ML & Pen.\ ML & Standard & Floor-free & ML & Pen.\ ML & Standard & Floor-free & ML & Standard & Floor-free & ML & Standard & Floor-free & $G_{\mathrm{QE}}$ (\%)\\
\midrule
7\% & 12 ns & 20 & 0.875 & 0.368 & 0.329 & 0.496 & 1.51 & 0.94 & 0.70 & 1.32 & 1.00 & 0.70 & 0.95 & 0.030 & 0.021 & 0.031 & +0.0 [-0.8, +0.9]\\
30\% & 12 ns & 20 & 0.906 & 0.329 & 0.332 & 0.489 & 1.54 & 0.75 & 0.49 & 1.30 & 1.02 & 0.72 & 0.99 & 0.037 & 0.064 & 0.042 & -0.1 [-0.5, +0.4]\\
50\% & 12 ns & 20 & 0.951 & 0.327 & 0.378 & 0.501 & 1.54 & 0.50 & 0.29 & 1.29 & 1.02 & 0.72 & 1.00 & 0.038 & 0.154 & 0.050 & +0.0 [-0.2, +0.2]\\
70\% & 12 ns & 20 & 1.042 & 0.405 & 0.453 & 0.503 & 1.53 & 0.21 & 0.12 & 1.24 & 1.01 & 0.71 & 0.99 & 0.042 & 0.316 & 0.055 & +0.1 [-0.1, +0.3]\\
30\% & 2 ns & 10 & 0.892 & 0.328 & 0.327 & 0.478 & 1.53 & 0.77 & 0.51 & 1.29 & 1.00 & 0.93 & 0.99 & 0.028 & 0.024 & 0.036 & +0.1 [-0.5, +0.6]\\
70\% & 2 ns & 10 & 1.002 & 0.390 & 0.444 & 0.482 & 1.51 & 0.25 & 0.13 & 1.21 & 1.00 & 0.88 & 0.99 & 0.048 & 0.123 & 0.049 & +0.1 [-0.1, +0.3]\\
30\% & 20 ns & 10 & 0.904 & 0.324 & 0.336 & 0.496 & 1.60 & 0.72 & 0.46 & 1.33 & 1.02 & 0.70 & 0.98 & 0.037 & 0.067 & 0.043 & -0.0 [-0.7, +0.6]\\
70\% & 20 ns & 10 & 1.038 & 0.416 & 0.461 & 0.515 & 1.50 & 0.19 & 0.10 & 1.26 & 1.01 & 0.70 & 0.99 & 0.042 & 0.338 & 0.048 & -0.2 [-0.4, +0.1]\\
\bottomrule
\end{tabular}
\end{table*}

\section{Validation on Geant4 simulations of the measurement}
\label{sec:g4}
The detector group simulated the F-18 measurement in Geant4 11.3.2 with the Livermore polarized physics list, reproducing the scanner, the source, the detector response and the event selection. Positrons annihilate at rest, so every pair is maximally entangled ($\CQE=1$; 955{,}551 events); a second run with entanglement switched off gives separable pairs ($\CQE=1/2$; 955{,}029 events), and mixing the two gives intermediate values such as 0.867. All data sets have the 339{,}043 events of the measurement and were analysed with exactly the model, priors and settings used for the measurement, with the floor-free image prior ($\nu=0$, $\delta=8$) chosen in Section~\ref{sec:cv} (Supplementary Section~\Sref{sec:g4detail}, Fig.~\Sref{fig:g4} and Table~\Sref{tab:g4}).

\emph{A biased acceptance correction.} As first specified, with an acceptance moment estimated by event mixing, the estimates were monotone but compressed (0.55--0.56 for separable and 0.93--0.94 for entangled pairs). Refitting with one ingredient changed at a time located the cause: pairing the sides of different events adds modulation that does not depend on $\CQE$, and it also caused an upward bias of about 0.06 on our simulator. For scanner and Geant4 data we therefore set $\rho_{io}=0$ and use an ordering-prior exponent $\gamma=9$; with $\rho_{io}=0$ the ratio of the two ends is 1.95 for every $\gamma$ from 3 to 12, and $\gamma$ only sets the overall scale, which the calibration absorbs (Supplementary Table~\Sref{tab:variants}).

\begin{figure}[!t]
\centering
\includegraphics[width=0.9\columnwidth]{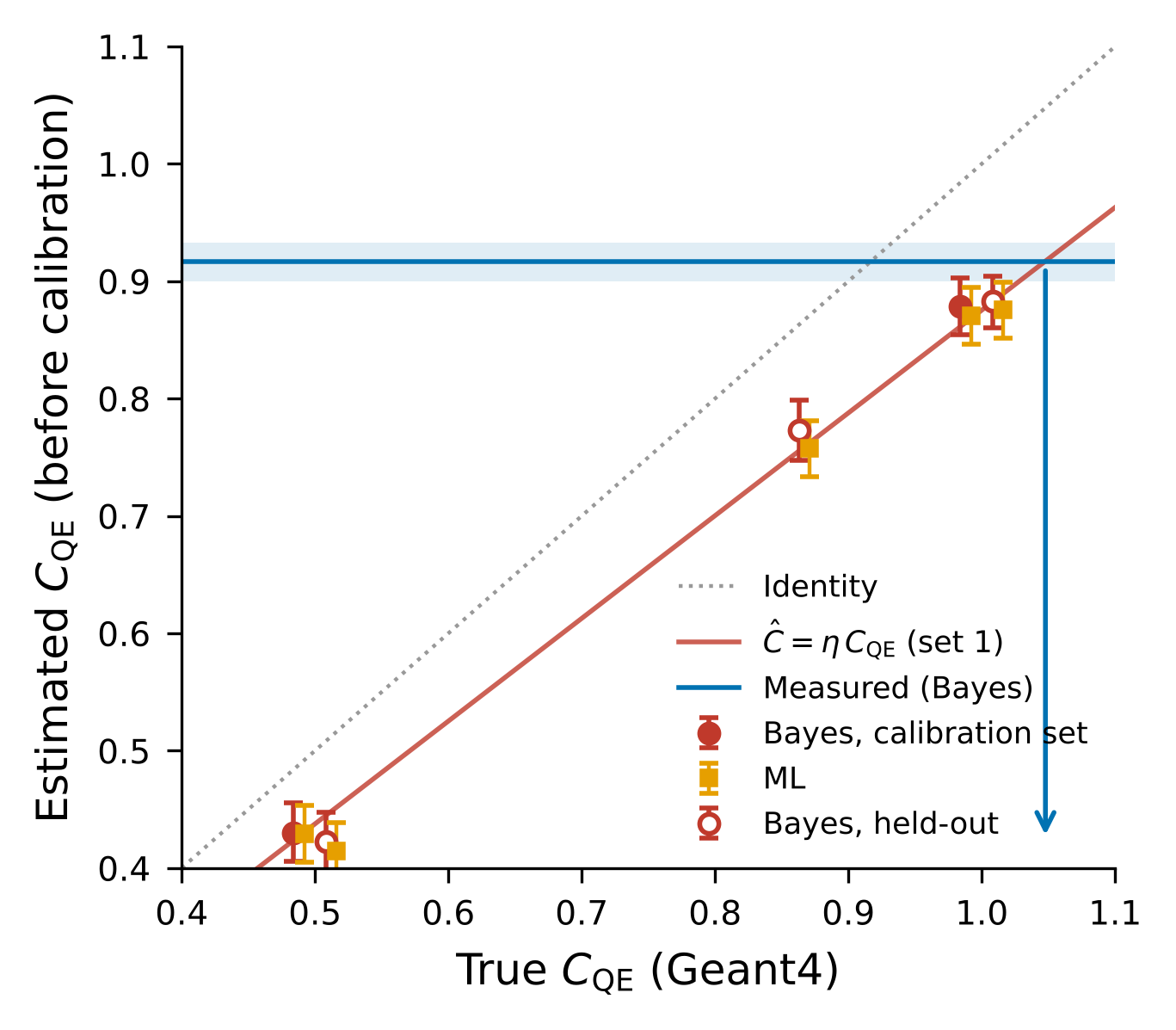}
\caption{Geant4 calibration of $\CQE$ (data sets of 339{,}043 events, analysed exactly as the measurement). Posterior means with 95\% credible intervals before calibration (filled: calibration set~1; open: held-out data) and ML estimates $\pm1.96$ SE (squares) against the true degree; line: scale $\eta$ fitted through the origin on set~1. Horizontal band: measured posterior mean and 95\% interval; arrow: calibrated value.}
\label{fig:g4cal}
\end{figure}

\emph{Calibration.} With the revised model the estimates are proportional to the truth (Table~\ref{tab:g4cal}, Fig.~\ref{fig:g4cal}): before calibration the posterior means were \CalEntOneB{} and \CalEntTwoB{} for entangled pairs, \CalSepOneB{} and \CalSepTwoB{} for separable pairs and \CalMixB{} for the mixture. One analyzing-power scale, fitted through the origin on calibration set~1 only, is $\eta=\CalEta$ \CalEtaCI, an empirical aggregate of response and estimation discrepancies. Divided by $\eta$, the held-out data sets gave \CalEntTwoCal{} for $\CQE=1$, \CalSepTwoCal{} for $1/2$ and \CalMixCal{} for 0.867, errors of at most \CalHeldMaxErr, each within its 95\% interval; these are subsets of the same simulated geometry, not independent scanner validations. In a blind test with a point source 5~mm off axis, fitted with the settings and scales frozen beforehand, the calibrated estimates were \OffAggOne{} \OffAggOneCI{} for entangled photons ($\CQE=1$) and \OffAggZero{} \OffAggZeroCI{} for unpolarized physics ($\CQE=0$): within the pre-specified tolerance of 0.034 at $\CQE=1$ but just above it at $\CQE=0$, so the pre-specified criterion, which required both, was narrowly not met (Supplementary Section~\Sref{sec:offaxis}). The image of the known vial had an NRMSE of \GfourNrmseML{} for ML and \GfourNrmseB{} for the posterior mean.

\emph{Geant4 truth.} Truth for the same events, supplied for both runs after the analysis was frozen (Supplementary Table~\Sref{tab:truth}), shows that random pairs make up 9.7\% of the events; ML estimated 9.1\% and the floor-free prior \GRIrf, whereas the standard prior gave 7.3\% and $\CQE$ estimates 1--2\% lower (Supplementary Section~\Sref{sec:g4detail}). The ordering prior gives the true pair of orderings a mean probability of only 0.35, yet refitting by ML with the true Compton order lowered both estimates by 11--13\% (from 0.870 to 0.773 for $\CQE=1$ and from 0.429 to 0.373 for $1/2$) and kept their ratio near 1/2 (0.48), so the attenuation absorbed by $\eta$ is proportional to $\CQE$ in simulation. From the true interaction points, single-scatter separable pairs carry 0.49 of the entangled modulation, confirming the simulated physics. Random pairs are not flat in $\dphi$ (mean $\cos2\dphi$ of $+0.09$ in both runs), so their azimuthal preference is geometric.

\emph{Geant4 versus the scanner.} The two differ in ways that limit the transfer of $\eta$ (Supplementary Section~\Sref{sec:g4detail}): Geant4 yields 2.8 times as many QE-PET events for the same activity, the higher-energy hit is recorded first on half of the sides against 78\% in the measurement (time walk), the measured energies are 4.6--10.5~keV higher with a nonlinear calibration around 245~keV, and random-dominated events have a mean $\cos2\dphi$ of $+0.08$ in Geant4 but $+0.013$ in the measurement. Rescaling the measured energies to the Geant4 peak changed the prompt-window $\CQE$ by \EscaleShift\%, as large as the excess discussed below, and crosstalk between adjacent crystals did not explain it.

\begin{table*}[!t]
\caption{Geant4 calibration of $\CQE$ with the revised azimuthal model (data sets of 339{,}043 events with known degree, analysed exactly as the measurement, with the floor-free image prior). Before calibration Bayes and ML share the attenuation $\eta$; the scale is fitted on set 1 only, and set 2 and the mixture check it}
\label{tab:g4cal}
\centering
\footnotesize
\setlength{\tabcolsep}{3.5pt}
\begin{tabular}{@{}llcccccc@{}}
\toprule
Data set & Role & True & Bayes (95\% CrI) & Calibrated, Bayes (95\% CrI) & Error & ML, calibrated & Randoms, Bayes / ML\\
\midrule
Entangled, set 1 & calibration & 1.000 & 0.878 [0.855, 0.903] & 1.004 [0.992, 1.015] & +0.004 & 1.003 & 0.092 / 0.091\\
Separable, set 1 & calibration & 0.500 & 0.430 [0.406, 0.456] & 0.491 [0.466, 0.518] & -0.009 & 0.494 & 0.091 / 0.091\\
Entangled, set 2 & check & 1.000 & 0.883 [0.860, 0.904] & 1.009 [0.975, 1.043] & +0.009 & 1.008 & 0.092 / 0.091\\
Separable, set 2 & check & 0.500 & 0.423 [0.398, 0.447] & 0.483 [0.453, 0.515] & -0.017 & 0.477 & 0.091 / 0.091\\
Mixture & check & 0.867 & 0.773 [0.748, 0.798] & 0.884 [0.847, 0.920] & +0.017 & 0.872 & 0.091 / 0.091\\
\midrule
Measurement & -- & -- & 0.917 [0.900, 0.933] & 1.048 [1.016, 1.079] & -- & 1.058 & --\\
\bottomrule
\multicolumn{8}{@{}l}{\footnotesize Scale $\eta=0.875$ [0.854, 0.896] (Bayes), 0.868 (ML).}\\
\end{tabular}
\end{table*}

\section{Application to the F-18 measurement}
\label{sec:real}
The folded EMG with a flat random component fits $|\Delta t|$ better than a folded Gaussian (AIC lower by \RealDAIC), and the apparent $\CQE$ falls with $|\Delta t|$, as expected when random pairs dilute the modulation (Supplementary Fig.~\Sref{fig:diag}). For maximal entanglement, the spread of the Compton angles lowers the ideal ratio $R$ from \BudRideal{} to \BudRang{} and the finite crystals to \BudRkap; with the posterior $\bar C_{\mathrm{QE}}$ the model predicts $R=\BudRmodel$ against \BudRfit{} fitted directly (Supplementary Table~\Sref{tab:budget}).

\begin{figure}[!t]
\centering
\includegraphics[width=0.9\columnwidth]{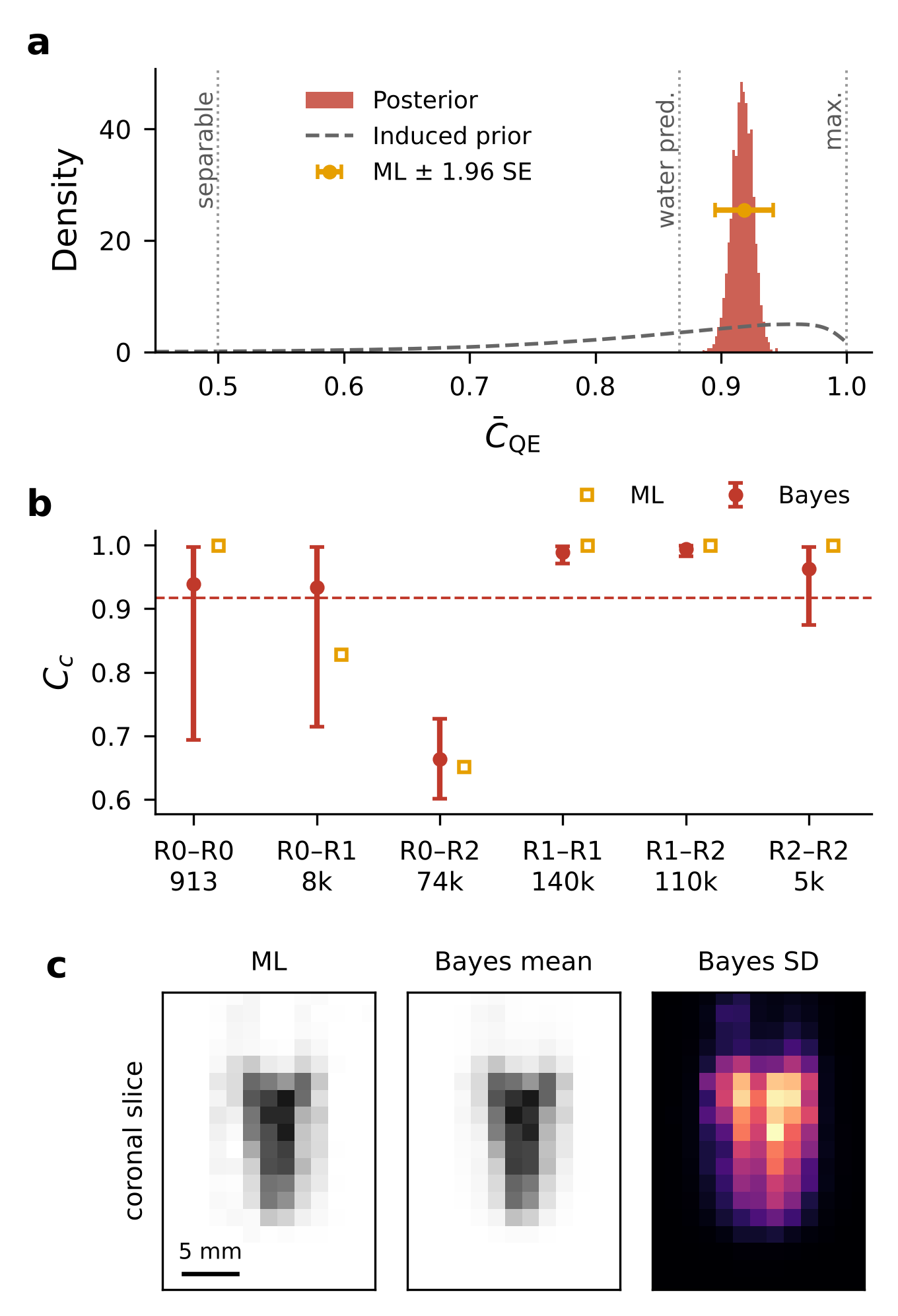}
\caption{F-18 measurement. (a) Posterior of $\bar C_{\mathrm{QE}}$ (four chains pooled) with its prior induced by the hierarchy and the ML estimate with its 95\% Wald interval; vertical lines: $1/2$ (separable), 0.867 (prediction for water~\cite{moskal2026bams}) and 1. (b) Posterior means and 95\% credible intervals of the ring-pair-class degrees $C_c$, with the ML estimates of the same classes. (c) Reconstructed activity in a coronal slice through the vial axis (\RealNevents{} events, same likelihood): ML after 300 iterations, posterior mean and posterior SD, each normalised to its maximum; chain traces are in Supplementary Fig.~\Sref{fig:realtrace}.}
\label{fig:realpost}
\end{figure}

Table~\ref{tab:real} summarizes the posterior. The model attributed \RealRandFrac{} \RealRandFracCI{} of the events to random coincidences (ML \RealRandFracML); the standard prior had attributed only \RealRandFracStd, as its bias in simulation predicts. Before calibration $\bar C_{\mathrm{QE}}=\CalMeasRaw$ \CalMeasRawCI{} (ML $\RealCqeML\pm1.96\times\RealCqeMLse$), above the values that the same analysis gives for maximally entangled Geant4 pairs (\CalEntOneB{} and \CalEntTwoB) and above the \CalMixExpected{} expected at $\CQE=0.867$ under exact transfer of $\eta$. Divided by $\eta$ the rescaled coefficient is $\CalMeas$ \CalMeasCI, which exceeds the physical bound: it is a calibration-transfer diagnostic, not a posterior for a physically admissible $\CQE$, and the data do not distinguish maximal entanglement from a lower coefficient without independently bounding the Geant4-to-scanner discrepancy. The effective coefficients differ between ring-pair classes (Fig.~\ref{fig:realpost}b), above all for R0--R2 pairs (\ClsRzRtMeas{} \ClsRzRtMeasCI{} against \ClsRoRoMeas{} for R1--R1 and \ClsRoRtMeas{} for R1--R2; $\omega=\ClsOm$ \ClsOmCI, against a prior scale of 0.3). Geant4 shows the same pattern (class scales $\eta_c$ of \ClsRzRtEta{} for R0--R2 against \ClsRoRoEta{} and \ClsRoRtEta{} for R1--R1 and R1--R2; Supplementary Table~\Sref{tab:class}), so the differences reflect class-dependent detector response and model behaviour, not heterogeneity of the source. The two data sets also weight the classes differently: R0--R2 pairs are \ClsFracRzRtGfour\% of the Geant4 events but \ClsFracRzRtMeas\% of the measured ones, R1--R1 pairs \ClsFracRoRoGfour\% and \ClsFracRoRoMeas\%. A single aggregate scale therefore compares differently weighted response strata. Calibrated on common class weights (each data set's class coefficients averaged with the measured class proportions) the measured coefficient is \ClsMeasStd{} \ClsMeasStdCI, and with a scale per class \ClsMeasCls{} \ClsMeasClsCI; on the held-out Geant4 sets the standardized rule erred by at most \ClsMaxErrStd{} and the class-specific rule by \ClsMaxErrCls, against \ClsMaxErrAgg{} for the aggregate scale (Supplementary Table~\Sref{tab:classcal}). Standardizing the class composition thus reduces the aggregate excess under the working model, and the rescaled intervals overlap one; but the means remain above one and the intervals extend beyond the admissible range, so these results are calibration-transfer diagnostics and do not establish maximal entanglement. Under the same calibration rule they agree to within \CalStabSpread{} between the two Geant4 chains, and the Geant4 class coefficients have split-$\hat R\le\GfourClsRhatMax$ (Supplementary Section~\Sref{sec:classcal}). Because these rules were chosen after the aggregate result was seen, we report them as an exploratory reanalysis, and the transfer of any of them to the scanner remains unverified. The posterior standard deviation, \ThSDpost, is somewhat below the \ThSDpred{} of the count rule~\eqref{eq:countrule}, as expected from the information that the hierarchy adds; four chains from dispersed starts gave split-$\hat R\le\DiagRhatMax$ and bulk effective sample sizes of at least \DiagEssMin{} for every monitored quantity, including the class coefficients, $\sigma$, $\tau$, $R$, the number of true events, the total activity and ROI means (Supplementary Section~S6), and on the Geant4 data the quantities used for calibration had split-$\hat R\le\GfourClsRhatMax$. The timing parameters mix slowly there because Geant4 timing has no walk tail, but they are only weakly correlated with the class coefficients ($|r|\le\GfourTauCorrMax$)\IfFileExists{tables/supp_calstab_tf.flag}{, and refitting with the tail constrained near the Geant4 truth by a narrow prior gave a calibrated measured coefficient of \TfMeasAgg{} with the aggregate and \TfMeasStd{} with the standardized rule}{} (Supplementary Section~\Sref{sec:classcal}). The physics inputs move the uncalibrated estimate (prompt-window ML \SensBase{} by default, \SensGammaThree{} with $\gamma=3$ and \SensFoot{} with the 3.2-mm pitch in $\kappa$), which is why they must be calibrated on Monte Carlo data of the same scanner. Both reconstructions place the activity within the nominal liquid extent, and the posterior adds a voxel-wise uncertainty map (Supplementary Fig.~\Sref{fig:realimg}).

\begin{table}[!t]
\caption{F-18 measurement (339,043 events): posterior summaries and ML estimates with the same likelihood}
\label{tab:real}
\centering
\footnotesize
\setlength{\tabcolsep}{3pt}
\begin{tabular}{@{}lccc@{}}
\toprule
Quantity & Bayes mean & 95\% CrI & ML\\
\midrule
Event-weighted $\bar C_{\mathrm{QE}}$ & 0.917 & [0.900, 0.933] & 0.919 $\pm$ 0.023\\
Hyper-mean $C_{\mathrm{QE}}$ & 0.958 & [0.901, 0.990] & --\\
Class s.d. $\omega$ (logit) & 1.019 & [0.739, 1.355] & --\\
EMG Gaussian $\sigma$ (ns) & 5.337 & [5.242, 5.442] & 5.330\\
EMG time-walk $\tau$ (ns) & 2.091 & [1.936, 2.219] & 2.104\\
Random fraction & 0.128 & [0.127, 0.129] & 0.127\\
Expected randoms $R$ & 43380 & [42937, 43840] & 42968\\
\midrule
\multicolumn{4}{@{}l}{FWHM of the vial, axial / transverse (mm)}\\
\quad ML (300 it.) & \multicolumn{3}{c}{9.8 / 5.8}\\
\quad Bayes posterior mean & \multicolumn{3}{c}{9.7 / 5.8}\\
\bottomrule
\end{tabular}
\end{table}

\section{Discussion}
\label{sec:disc}
\emph{What the study establishes.} The model replaces the hard $\dphi$ window by a per-event probability that an event is a true pair, computed from the LOR, the time difference, the scattering angles and $\dphi$. With the likelihood held fixed, the prior removes most of the noise of ML, but the standard gamma-MRF prior acts like twelve pseudo-counts per voxel, which inflates the activity scale 2.6- to 6.5-fold, flattens the lesion contrast and absorbs random pairs, lowering the estimated random fraction and $\CQE$. The floor-free member of the same family, selected by held-out likelihood on thinned data, largely avoids the scale and random-fraction bias, at the cost of a noisier background, a residual over-recovery of contrast, a residual upward bias of $\CQE$ and credible intervals that undercover. Detector classes also matter for calibration: the effective coefficient of the most oblique ring-pair class is about two thirds of the others in Geant4 and in the measurement, so an aggregate calibration scale depends on the class mix of the data it is fitted on. Image priors for list-mode QE-PET should therefore be validated against the activity scale and the polarization endpoint, not only against calibrated image error. Per event, $\dphi$ carries about \ThKLratio{} times less information about the origin of a pair than the time difference on this scanner, which is consistent with our simulations, in which the window gave worse images than MLEM with all events (Supplementary Table~S4) and the azimuthal mark gave no resolved image-error improvement even at 70\% randoms: its value lies in identifying $\CQE$, the quantitative counterpart of the observation that event-by-event $\dphi$ discrimination is poor~\cite{romanchek2024}. With randoms spread uniformly in time and the component distributions held fixed, this ratio of marginal divergences does not depend on the random fraction, and to leading order the azimuthal divergence would reach the timing divergence only for a timing resolution comparable to the coincidence window ($\sigma\approx\ThPhiSigScanner$~ns here, $\approx\ThPhiSigIdeal$~ns for ideal detectors). If a background shares the timing distribution of true pairs, as object scatter or prompt gammas may, timing alone cannot separate them, but the azimuth can when their angular distributions differ; its effect on reconstruction needs separate assessment (Supplementary Corollary~\Sref{cor:phitime}).

\emph{Relevance for theranostic imaging.} For non-pure positron emitters and post-therapy $^{90}$Y PET~\cite{lubberink2011,conti2016,lhommel2010,carlier2015}, the same likelihood can carry a prompt-gamma component with its own time, LOR and polarization laws, so that backgrounds are separated probabilistically rather than cut; posterior standard deviation maps and credible intervals are the kind of input that dosimetry needs~\cite{sgouros2020,bodei2022}, but they describe dispersion under the working model, not regularization bias or detector mismatch, and their frequentist coverage must be established first (Section~\ref{sec:sim}); and if $\CQE$ proves to be a hypoxia biomarker~\cite{moskal2026bams}, the count rule gives an ideal, known-nuisance precision benchmark of about \ThNten{} true events per region for a standard deviation of 0.1 on this scanner; it is not a power calculation for separating two tissues, which needs the variance of the contrast, the losses to nuisance parameters, uncertain event origins and calibration. Our result concerns the incremental information of $\dphi$ for the same events once the time difference is modelled; it does not compare QE-PET with standard PET, whose event sets differ. Compton-selected events can carry fewer random pairs than single-pixel events: in Makek \emph{et al.} their signal-to-random ratio in the time spectrum was 12--18\% higher, and narrowing the $\dphi$ window from $\pm45^\circ$ to $\pm20^\circ$ raised it only from 1.14 to 1.17 times that of single-pixel events, so most of the gain did not depend on the width of the window~\cite{makek2026clinical}. Such gains, the merging of event classes, object scatter and pile-up, which our random-only simulator does not include, lie outside what our comparison tests, and this paper does not assess the image signal-to-background or signal-to-noise ratio of QE-PET relative to standard PET.

\emph{What it does not establish.} The system matrix omits attenuation, positron range and normalization; the dilution and ordering prior are physics inputs that set the scale of $\CQE$ (Supplementary Remark~\Sref{rem:partial} and Proposition~\Sref{prop:transfer}); the scanner analysis relies on a calibration with an on-axis Geant4 source whose transfer to the scanner is unverified, and the acceptance and ordering choices were tuned on the same Geant4 runs, so the held-out subsets do not test those choices independently; the blind off-axis test supports them at $\CQE=1$ but shows a small positive offset at $\CQE=0$ that narrowly missed its pre-specified tolerance, and it does not test the transfer from Geant4 to the scanner. The likelihood takes the random-pair azimuth as flat, although Geant4 random pairs have a mean $\cos2\dphi$ of $+0.09$ (\RandAzText); it has no object-scatter or prompt-gamma component, which patients and non-pure emitters require~\cite{moskal2026human}, so our high-random-fraction results hold only for the random-pair background simulated here. Posterior intervals describe dispersion under the working model; their coverage was checked only in simulation (Section~\ref{sec:sim}). Image errors are reported after a truth-based least-squares scale, which hides scale errors that the count ratios in the Supplementary Material show, and fully converged ML is a deliberately noisy benchmark; penalized ML, with the standard prior's settings, is the regularized comparator. The cross-validation was run on one data set per random fraction and selects $\nu$, not $\delta$. Extended discussion and next steps are in Supplementary Section~\Sref{sec:extdisc}.

\section{Conclusion}
A detector-aware hierarchical Bayesian model with a marked-Poisson working likelihood, a folded-EMG time mark and a Pryce--Ward azimuthal mark uses every QE-PET event instead of a hard $\dphi$ window and returns the activity image, the effective polarization coefficient and their posterior uncertainty in one fit. Controlled comparisons showed that the standard gamma-MRF image prior biases the activity scale, the random fraction and $\CQE$; the floor-free prior chosen by held-out likelihood substantially reduced the scale and random-fraction bias in simulation and on Geant4 data (random fraction \GRIrf{} against a true 9.7\%), but it over-recovers contrast, overestimates $\CQE$ at high random fractions, and its credible intervals undercover, so its uncertainties are not yet calibrated. The azimuthal mark identified $\CQE$ but gave no resolved image-error improvement. On Geant4 data one analyzing-power scale recovered held-out subsets to within \CalHeldMaxErr{} and, in a blind off-axis test, gave \OffAggOne{} and \OffAggZero{} for true values of 1 and 0, but the effective coefficient depends on the ring-pair class, and the measured value moved from an above-bound \CalMeas{} with an aggregate scale to \ClsMeasStd{} \ClsMeasStdCI{} with the measured class composition. Quantitative QE-PET therefore needs class-resolved, independently validated detector calibration and calibrated uncertainty before material- or tissue-specific coefficients can be claimed.

\section*{Data and code availability}
The analysis code and the fitted results of the simulation studies are available from the corresponding author on reasonable request. The simulated data sets can be regenerated from their seeds; Supplementary Section~S8 describes the components, the configuration and the seed scheme, and the Supplementary Material gives the scanner and physics parameters, the simulator, the full conditionals, additional results and MCMC diagnostics. The measured data were acquired by the University of Tokyo group and may be requested from K.~Shimazoe, subject to the data owners' permission.

\enlargethispage{2\baselineskip}
\section*{Acknowledgment}
This work was partially supported by JST PRESTO (Grant Number JPMJPR23F1), JST CREST (Grant Number JPMJCR26C4), and JSPS KAKENHI (Grant Numbers 23H00278 and 26K21657), Japan. This research was also supported in part by the National Science Foundation under Grants DMS-1924792 and DMS-2318925 and by the National Institute of Allergy and Infectious Diseases of the National Institutes of Health under Award R01AI206603. The content is solely the responsibility of the authors and does not necessarily represent the official views of the National Institutes of Health. All authors declare that they have no known conflicts of interest in terms of competing financial interests or personal relationships that could have an influence or are relevant to the work reported in this paper.

\bibliographystyle{IEEEtran}
\let\oldthebibliography\thebibliography
\renewcommand{\thebibliography}[1]{\oldthebibliography{#1}\setlength{\itemsep}{0pt}}
\bibliography{references}

\clearpage


\section*{Supplementary material}

# S1 Scanner, physics and prior parameters

Table S1: Parameters of the model, the simulator and the priors. Entries marked † are approximations to be replaced by tabulated or measured values.

| | |
| --- | --- |
| Scanner | 3 rings × 8 flat modules × $8 \times 8$ GAGG(Ce), $2.5 \times 2.5 \times 9$ mm$^3$ at 3.2-mm pitch; crystal centres 42.2 mm from the axis; ring centres $z = -29.5, 0, 29.5$ mm; ring-2 orientation correction as supplied with the data |
| Energy and timing | 7.45% FWHM at 511 keV; coincidence resolution 12.1 ns FWHM; $\lvert\Delta t\rvert$ window $W = 20$ ns |
| Event selection | as in Table S13 (Section S10); no $\Delta\phi$ cut |
| Image grid | $25 \times 25 \times 31$ voxels of 1.6 mm, $\lvert x\rvert, \lvert y\rvert \leq 20$ mm, $\lvert z\rvert \leq 24.8$ mm; ray sampling at 0.4 mm |
| Sensitivity | $s_j = \sum_k P_{kj}$ over all $1.13 \times 10^6$ crystal pairs in different modules |
| Ordering prior | Klein–Nishina × Jacobian $m_e c^2/E'^2 \times E'^{-\gamma}$, $\gamma = 9^\dagger$ (measured and Geant4 data; chosen on Geant4, Section S2), $\gamma = 0$ (our simulator, whose absorption does not depend on energy) |
| Dilution $\kappa_{io}$ | 32 Monte Carlo draws per event and Compton ordering, interaction points uniform in $2.5 \times 2.5 \times 9$ mm$^3$ crystals$^\dagger$ (measured data) or in the $3.2 \times 3.2 \times 9$ mm$^3$ cells of the gap-free simulator; signed azimuth differences. Simulator fits multiply $m_i(o)$ by the ring-pair-class scale $\eta_c$ (1.053, 1.259, 0.935, 1.051 for ring pairs 0–1, 0–2, 1–1, 1–2) from simulation truth; scanner data: one Geant4 scale applied after fitting |
| Acceptance moment $\rho_{io}$ | simulator: single-side Monte Carlo per event, side and ordering (64 draws; $\rho_{io} = c_A c_B + s_A s_B$); measured and Geant4 data: 0 (flat), absorbed in the Geant4 calibration. The event-mixing estimate of the first specification (3 permutations within the module pair, pooled with weight $n_0 = 200$; global mean 0.023 on the measured data) biased $C_{\mathrm{QE}}$ (Section S2) |
| Randoms LOR model | $q_k \propto c_a c_b$, $c_a$ = ordering-weighted hit count of crystal $a$ plus 0.5 |
| Image prior | gamma MRF, $a_0 = 10^{-3}$, $\epsilon = 10^{-8}$. Standard prior: $\nu = \delta/2$, $\delta = 4$ (study A; comparison in studies B and C; penalized ML). Floor-free prior: $\nu = 0$, $\delta = 8$ (recommended; studies B and C, floor-free study A, Geant4 and measured data) |
| Entanglement prior | $\operatorname{logit} C_c \sim \mathcal{N}(\operatorname{logit} C_{\mathrm{QE}}, \omega^2)$, $C_{\mathrm{QE}} \sim \mathrm{Beta}(8.67, 1.33)$, $\omega \sim \mathcal{N}^+(0, 0.3^2)$; six ring-pair classes |
| Timing prior | $\sigma \sim \mathrm{LN}(\log(12.1/2.355), 0.3^2)$, $\tau \sim \mathrm{LN}(\log 2, 1)$ |
| Randoms prior | $R \sim \mathrm{Gamma}(0.5, 10^{-9})$ |
| Sampler | partially collapsed Gibbs (Algorithm 1). Replicate studies: 250 iterations, 100 burn-in; main simulated data set: 3200 and 0. Geant4 and measured data (final fits): two (Geant4) or four (measured) chains of 1200 iterations, 400 burn-in, from dispersed image and scalar starts, with the joint moves of Section S4 (v13). Image draws thinned by 2; 3 Metropolis proposals per scalar block and 5 per joint move per iteration; proposal scales and covariances adapted during burn-in only |
| ML comparator | same likelihood; ECM from a uniform image, 300 iterations, conditional maximization of $C_c$ (or $C_r$) and $(\sigma, \tau)$ every 10 iterations; no early stopping |

# S2 Compton-order prior and sensitivity of $C_{\mathrm{QE}}$

For one side with energies $E^{\mathrm{hi}} \geq E^{\mathrm{lo}}$, the two physical orders imply scattered energies $E'_H = E^{\mathrm{lo}}$ and $E'_L = E^{\mathrm{hi}}$ and angles $\theta_H \geq 90^\circ \geq \theta_L$ (approximately, for $E_0 \approx 511$ keV). The probability of the observed energy pair under order $o$ is proportional to the probability of scattering into $dE'$, $\frac{d\sigma_{\mathrm{KN}}}{d\Omega}\frac{d\Omega}{dE'}$ with $\frac{d\Omega}{dE'} = \frac{2\pi m_e c^2}{E'^2}$, times the probability that the scattered photon is absorbed where it is observed. The second factor depends on the path length, which is the same for both orders, and on the energy through the photoabsorption and total attenuation coefficients; we approximate it by $E'^{-\gamma}$. The orders of the two sides are independent a priori. Because $\cos 2\Delta\phi$ changes little between orders (mean absolute change 0.019), the order affects the likelihood mainly through $A(\theta_A)A(\theta_B)$ and the LOR. Table S2 gives the prompt-window maximum-likelihood $C_{\mathrm{QE}}$ under alternative physics inputs.

Table S2: Prompt-window ($|\Delta t| < 4$ ns) maximum-likelihood $C_{\mathrm{QE}}$ of the measured data under alternative ordering-prior exponents $\gamma$ and crystal footprints for $\kappa_i$ (standard errors from the curvature).

| $\gamma$ | footprint for $\kappa_{io}$ (mm) | $\hat{C}_{\mathrm{QE}}$ (prompt) |
| --- | --- | --- |
| 9 | 2.5 | $0.975 \pm 0.016$ |
| 3 | 2.5 | $0.914 \pm 0.015$ |
| 0 | 2.5 | $0.853 \pm 0.014$ |
| 12 | 2.5 | $0.987 \pm 0.016$ |
| 9 | 3.2 | $1.087 \pm 0.018$ |

**Model variants on Geant4 data.** Table S3 refits the azimuthal mark of the prompt events ($|\Delta t| < 4$ ns) of the two Geant4 runs with one model ingredient changed at a time. With 3.2% randoms in the prompt window, an unbiased model gives 0.484 and 0.968, a ratio of 2. Only removing the event-mixing acceptance moment removes the offset; the ordering prior and the dilution factors change the slope. The analyses in the main text use $\rho_g = 0$ and $\gamma = 9$. With $\rho_g = 0$ the ratio (1.95–1.96) and the offset (+0.019 to +0.023) hardly depend on $\gamma$, which only sets the overall scale; $\gamma = 12$ would bring that scale slightly closer to one (0.943 against 0.929 for $C_{\mathrm{QE}} = 1$), but the scale is absorbed by the calibration, so the choice of $\gamma$ within 6–12 does not affect the calibrated results beyond the change in the ratio. The acceptance moment enters only the true-coincidence term, and the random density is flat in $\Delta\phi$. In our simulator random pairs carry no acceptance moment about their LOR (a fit with $\rho = 0$ to the random pairs alone of a data set with $C_{\mathrm{QE}} = 0.5$ and 30% randoms gave 0.017), and weighting the true term by $1 + 2\rho\cos 2\Delta\phi$ relative to a flat random term changed the ML estimate of $C_{\mathrm{QE}}$ by at most 0.004 (0.500 to 0.496 at $C_{\mathrm{QE}} = 0.5$, 0.934 to 0.931 at $C_{\mathrm{QE}} = 1$) and the random fraction by 0.003. In the Geant4 runs, however, random pairs have a mean $\cos 2\Delta\phi$ of +0.09 (2.86 to 100 MBq), so a random density with its own azimuthal moment is needed before the azimuthal mark is used at high random fractions.

Table S3: Prompt-window maximum-likelihood $C_{\mathrm{QE}}$ of the Geant4 runs (585,975 separable and 585,842 entangled prompt events) under model variants. Offset: intercept at $C_{\mathrm{QE}} = 0$ of the line through the two estimates.

| Variant | $C_{\mathrm{QE}} = 1/2$ | $C_{\mathrm{QE}} = 1$ | Ratio | Offset |
| --- | --- | --- | --- | --- |
| Event-mixing $\rho_g$, $\gamma = 3$ (first specification) | 0.551 | 0.962 | 1.75 | +0.139 |
| order fixed: higher-energy hit scatters | 0.618 | 1.076 | 1.74 | +0.159 |
| order fixed: lower-energy hit scatters | 0.386 | 0.673 | 1.74 | +0.099 |
| no crystal-size dilution ($\kappa = 1$) | 0.299 | 0.557 | 1.86 | +0.042 |
| $\gamma = 0$ / $\gamma = 6$ | 0.511 / 0.577 | 0.893 / 1.007 | 1.75 / 1.75 | +0.130 / +0.146 |
| $\rho_g = 0$, $\gamma = 3$ | 0.441 | 0.863 | 1.96 | +0.019 |
| $\rho_g = 0$, $\gamma = 6$ | 0.463 | 0.905 | 1.95 | +0.021 |
| $\rho_g = 0$, $\gamma = 9$ (used) | 0.476 | 0.929 | 1.95 | +0.022 |
| $\rho_g = 0$, $\gamma = 12$ | 0.483 | 0.943 | 1.95 | +0.023 |

## S3 Event simulator

**Geometry and transport.** Emission points are drawn uniformly within the phantom components, weighted by volume and concentration. The photon pair is emitted isotropically; each photon is traced to the front face (radial coordinate $R - 4.5$ mm) of the first module whose face it crosses within the $8 \times 8$ crystal area. The first interaction depth is exponential with attenuation $0.065\ \mathrm{mm}^{-1\dagger}$ and must lie within the 9-mm slab. Compton angles are drawn from the Klein–Nishina marginal for 511 keV, restricted to $50^\circ$–$140^\circ$ (wider than the energy-derived cut); the two azimuths are drawn in a common frame transverse to the photon direction, and the pair is accepted with probability $[1 - C_{\mathrm{QE}} A(\theta_A) A(\theta_B) \cos 2\Delta\phi]/(1 + A_{\max}^2)$, where $A_{\max}^2 = \max_{\theta_A,\theta_B} A(\theta_A) A(\theta_B)$ over the sampled range. Because the bound depends neither on the Compton angles nor on $C_{\mathrm{QE}}$, the accepted pairs keep the Klein–Nishina marginals of $(\theta_A, \theta_B)$ for every entanglement degree and follow the Pryce–Ward law in $\Delta\phi$; an earlier version used the bound $1 + C_{\mathrm{QE}} A(\theta_A) A(\theta_B)$, which re-weighted the Compton angles by $1/(1 + C_{\mathrm{QE}} A_A A_B)$ and has been corrected for all results reported here. The scattered photon travels an exponential distance ($0.17\ \mathrm{mm}^{-1\dagger}$) and is absorbed there; the event is rejected if the absorption point leaves the slab or falls in the same crystal. Interaction positions are uniform over the 3.2-mm pitch (no inter-crystal gaps), which is why $\kappa_i$ of simulated data uses a 3.2-mm footprint.

**Energies, cuts and timing.** Deposited energies are blurred with a Gaussian of 7.45% FWHM at 511 keV scaled as $\sqrt{E}$; each hit must exceed 120 keV, the sum must lie in 459.9–562.1 keV, and the energy-derived angle (higher-energy hit as Compton site, $E_0 = \mathrm{sum}$) in 70–$121^\circ$. True coincidence times are $\mathcal{N}(0, 4.6^2)$ plus the difference of two exponential delays of mean 3.4 ns; $|\Delta t| > 20$ ns events are dropped. The recording order of the two hits on each side is random (78% higher-energy first), so the reconstruction does not see the true order.

**Random pairs.** Single-side events (one photon passing the stage-1 selection without its partner) are stored; random pairs combine two of them from different decays and modules with uniform $|\Delta t|$ on $[0, 20]$ ns. The number of random pairs is set after the timing selection of the true pairs, so the stated random fraction (7% unless noted) is that of the final data.

**Data sets.** Study A: 20 independent data sets in each of four settings, $C_{\mathrm{QE}} = 0.50$, 0.867 and 1.00 for the whole phantom, and a mixed population in which each emission takes the degree of

the region that contains its emission point (background cylinder 0.867, hot rod 0.79, warm rod 0.890; values from [1, 2]); 7% randoms. Study B: 20 data sets at random fractions of 30%, 50% and 70% with $C_{\mathrm{QE}} = 0.867$, the number of emissions scaled so that each data set has about the same total number of events. Study C: 10 data sets for each combination of timing resolution (2 and 20 ns FWHM; both timing components scaled from the 12-ns default, and the prior on $(\sigma, \tau)$ centred at the scaled values) and random fraction (30% and 70%). Seeds differ between settings and replicates. The region labels of the voxels, taken at the voxel centres, are the segmentation given to the region-level model.

# S4 Full conditionals and sampler

**Complete data.** Let $z_i = (o, j)$ for a true event of ordering $o$ from voxel $j$, and $z_i = 0$ for a random event. With $n_j = \#\{i : z_i = (\cdot, j)\}$ and $n_R = \#\{i : z_i = 0\}$, the complete-data likelihood is

$$\prod_j e^{-s_j \lambda_j} \lambda_j^{n_j} \; e^{-R} R^{n_R} \prod_{i: z_i = (o,j)} \pi_i(o) \frac{P_{k_i(o)j}}{s_j} \, s_j f_T(|\Delta t_i|) g_T(\Delta\phi_i(o) \mid o) \prod_{i: z_i = 0} \bar{q}_i f_R \, g_R(\Delta\phi_i), \tag{S1}$$

up to factors free of the parameters. Summing over $\boldsymbol{z}$ gives Eq. (4) of the main text.

**Conditionals.** $z_i$ is categorical over the non-zeros of its four ordering-specific rows of $P$ and the random option, with the weights of Algorithm 1. Given $\boldsymbol{z}$ and $\boldsymbol{w}$, $\lambda_j \sim \mathrm{Gamma}((\delta/2 + \nu) d_j + a_0 + n_j, \; s_j + \epsilon + \sum_{e \ni j} w_e^{-1})$ (standard prior: $\nu = \delta/2$, shape $\delta d_j + a_0 + n_j$); given $\boldsymbol{\lambda}$, $w_e \sim \mathrm{Inv\text{-}Gamma}(\delta, \lambda_a + \lambda_b)$; $R \mid \boldsymbol{z} \sim \mathrm{Gamma}(0.5 + n_R, 1 + 10^{-9})$. The categorical draw uses a global cumulative sum over the non-zeros and one binary search per true event, $O(\mathrm{nnz})$ per iteration ($5 \times 10^7$ non-zeros for the measured data).

**Collapsed scalar updates.** With $V_{io} = \sum_j P_{k_i(o)j} \lambda_j$ (one weighted bincount per iteration) and $h_i(o)$ as in Algorithm 1, the scalar parameters $\boldsymbol{\psi}$ are updated from

$$\log p(\boldsymbol{\psi} \mid \boldsymbol{\lambda}, R, \mathcal{D}) = \sum_i \log \Big[ f_T(|\Delta t_i|; \sigma, \tau) \sum_o \pi_i(o) h_i(o; C_{c(i)}) V_{io} + R f_R \bar{q}_i \Big] + \log p(\boldsymbol{\psi}) + \text{const.} \tag{S2}$$

An update of $C_c$ needs only the events of class $c$. In the mixed-population model the degree belongs to the region $r$ of the origin voxel, so $V_{io}$ is split into $V_{ior} = \sum_{j \in r} P_{k_i(o)j} \lambda_j$ (one weighted bincount with a region key) and the per-event factor becomes $f_T \sum_o \pi_i(o) \sum_r h_i(o; C_r) V_{ior} + R f_R \bar{q}_i$; an update of $C_r$ changes only the term of region $r$ but involves every event, and the draw of $z_i$ uses $h_i(o; C_{r(j)})$ for each candidate voxel $j$. Two joint moves follow, both Metropolis steps on the same collapsed target: a shift $\operatorname{logit} C_c \to \operatorname{logit} C_c + d$ for all $c$ and $\operatorname{logit} C_{\mathrm{QE}} \to \operatorname{logit} C_{\mathrm{QE}} + d$, which leaves the class deviations and hence the hierarchical density unchanged; and a scale move $\omega \to \omega e^g$, $\operatorname{logit} C_c \to \operatorname{logit} C_{\mathrm{QE}} + (\operatorname{logit} C_c - \operatorname{logit} C_{\mathrm{QE}}) e^g$, whose Jacobian is $e^{Gg}$ in coordinates $(\operatorname{logit} C_{1:G}, \log \omega)$, with $G = 6$ for detector classes (or the actual number of regions); if using $\omega$ rather than $\log \omega$, it is $e^{(G+1)g}$. The MH target must include the appropriate coordinate Jacobians for all transformed priors. Without them the hyper-mean and the class degrees can move only together through small single-site steps when $\omega$ is small, the funnel of centred hierarchical models; on the $C_{\mathrm{QE}} = 0.50$ calibration set they raised the effective sample size of $\bar{C}_{\mathrm{QE}}$ from 5 to 115 in 150 draws. Proposals are Gaussian random walks on $\log \sigma$, $\log \tau$ (scale ratio 1:2), $\operatorname{logit} C_c$, $\operatorname{logit} C_{\mathrm{QE}}$ and $\log \omega$; during burn-in each scale (including those of the joint moves) is multiplied every 25 iterations by $\exp\{2 \operatorname{clip}(\hat{a} - 0.35, \pm 0.3)\}$, where $\hat{a}$ is the acceptance rate. Without collapsing, $\boldsymbol{\psi}$ conditioned

on $\boldsymbol{z}$ moved slowly: in an earlier run of the uncollapsed sampler the effective sample size of $\bar{C}_{\mathrm{QE}}$ on the measured data was 5 in 250 draws.

**Joint moves for the random rate, the timing and the image scale (v13).** Two Metropolis moves act on the same collapsed target as the scalar updates, $\log p = \sum_i \log(f_T S_i + R\bar{q}_i f_R) - \sum_j s_j \lambda_j - R + \log p(\boldsymbol{\lambda}, \boldsymbol{w}) + \log p(R, \sigma, \tau)$, with $\boldsymbol{z}$ integrated out. The first proposes $(\log\sigma, \log\tau, \log R, \log c)$ jointly and rescales the image and the edge auxiliaries, $\boldsymbol{\lambda} \to c\boldsymbol{\lambda}$ and $\boldsymbol{w} \to c\boldsymbol{w}$; the image-prior density with the Jacobian $c^{J+|E|}$ contributes $K \log c$ with $K = \sum_j (s_j^0 + a_0) - |E|\,\delta$, where $s_j^0$ is the prior shape of voxel $j$ ($K = Ja_0$ for the floor-free prior, which is scale-invariant up to $a_0$). The second proposes $(\log R, \log c_M)$ and rescales only the voxels of a fixed low-activity mask $M$ (below 5% of the 99th percentile of the starting image) and the auxiliaries of edges inside $M$; edges crossing the boundary of $M$ contribute $-(c_M - 1)\lambda_m/w_e$. This move exchanges random pairs with the activity outside the object, the slow direction of the data augmentation. Both use Gaussian random-walk proposals whose covariance ($2.38^2/d$ times the burn-in covariance of the moved coordinates) and step are adapted during burn-in only, so the kernel is fixed afterwards and leaves the target invariant; Proposition S8 then applies to the extended sampler because both moves are Metropolis steps on the $\boldsymbol{z}$-collapsed target placed before the draw of $\boldsymbol{z}$.

**Maximum-likelihood comparator.** The ECM algorithm maximizes the same likelihood with flat priors. Each iteration computes $\ell_i$ and applies the EM updates

$$\lambda_j \leftarrow \frac{\lambda_j}{s_j} \sum_i \sum_o \frac{\pi_i(o) h_i(o) f_T P_{k_i(o)j}}{\ell_i}, \qquad R \leftarrow \sum_i \frac{R f_R \bar{q}_i}{\ell_i},$$

the expected numbers of true events from voxel $j$ and of random events given the current parameters; every tenth iteration it maximizes the log-likelihood over each $C_c$ (bounded scalar search on the logit scale) and over $(\log\sigma, \log\tau)$ (Nelder–Mead) with $\boldsymbol{\lambda}$ and $R$ fixed. Each step does not decrease the likelihood, which we verified numerically. The 95% interval for $C_{\mathrm{QE}}$ uses the standard error from the observed information of a common $C_{\mathrm{QE}}$ (or of each $C_r$) with the other parameters fixed at their ML values; it ignores their uncertainty and is therefore optimistic.

**Penalized ML and Bayes without pooling.** Penalized ML maximizes the same likelihood plus the log density of the standard gamma-MRF prior ($\nu = \delta/2$) jointly in $(\boldsymbol{\lambda}, \boldsymbol{w})$ with the same ECM schedule. Given $\boldsymbol{w}$, the expected complete-data log posterior of $\lambda_j$ is $(\hat{n}_j + \delta d_j + a_0 - 1)\log\lambda_j - (s_j + \epsilon + \sum_{e \ni j} w_e^{-1})\lambda_j$, with $\hat{n}_j$ the E-step count of the EM update above, so

$$\lambda_j \leftarrow \frac{\hat{n}_j + \delta d_j + a_0 - 1}{s_j + \sum_{e \ni j} w_e^{-1}}, \qquad w_e \leftarrow \frac{\lambda_a + \lambda_b}{\delta + 1},$$

the second being the mode of the inverse-gamma conditional of $w_e$. The scalar steps are those of ML. Penalized ML uses the same working likelihood and image-prior kernel, but the scalar steps use ML rather than the Bayesian scalar priors; it is not a full joint MAP comparator and does not isolate averaging alone. In the mixed population, Bayes without pooling replaces the hierarchy over the three regional degrees by independent $\mathrm{Beta}(8.67, 1.33)$ priors (the same prior mean and spread as the hyperprior on $C_{\mathrm{QE}}$) and drops the hyper-mean, $\omega$ and the joint moves; all other updates are unchanged.

# S5 Additional simulation results

Table S4: Simulation, main data set: figures of merit by iteration of ML with the same likelihood as the Bayesian model (ECM, from a uniform image) and, as references to current practice only, of single-order list-mode MLEM with all events and with the 70–110° $\Delta\phi$ window, which use a different likelihood (one fixed Compton order, no randoms model) and, for the window, about a quarter of the events. The early iterations of single-order MLEM look better than ML because early stopping smooths the image; run to convergence, all three become noisy.

| | ML, same likelihood | | | MLEM, all events | | | MLEM, $\Delta\phi$ window | | |
|---|---|---|---|---|---|---|---|---|---|
| Iter. | NRMSE | CRC hot | CoV | NRMSE | CRC hot | CoV | NRMSE | CRC hot | CoV |
| 5 | 0.381 | 0.681 | 0.314 | 0.393 | 0.537 | 0.315 | 0.448 | 0.550 | 0.395 |
| 10 | 0.410 | 1.022 | 0.370 | 0.435 | 0.658 | 0.388 | 0.552 | 0.683 | 0.573 |
| 20 | 0.540 | 1.314 | 0.535 | 0.526 | 0.725 | 0.520 | 0.672 | 0.767 | 0.798 |
| 30 | 0.631 | 1.412 | 0.689 | 0.581 | 0.750 | 0.606 | 0.723 | 0.800 | 0.909 |
| 50 | 0.725 | 1.454 | 0.912 | 0.637 | 0.775 | 0.703 | 0.764 | 0.829 | 1.010 |
| 100 | 0.802 | 1.466 | 1.173 | 0.687 | 0.798 | 0.795 | 0.794 | 0.850 | 1.089 |
| 200 | 0.837 | 1.474 | 1.322 | – | – | – | – | – | – |
| 300 | 0.847 | 1.477 | 1.368 | – | – | – | – | – | – |

Table S5: Simulation, main data set: posterior mean images for smoothing strengths $\delta$, without the azimuthal mark ($\delta = 4$), and ML with the same likelihood.

| Model | NRMSE | CRC hot | CRC warm | CoV |
|---|---|---|---|---|
| Bayes, $\delta = 0.5$ | 0.636 | 1.326 | 0.535 | 0.619 |
| Bayes, $\delta = 1$ | 0.525 | 1.333 | 0.575 | 0.411 |
| Bayes, $\delta = 2$ | 0.421 | 1.088 | 0.465 | 0.293 |
| Bayes, $\delta = 4$ (main) | 0.321 | 0.687 | 0.260 | 0.184 |
| Bayes, $\delta = 8$ | 0.379 | 0.266 | 0.108 | 0.101 |
| Bayes, $\delta = 4$, no $\Delta\phi$ | 0.316 | 0.687 | 0.245 | 0.188 |
| Penalized ML, $\delta = 4$ | 0.351 | 0.920 | 0.338 | 0.224 |
| ML, same likelihood (300 it.) | 0.847 | 1.477 | 0.200 | 1.368 |

*Image prior: floor exponent.* The image prior (9) of the main text is a family indexed by the edge exponent $\delta$ and the floor exponent $\nu$; its marginal (10) is a penalty on the log-ratios of neighbouring voxels times the voxel factor $\lambda_j^{\nu d_j + a_0 - 1} e^{-\epsilon\lambda_j}$. With a Poisson likelihood, $\lambda_j^{\nu d_j}$ adds $\nu d_j$ pseudo-counts to voxel $j$: its conditional mean is close to $(\hat{n}_j + \nu d_j)/s_j$ once $\sum_{e \ni j} w_e^{-1}$ has been averaged over the edge variables. The standard prior ($\nu = \delta/2 = 2$) adds 12 pseudo-counts to each interior voxel, about $2.3 \times 10^5$ over the 19,375 voxels, while a simulated data set has about $1.5 \times 10^5$ events. The expected number of true events, $\sum_j s_j \hat{\lambda}_j$, divided by the true number was 2.59, 3.19, 4.18 and 6.52 for the standard prior at 7, 30, 50 and 70% randoms (means over 20 replicates; replicate range at most $\pm 0.05$), 2.06, 2.48, 3.18 and 4.82 for penalized ML, 0.98–1.00 for ML, and 1.01–1.03 for the floor-free prior ($\nu = 0$, $\delta = 8$). The calibration constant of the figures of merit absorbs this factor, so the NRMSE and CRC of the main text do not show it. The floor-free prior has the marginal $\prod_j \lambda_j^{a_0 - 1} e^{-\epsilon\lambda_j} \prod_e \{2\cosh(u_e/2)\}^{-\delta}$; it is proper for $a_0, \epsilon > 0$, but with $a_0 = 10^{-3}$ and $\epsilon = 10^{-8}$ it is close to the scale-invariant $\prod_j \lambda_j^{-1}$, and the likelihood alone fixes the overall scale.

*Cross-validation.* For one data set per condition, the events were assigned to two halves by independent fair coin flips (seed $99 + r$ for data set $r$). Each half was prepared as a data set of its

Table S6: Replicate study: mean and standard deviation over replicates of the ROI means (scaled to the truth as in the main text; $-4 \leq z \leq 8$ mm).

| | | Hot rod (true 4.00) | | Warm rod (true 2.50) | | Background (true 1.00) | |
| --- | --- | --- | --- | --- | --- | --- | --- |
| Setting | Method | Mean | SD | Mean | SD | Mean | SD |
| $C = 0.50$ | ML | 2.960 | 0.121 | 1.047 | 0.162 | 0.525 | 0.011 |
| | Penalized ML | 4.186 | 0.098 | 1.723 | 0.053 | 1.087 | 0.007 |
| | Bayes | 3.644 | 0.089 | 1.656 | 0.043 | 1.164 | 0.006 |
| | Bayes (no $\Delta\phi$) | 3.641 | 0.099 | 1.642 | 0.042 | 1.165 | 0.006 |
| $C = 0.867$ | ML | 2.921 | 0.079 | 0.955 | 0.139 | 0.529 | 0.008 |
| | Penalized ML | 4.165 | 0.069 | 1.697 | 0.045 | 1.091 | 0.005 |
| | Bayes | 3.613 | 0.075 | 1.642 | 0.048 | 1.167 | 0.005 |
| | Bayes (no $\Delta\phi$) | 3.616 | 0.060 | 1.642 | 0.048 | 1.167 | 0.004 |
| $C = 1.00$ | ML | 2.946 | 0.093 | 1.018 | 0.174 | 0.528 | 0.009 |
| | Penalized ML | 4.165 | 0.078 | 1.704 | 0.044 | 1.091 | 0.005 |
| | Bayes | 3.615 | 0.063 | 1.645 | 0.048 | 1.166 | 0.005 |
| | Bayes (no $\Delta\phi$) | 3.591 | 0.061 | 1.649 | 0.043 | 1.168 | 0.006 |
| Mixed | ML | 2.952 | 0.105 | 0.994 | 0.169 | 0.523 | 0.008 |
| | Bayes | 3.612 | 0.086 | 1.638 | 0.052 | 1.165 | 0.006 |
| | Bayes (no pooling) | 3.634 | 0.081 | 1.642 | 0.030 | 1.166 | 0.006 |

Table S7: Study A: frequentist coverage and mean width of the 95% equal-tailed credible intervals for the ROI contrasts (posterior draws of the ROI means; ratios are free of the global scale).

| | Hot rod / background | | | Warm rod / background | | |
| --- | --- | --- | --- | --- | --- | --- |
| Setting | True | Coverage | Width | True | Coverage | Width |
| $C = 0.50$ | 4.00 | 0.00 | 0.36 | 2.50 | 0.00 | 0.32 |
| $C = 0.867$ | 4.00 | 0.00 | 0.35 | 2.50 | 0.00 | 0.35 |
| $C = 1.00$ | 4.00 | 0.00 | 0.36 | 2.50 | 0.00 | 0.34 |
| Mixed | 4.00 | 0.00 | 0.38 | 2.50 | 0.00 | 0.33 |

own (per-event acceptance moments and dilution factors) and fitted with the sampler of the main text, initialized by 10 ML iterations, with $\delta$ and $\nu$ both halved: thinning halves the data but not the prior, and both exponents act like counts, so halving them keeps the weight of the prior relative to the data as in the full fit. The other half was scored by $\sum_i \log\{f_T(\Delta t_i)S_i + R\bar{q}_i/W\} - \sum_j s_j\lambda_j - R$ at the posterior means of $\boldsymbol{\lambda}$, $R$, $C_c$, $\sigma$ and $\tau$ from the fitted half, where $S_i$ is the expected true-pair density of event $i$ summed over orderings with the azimuthal factor; the score conditional on the number $n$ of held-out events replaces the last two terms by $-n\log(\sum_j s_j\lambda_j + R)$. The two folds were summed. The full data set was fitted with the same settings to give the figures of merit. One setting costs three fits, two of them on half the events. Table S8 lists the results. On the first data set with 70% randoms (true random fraction 0.70; ML 0.707 and $C_{\mathrm{QE}} = 0.948$ on this data set), two earlier remedies for the standard prior failed: fixing the random rate at its ML estimate gave NRMSE 0.460, a hot-rod CRC of 0.11 and $C_{\mathrm{QE}} = 0.617$, because the voxel factor still keeps activity on the lines of response of random pairs, so their flat azimuths still dilute the true component; and halving $\delta$ to 2 gave NRMSE 0.380, CRC 0.30, a random fraction of 0.533 and $C_{\mathrm{QE}} = 0.636$. With $\nu = 0$, an edge exponent of 2 gave NRMSE 0.618 and CRC 1.22. Over all replicates of studies A–C the standard prior's hot-rod CRC falls from 0.70 at 7% to 0.12 at 70% randoms, while the floor-free prior ($\delta = 8$) keeps 1.21–1.33.

Table S8: Floor exponent $\nu$ and edge exponent $\delta$ of the image prior on the first data set of three conditions ($C_{\mathrm{QE}} = 0.867$, 12-ns timing). NRMSE and CRC after least-squares calibration as in the main text; “counts” is the expected number of true events divided by the true number; $\Delta\ell$ and $\Delta\ell_n$ are the summed held-out log-likelihood and the score conditional on the number of held-out events, relative to the best setting of the condition (0 marks the selected setting).

| Prior | NRMSE | hot-rod CRC | bkg. CoV | counts | random frac. | $C_{\mathrm{QE}}$ | $\Delta\ell$ | $\Delta\ell_n$ |
| --- | --- | --- | --- | --- | --- | --- | --- | --- |
| *7% randoms* (true random fraction 0.07, $C_{\mathrm{QE}} = 0.867$) | | | | | | | | |
| standard ($\delta = 4$, $\nu = 2$) | 0.315 | 0.69 | 0.188 | 2.59 | 0.049 | 0.895 | −161,380 | −75,722 |
| $\delta = 8$, $\nu = 0.1$ | 0.470 | 1.29 | 0.313 | 1.09 | 0.061 | 0.905 | −8,196 | −7,801 |
| $\delta = 8$, $\nu = 0.05$ | 0.471 | 1.25 | 0.326 | 1.05 | 0.063 | 0.911 | −4,970 | −4,862 |
| $\delta = 8$, $\nu = 0$ | 0.467 | 1.31 | 0.329 | 1.01 | 0.066 | 0.912 | −2,292 | −2,290 |
| $\delta = 2$, $\nu = 0$ | 0.651 | 1.42 | 0.686 | 1.00 | 0.069 | 0.914 | 0 | 0 |
| $\delta = 4$, $\nu = 0$ | 0.565 | 1.35 | 0.459 | 1.01 | 0.068 | 0.909 | −773 | −773 |
| $\delta = 16$, $\nu = 0$ | 0.429 | 1.18 | 0.271 | 1.02 | 0.064 | 0.909 | −5,091 | −5,078 |
| $\delta = 32$, $\nu = 0$ | 0.435 | 1.11 | 0.300 | 1.04 | 0.062 | 0.908 | −9,648 | −9,585 |
| pen. ML (standard prior) | 0.351 | 0.92 | 0.224 | 2.06 | 0.050 | 0.892 | – | – |
| ML | 0.847 | 1.48 | 1.368 | 1.00 | 0.070 | 0.908 | – | – |
| *30% randoms* (true random fraction 0.30, $C_{\mathrm{QE}} = 0.867$) | | | | | | | | |
| standard ($\delta = 4$, $\nu = 2$) | 0.332 | 0.46 | 0.142 | 3.19 | 0.214 | 0.817 | −155,305 | −69,907 |
| $\delta = 8$, $\nu = 0.1$ | 0.477 | 1.24 | 0.281 | 1.14 | 0.276 | 0.899 | −6,913 | −6,526 |
| $\delta = 8$, $\nu = 0$ | 0.482 | 1.24 | 0.288 | 1.01 | 0.296 | 0.915 | −1,622 | −1,619 |
| $\delta = 2$, $\nu = 0$ | 0.647 | 1.36 | 0.597 | 0.99 | 0.305 | 0.927 | 0 | 0 |
| pen. ML (standard prior) | 0.326 | 0.71 | 0.184 | 2.48 | 0.223 | 0.813 | – | – |
| ML | 0.861 | 1.48 | 1.396 | 0.99 | 0.304 | 0.910 | – | – |
| *70% randoms* (true random fraction 0.70, $C_{\mathrm{QE}} = 0.867$) | | | | | | | | |
| standard ($\delta = 4$, $\nu = 2$) | 0.456 | 0.11 | 0.076 | 6.50 | 0.498 | 0.588 | −156,506 | −71,081 |
| $\delta = 8$, $\nu = 0.5$ | 0.328 | 0.56 | 0.202 | 2.63 | 0.573 | 0.699 | −33,931 | −25,697 |
| $\delta = 8$, $\nu = 0.25$ | 0.357 | 0.86 | 0.271 | 1.90 | 0.611 | 0.775 | −16,082 | −13,806 |
| $\delta = 8$, $\nu = 0.1$ | 0.431 | 1.02 | 0.339 | 1.40 | 0.652 | 0.855 | −6,222 | −5,823 |
| $\delta = 8$, $\nu = 0.05$ | 0.445 | 1.04 | 0.348 | 1.21 | 0.672 | 0.896 | −3,306 | −3,199 |
| $\delta = 8$, $\nu = 0$ | 0.466 | 1.09 | 0.355 | 1.03 | 0.696 | 0.940 | −1,073 | −1,070 |
| $\delta = 2$, $\nu = 0$ | 0.618 | 1.22 | 0.519 | 0.97 | 0.710 | 0.954 | 0 | 0 |
| $\delta = 4$, $\nu = 0$ | 0.517 | 1.22 | 0.374 | 1.00 | 0.704 | 0.952 | −396 | −395 |
| $\delta = 16$, $\nu = 0$ | 0.478 | 1.00 | 0.415 | 1.09 | 0.687 | 0.918 | −2,452 | −2,437 |
| $\delta = 32$, $\nu = 0$ | 0.494 | 0.82 | 0.469 | 1.21 | 0.670 | 0.900 | −5,116 | −5,040 |
| pen. ML (standard prior) | 0.411 | 0.19 | 0.079 | 4.80 | 0.518 | 0.584 | – | – |
| ML | 0.924 | 1.43 | 1.866 | 0.98 | 0.707 | 0.948 | – | – |

# S6 MCMC diagnostics

**Multiple chains.** On the measured data, four chains were started from the 10-iteration ML image multiplied voxel by voxel by independent $\mathrm{Gamma}(4, 1/4)$ factors (mean 1, coefficient of variation 0.5), with dispersed starting values of the scalars ($\sigma$ and $\tau$ scaled by $e^{0.3Z}$, $R$ uniform between 4% and 25% of the events, $C_{\mathrm{QE}}$ uniform on $[0.55, 0.95]$) and different seeds, and run for 1200 iterations each (400 burn-in) with the joint moves described in Section S4. An earlier run of the same model without the joint moves (400 iterations, 150 burn-in) gave the same $\bar{C}_{\mathrm{QE}}$ but split-$\hat{R}$ up to 1.24 for $\sigma$, $\tau$ and $R$, with bulk effective sample sizes of about 20; the joint moves remove that slow mixing. Table S10 gives the rank-normalized split-$\hat{R}$ (the larger of the bulk and folded versions) and the bulk and tail effective sample sizes of Vehtari *et al.* [3], pooled over the four chains, and the Monte Carlo standard error of each posterior mean.

Table S9: Posterior mean, standard deviation and effective sample size (Geyer's initial positive sequence) of the scalar parameters after burn-in, partially collapsed sampler.

| Data | Parameter | Mean | SD | ESS / draws |
| --- | --- | --- | --- | --- |
| Measured | $\bar{C}_{\mathrm{QE}}$ | 0.9170 | 0.0083 | 1577 / 3200 |
| | $C_{\mathrm{QE}}$ (hyper-mean) | 0.9583 | 0.0238 | 754 / 3200 |
| | $\omega$ | 1.0193 | 0.1600 | 1293 / 3200 |
| | $\sigma$ (ns) | 5.3369 | 0.0503 | 978 / 3200 |
| | $\tau$ (ns) | 2.0906 | 0.0719 | 939 / 3200 |
| | $R$ | 43380 | 232 | 2596 / 3200 |
| Simulated ($C_{\mathrm{QE}} = 0.867$) | $\bar{C}_{\mathrm{QE}}$ | 0.8928 | 0.0142 | 63 / 150 |
| | $C_{\mathrm{QE}}$ (hyper-mean) | 0.8870 | 0.0199 | 48 / 150 |
| | $\omega$ | 0.2851 | 0.1740 | 47 / 150 |
| | $\sigma$ (ns) | 4.3066 | 0.0531 | 11 / 150 |
| | $\tau$ (ns) | 3.8627 | 0.0473 | 13 / 150 |
| | $R$ | 7496 | 96 | 116 / 150 |

Table S10: Measured data, four chains with dispersed starting images: rank-normalized split-$\hat{R}$, bulk and tail effective sample sizes and Monte Carlo standard error (MCSE) of the posterior mean after burn-in.

| Parameter | Mean | SD | MCSE | $\hat{R}$ | ESS (bulk) | ESS (tail) |
| --- | --- | --- | --- | --- | --- | --- |
| $\bar{C}_{\mathrm{QE}}$ | 0.9170 | 0.0083 | 0.0002 | 1.001 | 1624 | 2471 |
| $C_{\mathrm{QE}}$ (hyper-mean) | 0.9583 | 0.0238 | 0.0009 | 1.004 | 687 | 1293 |
| $\omega$ | 1.0193 | 0.1600 | 0.0044 | 1.002 | 1309 | 1743 |
| $\sigma$ (ns) | 5.3369 | 0.0503 | 0.0017 | 1.006 | 900 | 1238 |
| $\tau$ (ns) | 2.0906 | 0.0719 | 0.0024 | 1.005 | 905 | 1148 |
| $R$ | 43380 | 232 | 5 | 1.000 | 2594 | 2668 |
| True events | 295659 | 100 | 3 | 1.007 | 836 | 1955 |
| Total activity | 295663 | 560 | 11 | 1.001 | 2582 | 3023 |
| $C_c$, R0–R0 | 0.9383 | 0.0777 | 0.0027 | 1.003 | 838 | 1372 |
| $C_c$, R0–R1 | 0.9338 | 0.0751 | 0.0026 | 1.003 | 818 | 1350 |
| $C_c$, R0–R2 | 0.6639 | 0.0320 | 0.0006 | 1.000 | 2625 | 2819 |
| $C_c$, R1–R1 | 0.9883 | 0.0073 | 0.0002 | 1.001 | 900 | 1910 |
| $C_c$, R1–R2 | 0.9934 | 0.0043 | 0.0001 | 1.004 | 1021 | 1851 |
| $C_c$, R2–R2 | 0.9629 | 0.0348 | 0.0010 | 1.002 | 1104 | 1620 |
| Vial ROI mean | 2.26 | 0.00932 | 0.000795 | 1.017 | 137 | 476 |
| Activity outside $r > 8$ mm | 0.000622 | 1.06e-05 | 6.97e-07 | 1.016 | 230 | 502 |

**Subsamples.** Table S11 repeats the fit on random subsamples of 25% and 50% of the measured events. The width of the credible interval for $\bar{C}_{\mathrm{QE}}$ should scale roughly as the inverse square root of the number of events (Theorem 1). The count rule of Theorem 1 predicts a posterior standard deviation of 0.0126 for $\bar{C}_{\mathrm{QE}}$ from the 295,659 true events and $\mathbb{E}m^2 = 0.043$ of the measured data; the sampler gives 0.0083. With the joint moves every monitored quantity has split-$\hat{R} \leq 1.017$, bulk effective sample size at least 137 and tail effective sample size at least 476 (Table S10); the Monte Carlo standard error of $\bar{C}_{\mathrm{QE}}$ is 0.0002. These are diagnostic checks, not a guarantee of convergence.

Table S11: Measured data: entanglement degree from random subsamples and from all events (Bayes posterior mean and 95% credible interval; ML with $\pm 1.96$ conditional standard errors).

| Data | Events | Bayes $\bar{C}_{\mathrm{QE}}$ | 95% CrI | ML $\hat{C}_{\mathrm{QE}}$ ($\pm 1.96$ SE) |
| --- | --- | --- | --- | --- |
| 25% subsample | 84,761 | 0.925 | [0.886, 0.970] | $0.913 \pm 0.046$ |
| 50% subsample | 169,522 | 0.912 | [0.886, 0.937] | $0.912 \pm 0.033$ |
| All events | 339,043 | 0.917 | [0.900, 0.933] | $0.919 \pm 0.023$ |

# S7 Relation to other uses of entanglement information

Table S12 places the method among selected existing approaches; it is not a claim of priority over all QE reconstruction or imaging studies. It is a reconstruction model; it does not replace detector studies such as [4, 5], whose quantification of $\Delta\phi$ error versus crystal size is exactly the input that the dilution $\kappa_i$ needs for another scanner.

Table S12: How entanglement information is used.

| Approach | Use of $\Delta\phi$ | Not modelled |
| --- | --- | --- |
| Hard window + MLEM [6, 7] | keep $70^\circ \le \Delta\phi \le 110^\circ$, reconstruct survivors | remaining randoms, $\Delta\phi$ resolution, Compton order, $C_{\mathrm{QE}}$ |
| Image subtraction [8] (as described in [4]) | scale and subtract images of near-$90^\circ$ and near-$0^\circ$ coincidences with simulation-derived rates | event-level likelihood, uncertainty |
| Feasibility simulation [4, 5] | enhancement ratio, $\Delta\phi$ error versus crystal size, sensitivity after $\theta/\Delta\phi$ cuts | reconstruction (order from simulation truth) |
| High-activity combined event imaging [9] | conventional and polarization-correlated event classes | distinct from joint latent-order polarization estimation |
| First in-human QE imaging [2] | simultaneous uptake and regional polarization estimates (preprint) | distinct from the present Bayesian working likelihood |
| This work | Pryce–Ward mark in the list-mode likelihood, with $\kappa_i$, $\rho_{io}$, latent order and EMG time mark | attenuation, scatter, positron range, normalization (Section VI of the main text) |

# S8 Data processing and code

The analysis code depends only on NumPy, SciPy and pandas and consists of: a library with the scanner geometry (crystal positions from the vendor's crystal map), the projector, the physics features, the timing model, the ML and penalized-ML comparator, the Gibbs sampler and their region-level versions (`lib_code.py`); the event simulator (`sim_code.py`); the single-side Monte Carlo of the acceptance moment (`accept_code.py`); the task runner of the simulation studies (`runner_code_v4.py`); and the scripts that produce every figure and table and write every number quoted in the main text and in this supplement as LaTeX macros. A notebook runs the studies in parallel and another applies the same methods to the high-activity Geant4 runs with frozen figures of merit; the high-activity results are not part of this paper; the Geant4 truth checks of Section V of the main text and Section S13 were run with the scripts `truth_check.py` and `truth_check_sep.py`.

*Configuration and seeds.* All settings of the simulation studies are held in one configuration whose hash is the tag `v5_2dc2d6`; every fitted result carries it. Data set $r$ of setting $s$ is simulated

with the seed $10^4\,\mathrm{id}(s) + r$ (setting identifiers 1–4 for study A, 10–12 for study B, 20–23 for study C), the samplers use seed $r$, and the class scales $\eta_c$ were estimated on two further data sets with $C_{\mathrm{QE}} = 0$ and seeds 778 and 779, so the calibration and evaluation data sets do not overlap. The results comprise 80 fits in study A, 60 in study B, 40 in study C, 6 diagnostic runs (four chains and two thinning checks) and 120 fits with the floor-free prior (four methods per fit in studies A–C). Half of them were computed on a Linux server and half on a 24-core Windows 11 workstation (Python 3.14, NumPy 2.4, SciPy 1.18) with the same code and seed scheme; the sensitivity images of the two machines agree to $4 \times 10^{-16}$ relative error and the truth images exactly.

*Run time.* One simulated data set with its four fits (ML, penalized ML, Bayes with and without $\Delta\phi$) takes 15–30 minutes on one CPU core and about 2.5 GB of memory; a fit with the floor-free prior about 5 minutes. With 15 fits running at once on the workstation, a data set took 32–74 minutes and a floor-free fit 16–28 minutes, and its 150 fits about 6 hours. The fits are independent and were run in parallel processes.

*Measured data.* For each event, the measured data contain the four crystal identifiers, the four energies, the two scattering angles, the order in which the hits were recorded, the offset-corrected $|\Delta t|$ and $\Delta\phi$. We recompute $\Delta\phi$ for each Compton order from the crystal positions and reproduce the recorded value to within $5 \times 10^{-5}$ degrees.

# S9 Extended background

This section gives the background that the main text summarizes in its introduction.

Radiotheranostics pairs a diagnostic and a therapeutic radiopharmaceutical and relies on quantitative imaging for patient selection, treatment planning and dosimetry [10, 11]. Several positron emitters used in this setting are far from ideal for PET. Non-pure emitters such as $^{124}\mathrm{I}$, $^{86}\mathrm{Y}$ and $^{89}\mathrm{Zr}$ emit prompt gammas that create spurious coincidences and require dedicated corrections [12, 13], and post-therapy $^{90}\mathrm{Y}$ PET works with very few true coincidences and a high random fraction [14, 15]. Such backgrounds can have different polarization distributions; QE information may assist their discrimination, but a flat law for every background is not guaranteed: Romanchek *et al.* [4] showed in GATE simulations of a CZT scanner that QE filtering can address prompt-gamma coincidences of dual-emission isotopes, and quantified how detector resolution degrades the $\Delta\phi$ estimate; for gamma-positron imaging the same group found that the mean absolute $\Delta\phi$ error grows from $6.8^\circ$ to $15.3^\circ$ as the detector resolution coarsens from 1 to 8 mm [5]. Their study also stated the limits of filtering. Event-by-event discrimination on $\Delta\phi$ alone performs poorly, hard thresholds on $\theta$ and $\Delta\phi$ cost much of the sensitivity, and better ways of using the QE information in reconstruction remain to be developed [4]. Machine-learning classification of events [16] and image-level subtraction of $\Delta\phi$-gated images [8] are two such ways; both act before or after reconstruction rather than inside it. Event-level studies agree that $\Delta\phi$ is a weak discriminator on its own: in CZT detectors, adding $\Delta\phi$ to the energy features raised the classification AUC only from 0.85–0.95 to 0.87–0.95 [16], and entanglement and Compton kinematics have been compared directly for scatter discrimination [17]. Whether information this weak for a single event becomes useful when aggregated over many events inside a joint statistical reconstruction is the question this paper addresses.

QE-PET imaging with the GAGG/SiPM Compton-PET systems of the University of Tokyo [6, 18–20] and with the Zagreb demonstrator [7, 21] has mostly selected events by a hard window (for example $70^\circ < \Delta\phi < 110^\circ$) and reconstructed the survivors by maximum-likelihood expectation maximization (MLEM) [22]. Monte Carlo studies have assessed what entanglement-based selection can gain under realistic detector conditions [20]. Makek *et al.* imaged $^{68}\mathrm{Ge}$ rods ($2 \times 45$ MBq) and a NEMA NU-4 phantom (378 MBq) with a single-layer GAGG demonstrator [9]: polarization-

correlated Compton events had a 12–18% higher signal-to-random ratio than single-pixel events in the coincidence-time spectrum, a spatial resolution of 3.6–4.9 mm against 2.5 mm, and an estimated potential sensitivity gain of up to 10% when the two event classes were merged after delayed-window randoms subtraction. The roadmap of Moskal *et al.* and the review of Shimazoe and Uenomachi distinguish background reduction from polarization-based biomarkers [23, 24]. In contrast to event selection, classification and post-reconstruction modulation mapping, our focus is joint inference with a continuous azimuthal working likelihood, latent Compton order and explicit statistical uncertainty. We do not claim the first QE image or the first simultaneous activity and polarization image. Caradonna *et al.* recently quantified ideal coincidence-conditioned Compton-modulation recovery under a Bell-state model [25]; our count rules concern a distinct estimation problem with detector dilution and uncertain coincidence origin.

Complementary quantum-sensitive observables include positronium lifetime, for which the hypoxia studies of Takyu and Yamaya and the PennPET phantom results of Huang and Qi establish important feasibility benchmarks [26, 27], and direct three-photon ratio imaging with pure positron emitters, demonstrated by Fujimoto *et al.* [28, 29]. These are distinct physical observables; combining them with calibrated polarization estimates is a future multichannel research direction, not a demonstrated endpoint of this study.

# S10 Model details

**Normalized response.** For clarity, a fully normalized selected-event model would define nonnegative response kernels $K_j(y; C, \xi)$ on the common recorded-hit space $y$, including detector nuisance parameters $\xi$, and a normalized background kernel $K_R(y; \xi)$. Its intensity is $\Lambda(y) = \sum_j \lambda_j K_j(y; C, \xi) + R K_R(y; \xi)$ and its compensator is $\sum_j \lambda_j S_j(C, \xi) + R$, where $S_j = \int K_j(y; C, \xi)\, dy$. A sum over latent orders is inside $K_j$, not over four independent observations. If selection changes with polarization or detector calibration, $S_j$ can depend on $C$ and $\xi$; their updates then require the compensator. The implemented path-length model uses fixed $s_j$ as a working approximation to $S_j$. Thus its posterior intervals quantify uncertainty conditional on that approximation, not full detector-model uncertainty. The normalized response is a proposed extension, not the model used to generate the reported figures.

**Azimuthal angle (Pryce–Ward)** The observed density of $\Delta\phi$ is the product of the acceptance $\varepsilon_{io}(\Delta\phi)$ of the event's geometry under ordering $o$ and the physical law (1), blurred by the finite crystals. By Proposition S2, the blur multiplies the modulation by the per-event dilution

$$\kappa_i = \mathbb{E}\bigl[\cos 2(\Delta\phi^{\text{true}} - \Delta\phi_i^{\text{obs}})\bigr], \tag{S3}$$

which we compute by Monte Carlo for each ordering $o$, with the four interaction points of that ordering uniform within their crystals and *signed* azimuth differences (32 draws per event and ordering; Lemma S1). With $m_i(o) = \kappa_{io} A(\theta_A(o)) A(\theta_B(o))$,

$$\begin{aligned} g_T(\Delta\phi \mid o) &= \frac{\varepsilon_{io}(\Delta\phi)\,[1 - C_{c(i)} m_i(o) \cos 2\Delta\phi]}{\bar{\varepsilon}_{io}\,[1 - C_{c(i)} m_i(o) \rho_{io}]}, \\ g_R(\Delta\phi) &= \frac{\varepsilon_{io}(\Delta\phi)}{\bar{\varepsilon}_{io}}, \end{aligned} \tag{S4}$$

where $\rho_{io} = \int \varepsilon_{io} \cos 2\Delta\phi / \int \varepsilon_{io}$ is the acceptance moment and $c(i)$ is the ring-pair class of event $i$. The implemented working likelihood drops the acceptance factor outside the modulation ratio.

This is exact only if the normalized acceptance is common to all candidate orderings and origins at the recorded mark (Proposition S3); equal angles alone are insufficient. For uncorrelated photons the two sides of an event are independent given its line of response, so the moment factorizes, $\rho_{io} = c_A c_B + s_A s_B$, where $(c_S, s_S)$ is the mean of $(\cos 2\psi_S, \sin 2\psi_S)$ and $\psi_S$ the azimuth of side $S$'s measured scattering-plane normal about the line of response, in a frame common to both sides. We compute $(c_S, s_S)$ for every event, side and ordering by a Monte Carlo of that side alone (64 draws): the first interaction uniform in the scatter crystal, the Compton angle equal to the ordering's energy-derived angle, a uniform true azimuth and an exponential path of the scattered photon, accepted if it ends in another crystal of the same module, with $\psi_S$ taken from crystal centres as for the data. The model as first specified instead estimated one moment per module pair by event mixing (side $A$ of one event with side $B$ of another); pairing sides with different lines of response does not reproduce the acceptance of a given event, and on Geant4 data of known $C_{\mathrm{QE}}$ the mixing moment added modulation that does not depend on $C_{\mathrm{QE}}$ (Section V). The single-side Monte Carlo reproduces the acceptance of our simulator, including its dependence on the emission point (Section IV), but it simplifies the photon transport of the real scanner and over-corrects Geant4 data; for scanner data we therefore set $\rho_{io} = 0$ and absorb the acceptance of the on-axis source into the Geant4 calibration (Section V). The dilution (7) with uniform interaction points is itself approximate. On a simulated data set with $C_{\mathrm{QE}} = 0$, where the true azimuths are known, the modulation transferred to the observed angles, $\mathbb{E}[\cos 2\Delta\phi^{\mathrm{true}} \cos 2\Delta\phi^{\mathrm{obs}}]/\mathbb{E}[\kappa \cos^2 2\Delta\phi^{\mathrm{obs}}]$, was 1.076 overall but depended on the obliquity of the line of response: 1.385 for pairs between the two outer rings and 0.920 within the central ring; $A(\theta_A)A(\theta_B)$ at the energy-derived angles overstated the true product by a factor 0.987. Fits to our simulator therefore multiply $m_i(o)$ by an analyzing-power scale $\eta_c$ for the ring-pair class of the event, $\eta_c = \mathbb{E}[xy]/\mathbb{E}[x^2]$ over the true pairs of two independent data sets with $C_{\mathrm{QE}} = 0$, where $x = \sum_o \pi_i(o) m_i(o) \cos 2\Delta\phi_i(o)$ is the modulation the model predicts per unit $C_{\mathrm{QE}}$ and $y = A(\theta_A)A(\theta_B) \cos 2\Delta\phi^{\mathrm{true}}$ the simulated one: $\eta_c = 1.053$, 1.259, 0.935 and 1.051 for ring pairs 0–1, 0–2, 1–1 and 1–2. Within the fitted model the coefficient is bounded by one, and the modulation factors must satisfy $|C m_i(o)| < 1$. For scanner data, the Geant4 scale is applied after fitting, not inside a physically constrained calibration model (Section V); the rescaled coefficient can therefore exceed one as a discrepancy diagnostic. Romanchek *et al.* and Shoop *et al.* reported the error of $\Delta\phi$ as a function of crystal size [4, 5]; $\kappa_i$ carries the same effect into the likelihood, event by event.

**Mixed populations** When regions $r = 1, \ldots, G$ of a given segmentation (for example from CT or MR) may differ in entanglement, the index moves from the event to its origin: a true event from voxel $j$ has degree $C_{r(j)}$, with $\operatorname{logit} C_r \sim \mathcal{N}(\operatorname{logit} C_{\mathrm{QE}}, \omega^2)$ as in (11). Because the origin is latent, $h_i(o)$ becomes $h_i(o, r)$ and $V_{io}$ splits into regional projections $V_{ior} = \sum_{j \in r} P_{k_i(o)j} \lambda_j$; the sampler and the maximum-likelihood comparator are otherwise unchanged.

**Timing and randoms** $\sigma \sim \mathrm{LN}(\log(12.1/2.355), 0.3^2)$ from the measured 12.1-ns coincidence resolution, $\tau \sim \mathrm{LN}(\log 2, 1)$ and $R \sim \mathrm{Gamma}(0.5, 10^{-9})$. Fig. S1 shows the hierarchy.

**Posterior computation.** We augment each event with $z_i \in \{\mathrm{random}\} \cup \{(o, j)\}$, its latent origin [30]. Conditioning the scalar parameters on $\boldsymbol{z}$ would make them mix slowly, because the event labels carry most of the information about them [31, 32]. Algorithm 1 therefore updates $(C_c, C_{\mathrm{QE}}, \omega, \sigma, \tau)$ by Metropolis steps on the likelihood with $\boldsymbol{z}$ and the orderings integrated out, which costs only four projections per event per iteration, then draws $\boldsymbol{z}$, and then the conjugate image, edge and randoms blocks. Two joint moves, a common shift of all $\operatorname{logit} C_c$ and $\operatorname{logit} C_{\mathrm{QE}}$ and

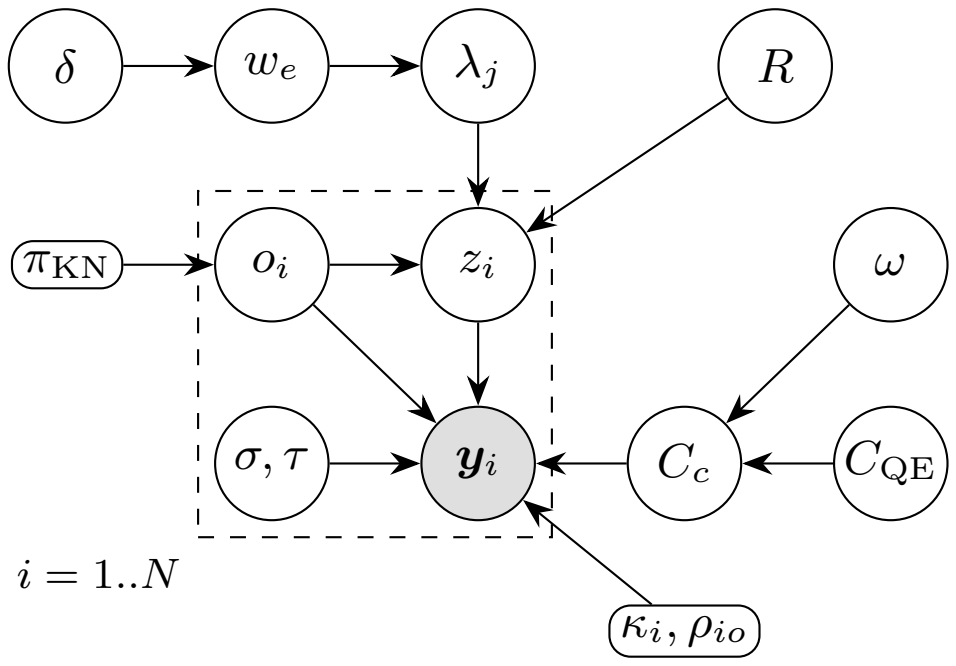


Figure S1: Directed acyclic graph of the model. Shaded: observed marks $\boldsymbol{y}_i$ = (crystals, energies, $|\Delta t_i|$, $\Delta\phi_i$). $z_i$: latent origin (random, or voxel $j$); $o_i$: latent Compton order with Klein–Nishina prior; boxes: fixed physics inputs (ordering prior, crystal-size dilution $\kappa_i$, acceptance moments $\rho_{io}$).

a common rescaling of $\omega$ and the class deviations, remove the slow direction of the hierarchical prior (Section S4). This is a partially collapsed Gibbs sampler with the stationary distribution of the full posterior (Proposition S8). Proposal scales adapt during burn-in only. We initialized $\boldsymbol{\lambda}$ with 10 iterations of the maximum-likelihood algorithm below and ran 3200 iterations, discarding 0 and keeping every second image draw. On the measured data the effective sample size of $\bar{C}_{\mathrm{QE}}$ was 1577 of 3200 draws (Table S9), against 5 for a sampler that conditions on $\boldsymbol{z}$.

**Choosing the floor exponent.** We do not estimate the floor exponent $\nu$ jointly with the image, because its normalizing constant is intractable in the implemented approach (the voxel factor in (10) is not normalized in $\nu$ in closed form); we choose it by cross-validation on the list. Independent thinning of a Poisson process gives independent Poisson processes [33]: assigning each event to one of two halves with probability $1/2$ splits the data set into two independent realizations of the same model with intensities $\boldsymbol{\lambda}/2$ and $R/2$ and with unchanged marks. For each candidate $\nu$ we fit the sampler to one half, with $\delta$ and $\nu$ halved, and score the other half by its log-likelihood (5) at the posterior means of $\boldsymbol{\lambda}$, $R$, $C_c$, $\sigma$ and $\tau$, swap the halves, and add the two scores; the selected $\nu$ maximizes the sum. The held-out score rewards a fit that predicts where and when new events fall, including how many of them are random pairs; a floor that places activity on lines of response where no true events fall lowers it. Each candidate costs two fits on half the data, and the final fit uses all events. The same score can be used for $\delta$. This is the data-thinning device for Poisson data [34, 35], applied to the list-mode likelihood with its marks. Halving the prior exponents is a regularization-scaling convention, not a consequence of thinning: thinning halves the data, and halving the prior keeps the ratio of prior to data as in the full fit. We did not test other scalings. The cross-validation selects $\nu$; it did not select $\delta$ (it preferred $\delta = 2$, the weakest smoothing tested), which we set by the image-quality aim.

**Comparison methods.** A fair comparison has to hold the likelihood fixed, so the main comparator is the maximum-likelihood (ML) estimate under exactly the likelihood (5) of the Bayesian model: the same system matrix, latent Compton order, folded-EMG time mark, Pryce–Ward azimuthal mark with class-level (or region-level) $C_c$, and randoms component. We compute it by an expectation–conditional-maximization (ECM) algorithm [36]: every iteration applies the EM updates of $\boldsymbol{\lambda}$ and $R$ on the augmentation $\boldsymbol{z}$, and every tenth iteration maximizes the log-likelihood over each $C_c$ and over $(\sigma, \tau)$ with the image held fixed, so the likelihood never decreases. ML starts from a uniform image and runs 300 iterations without early stopping; the last iteration changed the

log-likelihood by 0.08 on the main simulated data set and by 0.03 on the measurement. The two estimators therefore differ only in the prior (Remark S3) and in reporting the posterior mean rather than the maximum. Three further estimators separate these effects. *Penalized ML* maximizes the same likelihood plus the log of the gamma-MRF prior (9) (joint MAP of $\boldsymbol{\lambda}$ and $\boldsymbol{w}$ by the same ECM steps, with the M-step $\lambda_j = (\hat{n}_j + \delta d_j + a_0 - 1)/(s_j + \epsilon + \sum_{e \ni j} w_e^{-1})$ and $w_e = (\lambda_a + \lambda_b)/(\delta + 1)$), with ML scalar updates rather than the Bayesian scalar priors; this comparator does not isolate posterior averaging alone [37, 38]. *Bayes (no $\Delta\phi$)* uses the same model with the azimuthal mark switched off ($m_i \equiv 0$), which isolates the contribution of the entanglement information. In the mixed population, *Bayes (no pooling)* gives each regional degree an independent Beta prior instead of the hierarchy, which isolates the effect of borrowing strength across regions. Conventional list-mode MLEM [22, 39] with one fixed Compton order, no randoms model and a $70^\circ \leq \Delta\phi \leq 110^\circ$ window [6, 7] uses a different likelihood and different data; we report it in Table S4 only as a reference to current practice. The image grid is $25 \times 25 \times 31$ voxels of 1.6 mm (half the crystal pitch) covering $|x|, |y| \leq 20$ mm and $|z| \leq 24.8$ mm, with voxel centres on the 1.6-mm lattice where LORs between crystal centres cross the axis (a grid whose voxel boundaries fall on that lattice produces a strong axial ripple); the system matrix was computed by ray sampling at 0.4-mm steps.

**Simulation design and figures of merit.** An event-level simulator of the same geometry (Section S3) drew emission points from a phantom made of a uniform background cylinder (radius 12 mm, $-10 \leq z \leq 14$ mm, relative activity 1), a hot rod (radius 3 mm at $x = -5$ mm, total 4) and a warm rod (radius 2 mm at $(5.5, 1.5)$ mm, total 2.5), both spanning $-6 \leq z \leq 10$ mm. Each back-to-back pair was tracked to its first interaction in a module, the two Compton angles were drawn from the Klein–Nishina marginal and their azimuthal difference from (1) with a set $C_{\mathrm{QE}}$, the scattered photon was absorbed after an exponential path, and both hits were pixelated. Energies were blurred (7.45% FWHM at 511 keV), and the measured selection was applied. True coincidence times were Gaussian ($\sigma = 4.6$ ns) plus a Laplace time-walk difference ($\tau = 3.4$ ns); random pairs combined single-side events of different decays with uniform $|\Delta t|$ at a 7% random fraction. The simulator draws the azimuthal difference with an acceptance bound that depends neither on the Compton angles nor on $C_{\mathrm{QE}}$, so the Compton angles keep their Klein–Nishina distribution for every degree, and it sets the random fraction after the timing selection (Section S3). Three replicate studies measure bias, variance and mean squared error (MSE), which one data set cannot; every data set was reconstructed by all comparators of Section III-G. *Study A* varies the entanglement: 20 independent data sets (about 150,000 events each, 7% randoms) in each of four settings. *Study B* varies the background: random fractions of 30%, 50% and 70% at $C_{\mathrm{QE}} = 0.867$, 20 replicates per condition, with the number of emissions scaled so that the total number of events stays about the same, which is the regime of non-pure positron emitters. *Study C* crosses the timing resolution (2 and 20 ns FWHM, against about 12 ns by default) with random fractions of 30% and 70%, using ten replicates per condition. The first data set of the water setting of study A also serves as the main data set (153,709 events) for the contrast–noise trade-off and the sensitivity to $\delta$. The entanglement degrees follow the predictions of Moskal [1] and the first in-human measurement [2]. Three single-population settings give the whole phantom one degree: $C_{\mathrm{QE}} = 0.50$ (separable), 0.867 (water) and 1.00 (maximal). In the mixed-population setting, the background has the degree of water (0.867), the hot rod 0.79 (the in-human value for the liver, an organ with high $^{68}$Ga-DOTA-TATE uptake) and the warm rod 0.890 (adipose tissue); the photon pairs inherit the degree of the region where they are emitted, and both methods estimate one degree per region (Section III) with the phantom segmentation given, as from CT. The prior mean of $C_{\mathrm{QE}}$ (0.867) equals the truth only in the water setting, so the other settings test the prior as well. ML and penalized ML ran 300 ECM iterations

Table S13: Measurement and event selection (from the data README)

| Item | Value |
| --- | --- |
| Date, duration | 15 Sep 2026, 2 h (0–7202.5 s) |
| Source | F-18, 2.86 MBq at start, 0.317 mL in conical vial |
| Liquid extent | on axis, $z = -3$ to $+12$ mm (nominal) |
| Scanner | 3 rings $\times$ 8 modules $\times$ $8 \times 8$ GAGG(Ce) |
| Crystal | $2.5 \times 2.5 \times 9$ $mm^3$, pitch 3.2 mm, $R = 42.2$ mm |
| Energy resolution | 7.45% FWHM at 511 keV |
| Coincidence time resolution | 12.1 ns FWHM |
| Stage 1 (in module) | 2 hits $\geq$120 keV, $\lvert\Delta t\rvert \leq$15 ns, sum 459.9–562.1 keV, $\theta$ 70–121$^\circ$ |
| Stage 2 (between modules) | $\lvert\Delta t\rvert \leq$20 ns, no $\Delta\phi$ cut |
| QE-PET events | 339,043 |

and the sampler 250 iterations (100 burn-in) per data set.

*Figures of merit.* For each setting and method, one calibration constant (least squares of the replicate-mean image to the truth inside the phantom cylinder) puts the replicates on the activity scale of the truth without changing their relative spread. The voxel-wise bias, variance and MSE over replicates are summarized inside the cylinder as root-mean-square (RMS) bias, RMS standard deviation (SD) and RMSE, relative to the mean true activity; region-of-interest (ROI) means are reported for the two rods and the background. For $C_{\mathrm{QE}}$ we report the bias, SD and RMSE of the point estimates (ML: final ECM value; Bayes: posterior mean) and the coverage of nominal 95% intervals (ML: Wald interval with the standard error from the observed information of $C_{\mathrm{QE}}$ given the other parameters; Bayes: equal-tailed credible interval). At $C_{\mathrm{QE}} = 1$ the truth lies on the boundary of the parameter space, where no two-sided interval inside $[0, 1]$ can contain it; there we report the coverage of one-sided 95% intervals $[L, 1]$ ($L$: the 5th posterior percentile, or the ML estimate minus 1.645 standard errors). For the images we also report the coverage of 95% credible intervals for the hot-rod/background and warm-rod/background contrast ratios, which are free of the global activity scale. The contribution of the azimuthal mark is measured by the paired relative gain $G_{\mathrm{QE}} = 1 - \mathrm{NRMSE}_{\mathrm{Bayes}}/\mathrm{NRMSE}_{\mathrm{Bayes,\,no}\,\Delta\phi}$, computed per data set and averaged, with a 95% $t$-interval over data sets.

# S11 Model derivations

Throughout, a true event has azimuthal density $g_T$ and a random event $g_R$ as in (8), and assume $|m| < 1$ for the idealized mark laws. Proofs of standard facts are brief; Section S4 gives the full conditionals.

**Proposition S1** (Folded EMG time law)**.** *Let $\Delta t = \varepsilon + \tau_A - \tau_B$ with $\varepsilon \sim \mathcal{N}(0, \sigma^2)$ and $\tau_A, \tau_B$ independent exponential with mean $\tau$, all independent. Then $\Delta t$ has density $\frac{1}{2}\mathrm{EMG}(x) + \frac{1}{2}\mathrm{EMG}(-x)$, and $|\Delta t|$ restricted to $[0, W]$ has density $f_T$ of (6).*

*Proof.* $\tau_A - \tau_B$ has the Laplace density $(2\tau)^{-1} e^{-|x|/\tau} = \frac{1}{2}\{\tau^{-1} e^{-x/\tau} \mathbb{1}_{x>0}\} + \frac{1}{2}\{\tau^{-1} e^{x/\tau} \mathbb{1}_{x<0}\}$, a mixture of an exponential and a reflected exponential. Convolution with $\mathcal{N}(0, \sigma^2)$ is linear and maps the first component to $\mathrm{EMG}(x)$ and, by symmetry of the Gaussian, the second to $\mathrm{EMG}(-x)$.

The density of $|\Delta t|$ is the sum of the density at $\pm d$, and conditioning on $|\Delta t| \leq W$ divides by $\int_{-W}^{W} \mathrm{EMG}$. □

**Proposition S2** (Dilution of the azimuthal modulation)**.** *Let $\Delta\phi^{\mathrm{obs}} = \Delta\phi + \xi$, where $\Delta\phi$ follows (1) and the error $\xi$ is independent of $\Delta\phi$ with $\mathbb{E}\sin 2\xi = 0$. Then, before acceptance, $\Delta\phi^{\mathrm{obs}}$ has density proportional to $1 - C_{\mathrm{QE}}\,\kappa A_A A_B \cos 2\Delta\phi^{\mathrm{obs}}$ with $\kappa = \mathbb{E}\cos 2\xi$.*

*Proof.* The density of $\Delta\phi^{\mathrm{obs}}$ is $\mathbb{E}_{\xi}[1 - C_{\mathrm{QE}} A_A A_B \cos 2(\Delta\phi^{\mathrm{obs}} - \xi)]/(2\pi)$. Expanding $\cos 2(a - \xi) = \cos 2a \cos 2\xi + \sin 2a \sin 2\xi$ and using $\mathbb{E}\sin 2\xi = 0$ gives the claim. □

**Lemma S1** (Unsigned angles over-state the dilution factor)**.** *Let $\phi, \phi' \in (-\pi/2, \pi/2]$ be signed azimuth differences with $|\phi' - \phi| \leq \pi/2$, and let the recorded angle be the unsigned $|\phi|$. Then $\cos 2(|\phi'| - |\phi|) \geq \cos 2(\phi' - \phi)$, so $\kappa$ computed from unsigned angles is at least the correct one.*

*Proof.* By the reverse triangle inequality $\big||\phi'| - |\phi|\big| \leq |\phi' - \phi| \leq \pi/2$, and $x \mapsto \cos 2x$ is decreasing in $|x|$ on $[0, \pi/2]$. Equality fails whenever $\phi$ and $\phi'$ have opposite signs, which happens most often for scattering planes that are nearly parallel, i.e. near the recorded $0^\circ$ and $180^\circ$. □

**Proposition S3** (Conditional acceptance and ordering)**.** *For a fixed order and non-azimuthal covariates, let $a_o(\phi)$ be a normalized reference azimuthal density, $u = \cos 2\phi$ and $\rho_o = \int a_o(\phi) u\, d\phi$. Under the common-reference assumption the true mark has density $a_o(\phi) h_o(C)$, where $h_o(C) = (1 - C m_o u)/(1 - C m_o \rho_o)$, and the random mark has density $a_o(\phi)$. At an observed event, the factor $a_o(\phi_o)$ can be omitted from the order mixture only when it is common to orders, or when its order-specific values have already been absorbed into the corresponding baseline event weights. If the two sides are conditionally independent in a common LOR frame, $\rho_o = c_A c_B + s_A s_B$.*

*Proof.* Integrating $a_o(1 - C m_o u)$ gives $1 - C m_o \rho_o$, which is positive for $|C m_o| < 1$. The event sum has terms $a_o(\phi_o) B_o(C)$; a common factor may be removed, whereas different factors change the relative weights unless explicitly retained. Equality of $\phi_o$ does not imply equality of $a_o$. The identity for $\rho_o$ follows by expanding $\cos 2(\psi_A - \psi_B)$ and taking expectations under conditional independence. □

**Proposition S4** (Conditional identifiability with known order)**.** *Assume the reference density, modulation and all nuisance parameters are fixed. In a positive-probability stratum with known order, $m \neq 0$, positive true-event probability and nonconstant $u = \cos 2\phi$ on the support, the conditional true/random mixture identifies a common $C$ on $[0, 1]$, provided $|Cm| < 1$. For a flat common reference with latent orders, identifiability also holds if the summed true-event modulation coefficient is nonzero on a set of positive measure.*

*Proof.* In the known-order case the fixed random contribution cancels when comparing two candidate densities. The true-density ratio is $(1 - Cmu)(1 - C'm\rho)/\{(1 - C'mu)(1 - Cm\rho)\}$. Equality implies $(C - C')m(u - \rho) = 0$ almost everywhere, hence $C = C'$. With flat acceptance the event factor for a common $C$ has form $B(y) - CD(y)$, where $D(y) = \sum_o b_o(y) m_o \cos 2\phi_o$, and $b_o$ denotes the nonnegative baseline true-event weight. Equality of intensities forces $(C - C')D(y) = 0$; the stated noncancellation condition gives injectivity. For a normalized conditional density this argument requires a $C$-independent integrated intensity, as assumed here. Neither argument proves joint identifiability of voxel intensities, class-specific coefficients and calibration parameters in the working likelihood. □

*Remark* S1 (Partial identifiability). Proposition S4 is conditional. From the azimuthal marks alone, with flat acceptance and a random fraction $r$, the angular density is

$$\{1 - (1-r)\kappa A_A A_B C \cos 2\Delta\phi\}/(2\pi),$$

which identifies only the product $(1-r)\kappa C$. The time marks identify $r$ if the true and random timing densities are known and distinct; with estimated timing parameters additional identifiability conditions are needed. The assumed $\kappa$ is a detector-response input, not known from geometry alone; an error in $\kappa$ therefore passes one-to-one into $C$, which is why we report $C_{\mathrm{QE}}$ as an effective, detector-corrected degree and give its sensitivity to the detector model (Table S2). With nuisance parameters $\boldsymbol{\eta}$ (image, randoms, timing, calibration) the information on $C$ is the efficient information $I_{CC} - I_{C\eta} I_{\eta\eta}^{-1} I_{\eta C}$, which is at most the value of Theorem S1; the count rule (12) is therefore an idealized benchmark for known nuisance parameters.

**Theorem S1** (Information on $C_{\mathrm{QE}}$ and count rule)**.** *For a true event with fixed modulation $m$ and uniform acceptance (not merely a zero second harmonic), the Fisher information about $C$ is*

$$i(C;m) = \frac{1}{C^2}\Big(\frac{1}{\sqrt{1-C^2m^2}} - 1\Big) = \frac{m^2}{2} + O(m^4). \tag{S5}$$

*At $C = 0$ the expression is defined by continuity as $m^2/2$. For $N_T$ independent true events with modulations $m_i$, $I(C) = \sum_i i(C;m_i) \approx \frac{1}{2} N_T \mathbb{E}m^2$, which gives (12).*

*Proof.* With $u = \cos 2\Delta\phi$ and density $(1 - Cmu)/(2\pi)$, the score is $-mu/(1 - Cmu)$ and $i = \mathbb{E}[m^2u^2/(1 - Cmu)^2] = \frac{1}{2\pi}\int_0^{2\pi} \frac{m^2u^2}{1-Cmu} d\Delta\phi$. Writing $\frac{m^2u^2}{1-Cmu} = -\frac{mu}{C} - \frac{1}{C^2} + \frac{1}{C^2(1-Cmu)}$ and using $\frac{1}{2\pi}\int_0^{2\pi} \frac{d\phi}{1-a\cos 2\phi} = (1-a^2)^{-1/2}$ for $|a| < 1$ gives the closed form; its expansion in $m$ gives $m^2/2$. Information adds over independent events. $\square$

**Corollary S1** (Information when the event origin is uncertain)**.** *Let $p(X)$ be the probability that an event with non-azimuthal marks $X$ (time, energies, geometry) is a true pair, and let random pairs have a flat azimuthal law. If $p(X)$ and $m(X)$ do not depend on $C$, the azimuthal density given $X$ is $\{1 - p(X)Cm(X)\cos 2\Delta\phi\}/(2\pi)$, and the information about $C$ is*

$$\begin{aligned} i_{\mathrm{obs}}(C \mid X) &= \frac{1}{C^2}\Big(\frac{1}{\sqrt{1-p(X)^2C^2m(X)^2}} - 1\Big) \\ &= \frac{p(X)^2m(X)^2}{2} + O(m^4), \end{aligned} \tag{S6}$$

*so $N$ events give $I_N(C) \approx \frac{1}{2}\sum_i p_i^2 m_i^2$ and the count rule becomes $N \approx 2/(\sigma_C^2\, \mathbb{E}p^2m^2)$. On the measured data, with $p$ from the time mark alone, $\mathbb{E}p^2m^2 = 0.038$, a fraction 0.90 of $\mathbb{E}m^2$.*

*Proof.* Theorem S1 with $m$ replaced by $p(X)m(X)$; the score is $-pmu/(1-pCmu)$ and the integral is unchanged in form. $\square$

**Proposition S5** (Per-event information of the azimuthal mark)**.** *For flat acceptance, the Kullback–Leibler divergence between the azimuthal densities of a true and a random event is*

$$\mathrm{KL}(g_T \,\|\, g_R) = \frac{C^2m^2}{4} + O(m^4). \tag{S7}$$

*Proof.* $\mathrm{KL} = \mathbb{E}_T \log(1 - Cmu) = \mathbb{E}_T[-Cmu - \frac{1}{2}C^2m^2u^2] + O(m^3)$. Under $g_T$, $\mathbb{E}_T u = -Cm/2$ and $\mathbb{E}_T u^2 = \frac{1}{2} + O(m^2)$, so $\mathrm{KL} = C^2m^2/2 - C^2m^2/4 + O(m^3)$; the odd-order term vanishes by the symmetry $u \mapsto -u$, $m \mapsto -m$. $\square$

With $C \approx 1$ and $\mathbb{E}m^2 = 0.043$, this is 0.009 nats per event, whereas the time mark gives $\mathrm{KL}(f_T \| f_R) = \int f_T \log(W f_T) = 0.47$ nats at the posterior $(\sigma, \tau)$. The ratio compares expected marginal log-likelihood ratios for independent observations under the specified true/random laws; it is not a bound on individual-event classification accuracy or incremental image gain.

**Corollary S2** (Marginal information of the azimuth and of timing)**.** *Let random pairs be uniform in* $|\Delta t|$ *on* $[0, W]$ *and true pairs follow the folded EMG with parameters* $(\sigma, \tau)$*, normalized on* $[0, W]$*. For a Gaussian response with negligible truncation (*$\tau = 0$, $\sigma \ll W$*),*

$$\mathrm{KL}(f_T \,\|\, f_R) \approx \log \frac{W}{\sigma} - \frac{1}{2} \log \frac{\pi e}{2}, \tag{S8}$$

*which falls only logarithmically as the timing resolution degrades. By Proposition S5, the azimuthal marginal divergence is* $C^2 \mathbb{E}m^2/4$ *to leading order in* $m$*. Hence, to leading order, the azimuthal marginal KL divergence exceeds the timing KL divergence when* $\mathrm{KL}(f_T \| f_R) < C^2 \mathbb{E}m^2/4$*. Both are per-event divergences between the component distributions, so for fixed component distributions the comparison does not depend on the mixture proportion of random pairs.*

*Proof.* The folded Gaussian on $[0, \infty)$ has differential entropy $\frac{1}{2} \log(\pi e \sigma^2/2)$, and $\mathrm{KL}(f \| \mathrm{U}[0, W]) = \log W - h(f)$ up to the mass beyond $W$, which is negligible when $\sigma \ll W$. The azimuthal term is Proposition S5. $\square$

The crossover values below are computed numerically with the normalized, truncated folded-EMG density on $[0, W]$ and the leading-order azimuthal term, not with the approximation above. For this scanner ($W = 20$ ns, posterior $\tau = 2.1$ ns, $\mathbb{E}m^2 = 0.043$, $C = 0.917$), the two marginal divergences are equal at $\sigma = 21$ ns (FWHM 48 ns), wider than the window itself. For point-like detectors with both photons at $82^\circ$ ($m_{\max} \approx 0.48$, $C = 1$, about 0.058 nats to leading order) they are equal at $\sigma = 12$ ns (FWHM 29 ns). These are statements about marginal divergences under the stated distributions; they do not establish when a $\Delta\phi$ selection improves the reconstruction or outperforms timing in practice, and classification and reconstruction accuracy can still depend on the random fraction.

If the timing distributions of a background and of the true pairs coincide, timing alone provides no discrimination between them. Azimuthal information can still distinguish them when their conditional angular distributions differ: for a background with effective coefficient $C_B$, the leading-order azimuthal divergence is $(C - C_B)^2 \mathbb{E}m^2/4$. Energy, geometry and other marks may also carry information, prompt timing alone does not guarantee identical timing distributions, and the incremental value of $\Delta\phi$ and its effect on reconstruction require separate assessment (Remark S2). Backgrounds of this kind include object-scattered pairs, whose polarization correlation is partly lost, prompt gammas of non-pure emitters and pile-up; poorly modelled timing and selection without a timing model are further cases in which the timing information is not fully used.

*Remark* S2 (Incremental discrimination). Writing $X$ for non-azimuthal marks and $U$ for the azimuth, the KL chain rule gives $D(P_T(X, U) \| P_R(X, U)) = D(P_T(X) \| P_R(X)) + \mathbb{E}_T D(P_T(U \mid X) \| P_R(U \mid X))$. The second term is nonnegative and vanishes only when the conditional azimuthal laws agree almost surely under the true-event distribution (assuming absolute continuity). Therefore a ratio of marginal timing and azimuthal divergences does not establish the incremental value of polarization; nor does this discrimination identity directly bound image NRMSE. The paired with/without-azimuth comparison addresses the latter empirically.

**Proposition S6** (Calibration-transfer nonidentifiability)**.** *In a scalar flat-reference submodel, let the observed effective coefficient be* $b = \eta C$*, with physical* $C \in [0, 1]$ *and unknown positive response scale*

*$\eta$. Suppose the conditional mark law depends on $(\eta, C)$ only through $b$. Then scanner observations alone cannot separate $\eta$ from $C$ whenever $b > 0$ and multiple admissible scales exist. If external calibration gives $0 < \eta_L \leq \eta \leq \eta_U$, the identified set at known $b > 0$ is*

$$[b/\eta_U, b/\eta_L] \cap [0, 1]. \tag{S9}$$

*Proof.* For every admissible $\eta \geq b$, $C = b/\eta$ produces the same coefficient and hence the same conditional mark law. Conversely any compatible pair must satisfy $C = b/\eta$. The map is decreasing in $\eta$, so its range over the externally specified interval is exactly (S9). An empty intersection rejects the combined response interval and physical model, not the physical bound itself. $\square$

At the reported point estimates $b = 0.917$ and $\eta_{G4} = 0.875$, transfer to $C = 1$ requires a scanner scale 0.917 (4.8% higher), whereas $C = 0.867$ requires approximately 1.058 (20.9% higher); with the scale standardized to the measured ring-pair classes (0.902, Section S16), $C = 1$ requires a scale only 1.7% higher. These are illustrative requirements, not estimated discrepancy bounds. A future analysis should fit $C \in [0, 1]$ jointly with detector-specific scale and offset using independent reference runs, rather than truncate a rescaled interval. The numerical example assumes zero offset; an uncertain offset widens the set further.

**Proposition S7** (Image prior)**.** *Integrating $\boldsymbol{w}$ out of (9) gives (10): a penalty $\delta \log\{2\cosh(u_e/2)\}$ on each log-ratio, quadratic near zero and linear with slope $\delta/2$ for large jumps, times the voxel factor $\lambda_j^{\nu d_j + a_0 - 1} e^{-\epsilon\lambda_j}$. For $a_0, \epsilon > 0$ and $\nu \geq 0$ it is proper, and $\lambda_j \mid \boldsymbol{w}, \cdot \sim \mathrm{Gamma}\big((\delta/2 + \nu)d_j + a_0 + \hat{n}_j,\ s_j + \epsilon + \sum_{e \ni j} w_e^{-1}\big)$ and $w_e \mid \boldsymbol{\lambda} \sim \text{Inv-Gamma}(\delta, \lambda_a + \lambda_b)$, where $\hat{n}_j$ is the number of events allocated to voxel $j$. For the standard prior $\nu = \delta/2$ the voxel factor is $\lambda_j^{\delta d_j/2}$.*

*Proof.* $\int_0^\infty w^{-\delta-1} e^{-b/w} dw = \Gamma(\delta) b^{-\delta}$ with $b = \lambda_a + \lambda_b$; since $\sum_j d_j = 2|E|$, the factors $\lambda_j^{\delta d_j/2}$ distribute as $(\lambda_a\lambda_b)^{\delta/2}$ over edges, and $\sqrt{\lambda_a\lambda_b}/(\lambda_a + \lambda_b) = 1/\{2\cosh(u_e/2)\}$ gives (10), with the factors $\lambda_j^{\nu d_j}$ left on the voxels. Propriety: $2\cosh(u/2) \geq 2$ bounds the integrand by $2^{-\delta|E|} \prod_j \lambda_j^{\nu d_j + a_0 - 1} e^{-\epsilon\lambda_j}$, integrable on $(0, \infty)^J$. The conditionals follow by reading off the kernels in $\lambda_j$ and $w_e$. $\square$

**Proposition S8** (Partially collapsed Gibbs sampler)**.** *Let $\boldsymbol{\psi} = (C_{1:6}, C_{\mathrm{QE}}, \omega, \sigma, \tau)$. Algorithm 1 updates $\boldsymbol{\psi}$ with Metropolis kernels that leave $p(\boldsymbol{\psi} \mid \boldsymbol{\lambda}, R, \mathcal{D})$ invariant, in which $\boldsymbol{z}$ and the orderings are integrated out, then draws $\boldsymbol{z} \sim p(\boldsymbol{z} \mid \boldsymbol{\psi}, \boldsymbol{\lambda}, R, \mathcal{D})$, then $(\boldsymbol{\lambda}, \boldsymbol{w})$ and $R$ from their conditionals given $\boldsymbol{z}$. For fixed valid hyperparameters and a proper target, the composition leaves the working posterior invariant; this is not a proof of convergence rate or effective sample size.*

*Proof.* The complete-data likelihood of $(\boldsymbol{\lambda}, R, \boldsymbol{\psi}, \boldsymbol{z})$ factorizes into Poisson terms for the voxel and randoms counts and the mark densities of each event given its origin; summing over $\boldsymbol{z}$ and the orderings gives (5), whose per-event factor is $f_T \sum_o \pi_i(o) h_i(o) V_{io} + R f_R \bar{q}_i$ up to terms free of $\boldsymbol{\psi}$. The sequence “$\boldsymbol{\psi}$ by a kernel that leaves its $\boldsymbol{z}$-marginal conditional invariant, then $\boldsymbol{z}$ exactly from $p(\boldsymbol{z} \mid \boldsymbol{\psi}, \boldsymbol{\lambda}, R, \mathcal{D})$” leaves $p(\boldsymbol{\psi}, \boldsymbol{z} \mid \boldsymbol{\lambda}, R, \mathcal{D})$ invariant (if $\boldsymbol{\psi} \sim p(\boldsymbol{\psi} \mid \cdot)$ before the step it remains so after the Metropolis kernel, and the exact draw of $\boldsymbol{z}$ then restores the joint); the remaining steps are standard conditionals. This is the permissible ordering of a partially collapsed Gibbs sampler [40]: the marginalized quantity $\boldsymbol{z}$ is resampled immediately after the step from which it was removed. $\square$

*Remark* S3 (Maximum likelihood as the flat-prior limit). With flat priors ($\delta = \epsilon = 0$ and $a_0 = 1$, which make the image-prior kernel in (9) constant, and flat priors on $C_c$, $\sigma$, $\tau$ and $R$), the posterior mode of the model is the ML estimate under (5), which the ECM comparator computes. Its EM

step for $\boldsymbol{\lambda}$ on the augmentation $\boldsymbol{z}$ is list-mode MLEM [22, 36] generalized to the ordering mixture, the marks and the randoms component; with $R = 0$, $m_i \equiv 0$ and one fixed ordering it is conventional MLEM. The Bayesian estimate differs from the ML comparator only through the prior and through averaging over the posterior instead of maximizing.

## S12 Simulation results in detail

This section gives the full account of the simulation results that Section IV of the main text summarizes.

*Main data set.* Run without early stopping, ML traded contrast for noise as the iterations increased (Fig. 1a): its NRMSE was 0.381 after 5 ECM iterations and 0.847 after 300, when the hot-rod CRC was 1.48 at a background CoV of 1.37; the image breaks up into isolated hot voxels. The posterior mean at $\delta = 4$ had an NRMSE of 0.321, a CRC of 0.69 and a CoV of 0.18, and $\delta = 4$ gave the lowest NRMSE among $\delta = 0.5$–$8$ (Table S5). Penalized ML with the same prior had an NRMSE of 0.351, a CRC of 0.92 and a CoV of 0.22: most of the gain over ML comes from the prior, and posterior averaging smooths further, lowering the noise and the contrast. Switching off the azimuthal mark changed the image little (NRMSE 0.316, CRC 0.69), as Proposition S5 predicts for 7% randoms. The prior has a cost that the calibrated figures of merit hide. Its voxel factor acts like $\nu d_j = 12$ pseudo-counts in each of the 19,375 voxels (Proposition S7), against about eight events per voxel. Over the replicates of study A the posterior mean therefore predicted 2.59 times as many true events as the data contained, and penalized ML 2.06 times (ML 1.00); the calibration constant of the figures of merit absorbs this global factor. The surplus lies on every line of response through the field of view, so random pairs whose lines of response cross it are explained as true events: the posterior expected 7,496 random pairs and penalized ML 7,738, against 10,760 true random pairs, whereas ML recovered them (10,759). The floor-free member $\nu = 0$ of the prior family removes both effects (study B below).

*Entanglement degree.* On the same data set the posterior mean of $\bar{C}_{\mathrm{QE}}$ was 0.893 [0.866, 0.922] and the ML estimate 0.908 ($\pm 1.96 \times 0.019$), against the true 0.867. Two corrections of the model as first specified produced this agreement. The first concerns the acceptance. Fitted by the azimuthal mark alone to the true pairs of the first mixed-population data set, grouped by the region of their emission point, flat acceptance gave 0.854, 0.674 and 0.774 for the background, hot and warm regions (truth 0.867, 0.79, 0.89), and -0.065, -0.121 and -0.222 for a data set with $C_{\mathrm{QE}} = 0$: the acceptance moment is positive and larger off axis, so ignoring it lowers $C_{\mathrm{QE}}$ by an offset that depends on position. The single-side Monte Carlo predicted the moment observed at $C_{\mathrm{QE}} = 0$ ($+0.0011$ against $+0.0011$ in the background, $+0.0025$ against $+0.0022$ in the hot rod), and with it the same fits gave 0.914, 0.800 and 0.889, and -0.004, 0.012 and -0.096 at $C_{\mathrm{QE}} = 0$. The second concerns the analyzing power: the remaining excess of about 6% is the understatement of the transferred modulation by $\kappa_i$ (Section III), which the class scales $\eta_c$ remove. The dilution factors must also be computed for the detector that produced the data: with the 2.5-mm footprint of the real crystals applied to the gap-free simulated detector, the estimate from the simulated true pairs fell from 0.87 to 0.76. With unsigned angles, the median $\kappa$ of the measured events rose from 0.665 to 0.698 (Lemma S1).

*Replicate study A: images.* Over 20 replicates per setting (Table S14, Fig. 1b), the posterior mean had 0.38 times the image RMSE of ML in every setting (0.329 against 0.875 for $C_{\mathrm{QE}} = 0.867$) and penalized ML 0.368; the RMS standard deviation over replicates was 0.19–0.19 times that of ML. Run to its maximum, the ML image breaks up into isolated hot voxels whose positions change from replicate to replicate (Fig. S2a); averaged over replicates it concentrates the activity in too few voxels and drops to zero between the rods (Fig. S2b). The posterior mean is smooth, but it

under-recovers the rods and is high in the background (Table S14). Switching off the azimuthal mark left the image unchanged, as Proposition S5 predicts at 7% randoms.

*Replicate study A: entanglement degree.* For a single population (Fig. 1c), the posterior means averaged 0.527, 0.882 and 0.986 for true degrees 0.50, 0.867 and 1.00, and ML 0.532, 0.891 and 0.990, with standard deviations over replicates of about 0.02 for the interior settings. The model with flat acceptance and the analytic dilution, run on the first 4 replicates of the same settings, had given 0.459, 0.828 and 0.962. A positive bias of $+0.027$ at $C_{\mathrm{QE}} = 0.5$ and $+0.015$ at 0.867 remains (ML $+0.032$ and $+0.024$), comparable with the standard deviation, so the 95% credible intervals covered the truth in 0.70 and 0.95 of the replicates (ML Wald intervals: 0.50 and 0.80). At $C_{\mathrm{QE}} = 1$ the truth lies on the boundary of the parameter space; the estimates were within 0.015 of it and every reported one-sided interval included it by construction; equal-tailed intervals excluded the boundary, so this is not evidence of calibrated boundary coverage. In the mixed population, ML estimated the hot-rod (0.79) and warm-rod (0.890) degrees at 0.790 and 0.844 on average, with standard deviations of 0.084 and 0.176 over replicates; the warm rod contains about 4% of the events. The hierarchy reduced these to 0.024 and 0.022, which lowered the RMSE of the warm rod from 0.178 to 0.031, but it pulled the hot rod toward the common degree (0.863; 0.844 without pooling), so that its RMSE, 0.076, was close to that of ML (0.082). The flat-acceptance model had given 0.642 and 0.729 for the two rods.

*Study B: random fraction.* With 30%, 50% and 70% random pairs (Table I, Fig. 2), the posterior mean kept 0.37–0.44 times the image error of ML (NRMSE 0.453 against 1.042 at 70%), but from 50% on penalized ML with the same image-prior kernel had the lower error (0.405 at 70%). Within the tested conditions, the study did not resolve an incremental image-error improvement from the azimuthal mark: the paired gain $G_{\mathrm{QE}}$ stayed between -0.2% and 0.1%, with intervals that include zero, consistent with the marginal KL comparison of Proposition S5, although that comparison does not establish conditional redundancy. In our simulator the only non-entangled background is random coincidences; object scatter, which is coincident in time but only partly correlated in azimuth, is not simulated, and there the time mark cannot help. The entanglement degree separates the methods. ML recovered both the random fraction (0.305, 0.508 and 0.707 for true 0.30, 0.50 and 0.70) and $C_{\mathrm{QE}}$ (0.881, 0.876 and 0.870; RMSE at most 0.042). With the standard prior the posterior attributed only 0.216, 0.359 and 0.498 of the events to random pairs: the voxel factor (Proposition S7) keeps voxels without activity above zero, so that the posterior mean predicted 3.19, 4.18 and 6.52 times as many true events as the data contained, random pairs whose lines of response cross the field of view are explained as true events, and their flat azimuths dilute $C_{\mathrm{QE}}$ to 0.809, 0.715 and 0.552. The floor-free member of the family (10) ($\nu = 0$, $\delta = 8$: the relative-intensity prior, which keeps only the weak base factor $\lambda_j^{a_0-1} e^{-\epsilon\lambda_j}$ with the floor exponent that cross-validation selects below) predicted 1.01–1.03 times the true events and recovered the random fraction in every condition (0.297, 0.498 and 0.696) and estimated $C_{\mathrm{QE}}$ at 0.897, 0.910 and 0.917, close to ML and with RMSE at most 0.055; its images had a higher error than those of the standard prior (NRMSE 0.503 at 70% and 0.496 at 7% randoms, against 0.453 and 0.329), though less than half that of ML. Restricting the image of the standard prior to the object support recovered less of the randoms on a test data set (0.656 for a true 0.70, $C_{\mathrm{QE}} = 0.83$). *Study C: timing resolution.* Better timing separates the components more sharply and reduces this bias: with 2-ns FWHM the posterior attributed 0.279 and 0.613 of the events to random pairs at 30% and 70% randoms and estimated $C_{\mathrm{QE}}$ at 0.877 and 0.748, whereas with 20-ns FWHM it estimated 0.806 and 0.530; ML stayed between 0.859 and 0.885 in all four conditions. The azimuthal mark again left the image unchanged ($G_{\mathrm{QE}}$ between -0.2% and 0.1% in all conditions of studies B and C). With either timing resolution the floor-free prior recovered the random fraction (0.696 and 0.695 at 70%) and $C_{\mathrm{QE}}$ (0.911 and 0.908). The lower image error of the standard prior at high random fractions is bought by flattening: its hot-rod contrast recovery fell

from 0.70 at 7% to 0.49, 0.29 and 0.12 at 30%, 50% and 70% randoms (background CoV 0.19 to 0.08), whereas the floor-free prior kept it between 1.21 and 1.33 in every condition of studies A–C (ML 1.50–1.60), with a background CoV of 0.30–0.38. Two other remedies failed on a test data set with 70% randoms: fixing the random rate at its ML estimate left $C_{\mathrm{QE}}$ at 0.62, because the voxel factor still places activity on the lines of response of random pairs, and halving $\delta$ of the standard prior gave a random fraction of 0.53 and $C_{\mathrm{QE}} = 0.64$.

*Choice of the floor exponent.* Intermediate floors trade the two kinds of error (Table S8). On the first data set with 70% randoms, raising $\nu$ from 0 to 0.5 at $\delta = 8$ lowered the NRMSE from 0.466 to 0.328, below penalized ML (0.411), but it also lowered the hot-rod CRC from 1.09 to 0.56, the estimated random fraction from 0.696 to 0.573 and $C_{\mathrm{QE}}$ from 0.940 to 0.699, and raised the predicted true counts from 1.03 to 2.63 times the truth: a floor buys its lower image error with the bias of the standard prior, in smaller measure. The thinning cross-validation of Section III-F chose $\nu = 0$ on every data set tested (one each at 7, 30 and 70% randoms), by wide margins. At 70% randoms the summed held-out log-likelihood fell steadily with $\nu$, by $2.2 \times 10^3$ at $\nu = 0.05$, $1.5 \times 10^4$ at 0.25 and $3.3 \times 10^4$ at 0.5, and by $1.6 \times 10^5$ for the standard prior (all at $\delta = 8$ except the standard prior); at 7% randoms the standard prior, which had the lowest NRMSE there (0.315 against 0.467), scored $1.6 \times 10^5$ lower than $\nu = 0$ at $\delta = 8$, and $\nu = 0.05$ and 0.1 scored $2.7 \times 10^3$ and $5.9 \times 10^3$ lower; at 30% randoms the standard prior and $\nu = 0.1$ scored $1.5 \times 10^5$ and $5.3 \times 10^3$ lower. Conditioning the score on the number of held-out events, which removes the total-count term, left the choice unchanged (the standard prior then lost by $7.1 \times 10^4$ and $7.3 \times 10^4$). The held-out likelihood scores the whole predicted intensity, including how many events it expects and how it splits them between true and random pairs, whereas the calibrated NRMSE scores only the shape of the image; a floor improves the second by degrading the first. With $\nu = 0$ the smoothing comes from the edge penalty alone, and here the held-out score did not agree with the image error. It rose steadily as $\delta$ fell: at 70% randoms by $4.7 \times 10^3$ from $\delta = 32$ to 4 and by a further $4 \times 10^2$ to $\delta = 2$, and at 7% randoms by $1.5 \times 10^3$ from $\delta = 8$ to 4 and by a further $7.7 \times 10^2$ to $\delta = 2$, with $\delta = 16$ and 32 another $2.8 \times 10^3$ and $7.4 \times 10^3$ below $\delta = 8$; at 30% randoms $\delta = 2$ beat $\delta = 8$ by $1.6 \times 10^3$. The NRMSE moved the other way: 0.466, 0.517 and 0.618 at $\delta = 8$, 4 and 2 with 70% randoms, and 0.467, 0.565 and 0.651 with 7%, where $\delta = 16$ gave 0.429. Strong edge smoothing also adds counts by itself (1.09 and 1.21 times the truth at $\delta = 16$ and 32 with 70% randoms), because the edge penalty pulls empty voxels towards their neighbours. The held-out likelihood thus settles the floor, where the bias is large, but resolves the resolution–noise trade-off of $\delta$ in favour of fidelity to the data. The floor-free prior with $\delta = 8$, used in the replicate studies, costs 0.7–$2.3 \times 10^3$ in held-out score against $\delta = 2$–4 on the three data sets but has a 10–28% lower NRMSE and nearly the same random fraction and $C_{\mathrm{QE}}$. We therefore recommend the floor-free prior ($\nu = 0$) as the default, with $\delta$ set by the image-quality aim ($\delta = 8$ here; smaller $\delta$ when the activity scale, random fraction and $C_{\mathrm{QE}}$ matter most), and the standard prior only as a display smoother whose activity scale, random fraction and $C_{\mathrm{QE}}$ should not be used.

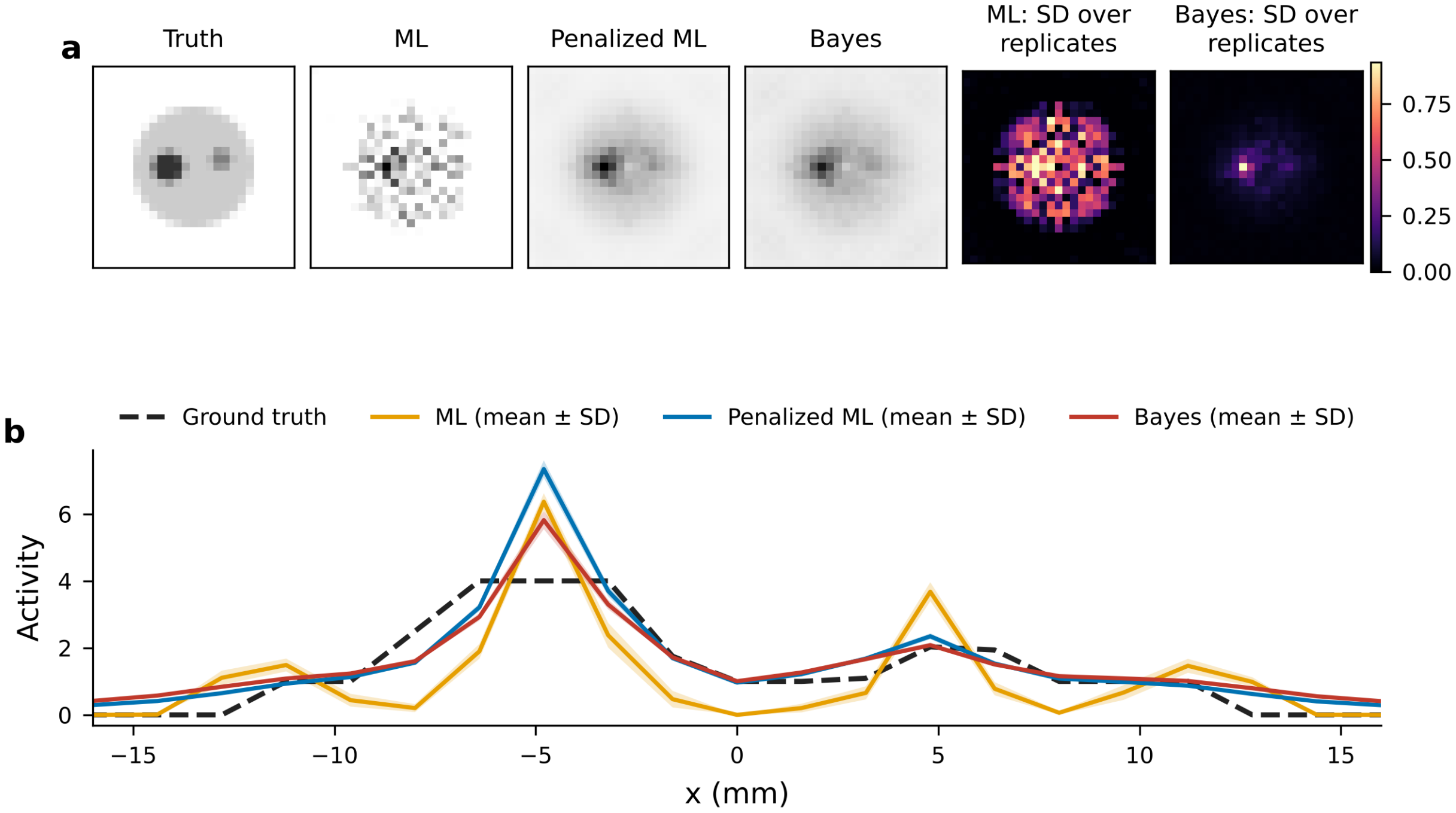


Figure S2: Study A, single population with $C_{\mathrm{QE}} = 0.867$ (20 replicates). (a) Transverse slice at $z = 1.6$ mm: ground truth; ML with the same likelihood as the Bayesian model (300 ECM iterations, no early stopping), penalized ML with the same image-prior kernel and the posterior mean for the first replicate; voxel-wise standard deviation over replicates of ML and of the posterior mean (common colour scale). (b) Profiles along $y = 0$, averaged over $-4 \leq z \leq 8$ mm: replicate mean (line) $\pm$ one standard deviation over replicates (band). Each method's replicates share one least-squares calibration to the truth.

Table S14: Study A (20 replicates per setting, about 154,000 events each, 7% randoms): image error and entanglement estimates

| | | Image (relative to mean activity) | | | Hot-rod ROI mean | | Background ROI mean | |
|---|---|---|---|---|---|---|---|---|
| Setting | Method | RMSE | RMS bias | RMS SD | Bias | SD | Bias | SD |
| $C = 0.50$ | ML | 0.875 | 0.756 | 0.441 | -1.040 | 0.121 | -0.475 | 0.011 |
| | Penalized ML | 0.367 | 0.358 | 0.084 | +0.186 | 0.098 | +0.087 | 0.007 |
| | Bayes | 0.330 | 0.319 | 0.084 | -0.356 | 0.089 | +0.164 | 0.006 |
| | Bayes (no $\Delta\phi$) | 0.330 | 0.318 | 0.085 | -0.359 | 0.099 | +0.165 | 0.006 |
| $C = 0.867$ | ML | 0.875 | 0.757 | 0.438 | -1.079 | 0.079 | -0.471 | 0.008 |
| | Penalized ML | 0.368 | 0.359 | 0.084 | +0.165 | 0.069 | +0.091 | 0.005 |
| | Bayes | 0.329 | 0.319 | 0.082 | -0.387 | 0.075 | +0.167 | 0.005 |
| | Bayes (no $\Delta\phi$) | 0.329 | 0.319 | 0.082 | -0.384 | 0.060 | +0.167 | 0.004 |
| $C = 1.00$ | ML | 0.873 | 0.753 | 0.443 | -1.054 | 0.093 | -0.472 | 0.009 |
| | Penalized ML | 0.365 | 0.355 | 0.083 | +0.165 | 0.078 | +0.091 | 0.005 |
| | Bayes | 0.330 | 0.320 | 0.083 | -0.385 | 0.063 | +0.166 | 0.005 |
| | Bayes (no $\Delta\phi$) | 0.328 | 0.317 | 0.082 | -0.409 | 0.061 | +0.168 | 0.006 |
| Mixed | ML | 0.876 | 0.754 | 0.446 | -1.048 | 0.105 | -0.477 | 0.008 |
| | Bayes | 0.331 | 0.320 | 0.085 | -0.388 | 0.086 | +0.165 | 0.006 |
| | Bayes (no pooling) | 0.329 | 0.318 | 0.085 | -0.366 | 0.081 | +0.166 | 0.006 |

| | | Entanglement degree $C_{\mathrm{QE}}$ | | | | | | |
|---|---|---|---|---|---|---|---|---|
| Setting | Method | True | Bias | SD | RMSE | Cov. 95% | Cov. one-sided | Width |
| $C = 0.50$ | ML | 0.500 | +0.032 | 0.019 | 0.037 | 0.50 | 0.45 | 0.075 |
| | Bayes | 0.500 | +0.027 | 0.018 | 0.032 | 0.70 | 0.50 | 0.070 |
| $C = 0.867$ | ML | 0.867 | +0.024 | 0.017 | 0.030 | 0.80 | 0.60 | 0.074 |
| | Bayes | 0.867 | +0.015 | 0.016 | 0.021 | 0.95 | 0.85 | 0.073 |
| $C = 1.00$ | ML | 1.000 | -0.010 | 0.006 | 0.011 | 1.00 | 1.00 | 0.074 |
| | Bayes | 1.000 | -0.014 | 0.006 | 0.015 | 0.00 | 1.00 | 0.034 |
| Mixed, background (water) | ML | 0.867 | +0.035 | 0.022 | 0.041 | 0.60 | 0.45 | 0.088 |
| | Bayes | 0.867 | +0.007 | 0.019 | 0.020 | 0.90 | 0.90 | 0.073 |
| | Bayes (no pooling) | 0.867 | +0.009 | 0.022 | 0.023 | 0.90 | 0.95 | 0.083 |
| Mixed, hot rod (liver-like) | ML | 0.790 | -0.000 | 0.084 | 0.082 | 1.00 | 1.00 | 0.364 |
| | Bayes | 0.790 | +0.073 | 0.024 | 0.076 | 0.70 | 0.50 | 0.182 |
| | Bayes (no pooling) | 0.790 | +0.054 | 0.051 | 0.073 | 1.00 | 0.95 | 0.342 |
| Mixed, warm rod (adipose) | ML | 0.890 | -0.046 | 0.176 | 0.178 | 0.95 | 1.00 | 0.713 |
| | Bayes | 0.890 | -0.023 | 0.022 | 0.031 | 1.00 | 1.00 | 0.174 |
| | Bayes (no pooling) | 0.890 | -0.025 | 0.021 | 0.032 | 1.00 | 1.00 | 0.360 |

# S13 Geant4 analysis in detail

This section gives the full Geant4 analysis that Section V of the main text summarizes.

The detector group simulated the F-18 measurement in Geant4 11.3.2 with the Livermore polarized physics list and quantum entanglement of the annihilation photons switched on. The simulation reproduces the scanner, the 0.317-mL source (2.86 MBq for 2 h), the detector response (Gaussian time jitter of 3.64 ns per hit, the energy resolution measured for each crystal, a 120-keV threshold) and the event selection of the measurement, and yields 955,551 QE-PET events. Positrons annihilate at rest without forming positronium, so every pair is maximally entangled ($C_{\mathrm{QE}} = 1$), and the source shape is known, so the image can be compared with the truth. The file holds no true Compton order: as in the measurement, the scatter hit is assigned from the recorded times. A second run with entanglement switched off (orthogonally polarized photons that scatter independently, $C_{\mathrm{QE}} = 1/2$; 955,029 events, otherwise identical except for the random seed) tests the other end of the range. Because the Pryce–Ward density is linear in $C_{\mathrm{QE}}$, an event mixture with fraction $f$ of true entangled pairs has $C_{\mathrm{QE}} = (1 + f)/2$ provided the selected response and nuisance-mark distributions are matched; mixing all selected records by count approximates this condition when random fractions and selection efficiencies agree; we built a mixture with $C_{\mathrm{QE}} = 0.867$ from events used nowhere else. All Geant4 data sets have 339,043 events, the size of the measurement, and were analysed with exactly the model, priors and settings used for the measurement; only the crystal coordinates differ, because the simulated scanner has no turned modules.

Table S16 compares the two analyses. The azimuthal modulation of the Geant4 events matches the measurement at every step: the uncorrected count ratio of 80–90° to 0–10° was 1.36 against 1.37, and the fitted ratio 1.35 against 1.41.

*A biased acceptance correction.* With the model as first specified, with a module-pair acceptance moment estimated by event mixing and $\gamma = 3$, the estimates of $C_{\mathrm{QE}}$ were monotone but compressed: 0.55–0.56 for separable pairs, 0.85 for the mixture with $C_{\mathrm{QE}} = 0.867$ and 0.93–0.94 for maximally entangled pairs, a ratio of 1.7 between the two ends instead of 2. Refitting the azimuthal mark of the prompt events with one model ingredient changed at a time located the cause. Without the acceptance correction the ratio became 1.96 and the extrapolated offset at $C_{\mathrm{QE}} = 0$ fell from $+0.14$ to $+0.02$, whereas the ordering model, the ordering prior and the dilution factors changed only the slope. Pairing the sides of different events, which have different lines of response, does not reproduce the acceptance of a given event, and the moment it yields adds modulation that does not depend on $C_{\mathrm{QE}}$. The same correction caused the upward bias on our own simulator: fitted to the true pairs of the main data set, $C_{\mathrm{QE}} = 0.927 \pm 0.019$ with it and $0.856 \pm 0.019$ without it, against the true 0.867. For scanner and Geant4 data we therefore set $\rho_{io} = 0$, since the single-side Monte Carlo of Section III over-corrects these data (with it the two ends gave 1.080 and 0.640 for $C_{\mathrm{QE}} = 1$ and $1/2$, an extrapolated offset of about $+0.2$ at $C_{\mathrm{QE}} = 0$ (not a simulated zero-correlation result), against 0.893 and 0.451 without it), and raised the ordering-prior exponent to $\gamma = 9$, which brought the remaining slope closest to one (Section S2).

*Calibration.* With the revised model the estimates are proportional to the truth (Table II, Fig. 3): before calibration the posterior means were 0.878 and 0.883 for maximally entangled pairs, 0.430 and 0.423 for separable pairs and 0.773 for the mixture. One analyzing-power scale remains, which we fitted through the origin on calibration set 1 only: $\eta = 0.875$ [0.854, 0.896], so the fitted coefficient is attenuated by about 12% relative to the simulated reference. These fits use the floor-free image prior; with the standard prior, the first analysis, the estimates were 0.865 and 0.871 for entangled pairs, 0.425 and 0.413 for separable pairs and 0.760 for the mixture, with $\eta = 0.861$ [0.836, 0.885], held-out errors of at most 0.020 and a random fraction of 0.072–0.073 against the true 0.097; the floor-free prior raised each estimate by 1–2% and recovered the random fraction, and the calibrated

values agree within 0.01. The fitted scale is an empirical aggregate of response and estimation discrepancies; its cause is not separately identified. Divided by $\eta$, the held-out data sets gave 1.009 for $C_{\mathrm{QE}} = 1$, 0.483 for $1/2$ and 0.884 for 0.867, errors of at most 0.017, each within its reported 95% rescaled interval. These are three subsets of the same simulation geometry, not independent scanner validations; tuning of the acceptance/order model on the simulation runs can also induce selection optimism. The measurement, analysed identically, gave 0.917 [0.900, 0.933] before calibration and $C_{\mathrm{QE}} = 1.05$ [1.02, 1.08] after it (ML 1.06). Under exact transfer of the fitted Geant4 scale, a coefficient of 0.867 would predict about 0.76 before calibration; this comparison is conditional on that unverified assumption. The rescaled coefficient and its reported interval exceed the physical bound. It is a calibration-transfer diagnostic, not a posterior for a physically admissible $C_{\mathrm{QE}}$. The nominal interval accounts for the modeled statistical and calibration-fit variability, not unknown Geant4-to-scanner discrepancy. The data do not establish maximal entanglement or distinguish it from a lower physical coefficient without independently bounding that discrepancy. Geant4 yields 1.42 times as many PET pairs and 2.8 times as many QE-PET events for the same activity and time; the 35 dead pixels of the scanner (2.3%) account for factors of only about 1.05 and 1.10, and pile-up, dead time and the loss of hits too close in time to be processed, none of which is simulated, are candidate explanations, since a QE-PET event needs two hits in one module within a short time. The higher-energy hit is recorded first on half of the sides in Geant4 against 78% in the measurement, an effect of time walk in the readout; exchanging the two hits of a side rotates its azimuth by about $180^\circ$ and leaves $\cos 2\Delta\phi$ unchanged, and re-assigning the measured hits by energy changed their mean $\cos 2\Delta\phi$ by less than 1%. Geant4 truth for the same events (whether the four hits come from one decay, the first crystal entered by each photon, its interaction points and its number of Compton scatterings), supplied for both runs after the analysis was frozen, allows checks on the two halves of calibration set 1 (Table S15). (i) Random pairs make up 9.7% of the events in both runs; ML estimates 9.1%, the Bayesian fit with the standard image prior 7.3% and 7.2%, the same underestimation as in study B, and the Bayesian fit with the floor-free prior ($\nu = 0$) 9.2% and 9.1% (with $C_{\mathrm{QE}}$ 0.878 and 0.430 before calibration, against 0.865 and 0.425 for the standard prior). (ii) The higher-energy hit is the first interaction on 61.5% of the sides in both runs, and the ordering prior gives the true pair of orderings a mean probability of only 0.35. (iii) Refitting by ML with the true ordering lowers the estimate from 0.870 to 0.773 for $C_{\mathrm{QE}} = 1$ and from 0.429 to 0.373 for $C_{\mathrm{QE}} = 1/2$. The ratios of the separable to the entangled estimate, 0.49 with the ordering prior and 0.48 with the true ordering, are close to the true $1/2$, so both the upward effect of the ordering prior (0.10 and 0.06) and the remaining attenuation scale with $C_{\mathrm{QE}}$, as a single analyzing-power scale requires. On the 80% of events in which each photon scattered once in its scatter crystal and not before reaching it, the estimates are 0.946 and 0.447 with the ordering prior and 0.898 and 0.385 with the true ordering; here the ratios fall to 0.47 and 0.43, because this selection adds modulation that does not depend on $C_{\mathrm{QE}}$ (the recorded mean $\cos 2\Delta\phi$ of true pairs extrapolates to $+0.023$ at $C_{\mathrm{QE}} = 0$ on these events, against $+0.010$ for all events). Restricting to single-scatter events therefore isolates multiple scattering only approximately; it lowers the estimate by 0.08–0.13 at $C_{\mathrm{QE}} = 1$ but by only 0.01–0.02 at $C_{\mathrm{QE}} = 1/2$. (iv) The simulated physics itself matches the reference: computed from the true interaction points, the mean $\cos 2\Delta\phi$ of single-scatter true pairs is $-0.159$ for entangled and $-0.078$ for separable photons, a ratio of 0.49. The attenuation absorbed by $\eta$ thus combines an upward effect of the ordering prior with a larger downward effect of the detector response, and about 10% remains even with the true ordering. (v) Random pairs are not flat in $\Delta\phi$: their mean $\cos 2\Delta\phi$ is $+0.091$ in the entangled and $+0.093$ in the separable run, against $-0.087$ and $-0.038$ for true pairs, so their azimuthal preference is geometric and independent of entanglement. Random-dominated events ($|\Delta t| > 12$ ns) give $+0.079$ and $+0.080$ in Geant4 but $+0.013$ in the measurement, a further sign that the azimuthal acceptance of the scanner differs from

Table S15: Geant4 truth checks on calibration set 1: its entangled half ($C_{\mathrm{QE}} = 1$) and its separable half ($C_{\mathrm{QE}} = 1/2$), 339,043 events each. ML estimates of $C_{\mathrm{QE}}$ before calibration (s.e. 0.011–0.014). “Single-scatter”: both photons scattered once in the scatter crystal and not before it (80% of events). Moments of $\cos 2\Delta\phi$ over the full runs, from the recorded crystals unless stated.

| | $C_{\mathrm{QE}} = 1$ | $C_{\mathrm{QE}} = 1/2$ | ratio |
|---|---|---|---|
| Random fraction: truth | 9.7% | 9.7% | |
| ML | 9.1% | 9.1% | |
| Bayes, standard prior | 7.3% | 7.2% | |
| Bayes, floor-free prior | 9.0% | 9.1% | |
| Higher-energy hit is first | 61.5% | 61.5% | |
| Prior prob. of true ordering | 0.35 | 0.35 | |
| ML, ordering prior | 0.870 | 0.429 | 0.49 |
| ML, true ordering | 0.773 | 0.373 | 0.48 |
| Single-scatter, ordering prior | 0.946 | 0.447 | 0.47 |
| Single-scatter, true ordering | 0.898 | 0.385 | 0.43 |
| $\langle\cos 2\Delta\phi\rangle$, true pairs | −0.087 | −0.038 | |
| true points, single-scat. | −0.159 | −0.078 | 0.49 |
| $\langle\cos 2\Delta\phi\rangle$, random pairs | +0.091 | +0.093 | |

that of the simulation.

The energy scale differs as well. The 511-keV peak of single hits lies at 515.4 keV in the measurement and 510.8 keV in Geant4, and the two-hit sum of QE-PET events at 521.5 keV (520–528 keV, depending on the fit) against 511.0 keV; moreover, the measured sum is almost flat across the energy window, whereas the Geant4 sum is a narrow peak. The detector group identified three contributions: the per-pixel calibration joins five points (81, 171, 245, 356 and 511 keV) by straight lines whose slope changes strongly at 245 keV, so the scale between 200 and 300 keV, where most QE-PET hits lie, is the least certain; the two-hit sum is 540 keV for adjacent crystals and 508 keV for crystals farther apart, consistent with optical crosstalk between neighbours; and the gain drifts upward during the acquisition (single-hit peak from 512 to 521 keV between the first and last 15 min), with the two-hit sum following it. Rescaling the measured energies to the Geant4 peak raised the prompt-window estimate of $C_{\mathrm{QE}}$ by 4.5% (from 0.975 to 1.018), because the energy-derived scattering angles, and with them $A(\theta)$, shift; since the calibration error depends on energy and on the crystal pair, a single rescaling does not represent it, but its size shows that the energy calibration is a systematic as large as the excess. Crosstalk does not explain the excess either. Refitting by ML with only the events in which neither side has its two hits in edge-adjacent crystals (41% of the measured events) gave 0.889 (s.e. 0.015) in the measurement and 0.819 (0.016) on Geant4 calibration set 1, and the events with both sides adjacent gave 0.942 (0.035) and 0.971 (0.036), against 0.919 and 0.870 for all events. The dependence on adjacency is thus a response-model effect already present in Geant4, and the measured-to-Geant4 ratio is 1.09 for non-adjacent and 0.97 for adjacent sides: the excess sits in the events least affected by crosstalk. A time-walk correction and a refined crystal-by-crystal energy calibration of the measurement, and a check of the coincidence-time offset for signal loss, are in progress. Neither maximal entanglement nor the hypothetical water value of 0.867 at zero oxygen partial pressure [1] can be adjudicated from the current transfer calibration alone. The discrepancy must be resolved independently before a material-specific interpretation.

The image of the known vial (Fig. S3a,b) had an NRMSE of 0.16 for ML, 0.13 for penalized ML and 0.14 for the posterior mean (means over the two subsets). The floor-free posterior narrowed the transverse profile to 6.6–7.1 mm FWHM, against 5.3 mm for the true source and 7.0–7.6 mm

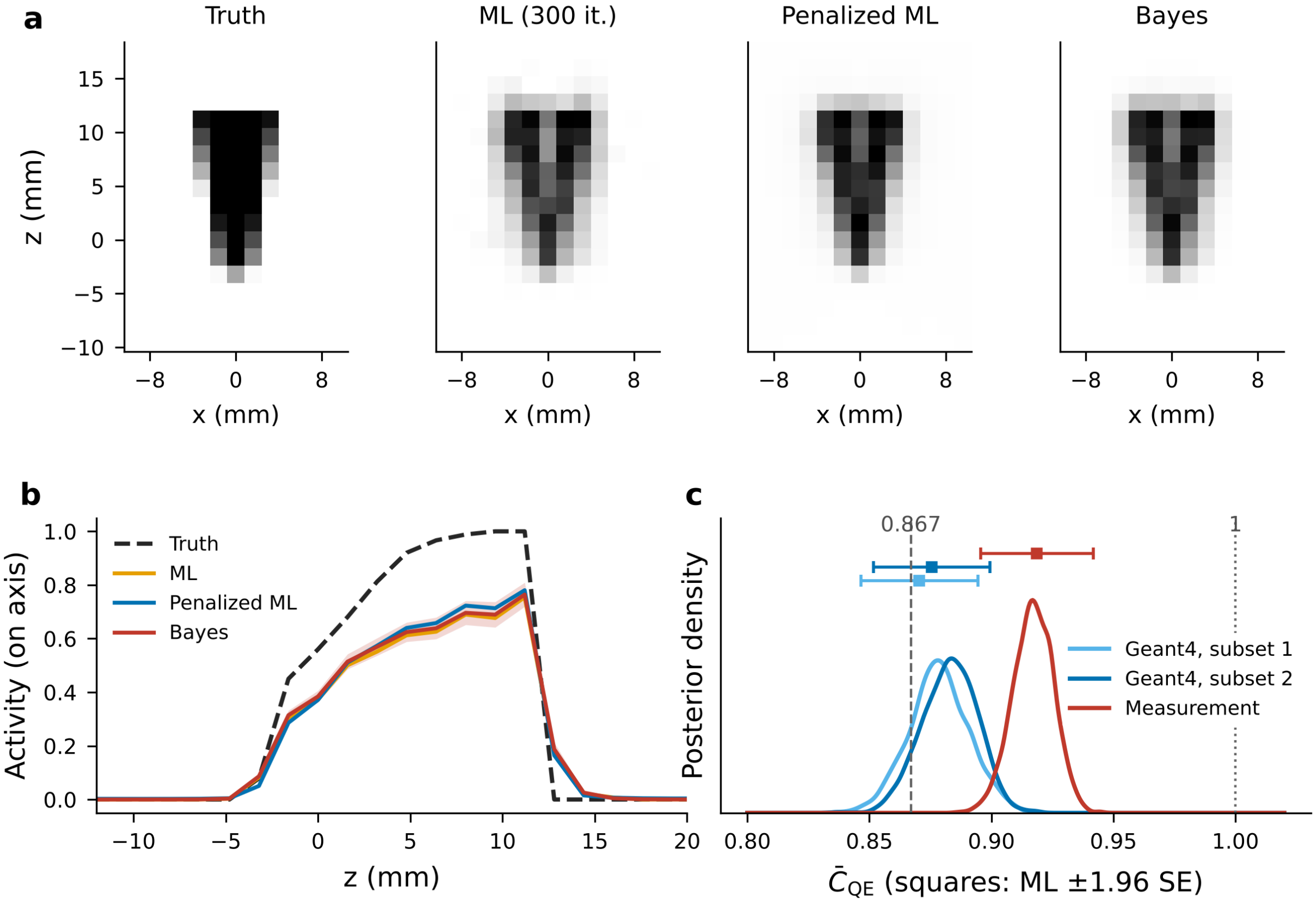


Figure S3: Geant4 simulation of the F-18 measurement with maximally entangled photons ($C_{\mathrm{QE}} = 1$), analysed exactly as the measurement. (a) Coronal slices ($y = 0$) of the true activity, ML (300 ECM iterations), penalized ML and the posterior mean for one subset of 339,043 events; each image is scaled to the true total activity within $r \leq 8$ mm. (b) Axial profiles through the axis; band: posterior mean $\pm 2$ posterior standard deviations. (c) Posterior of $\bar{C}_{\mathrm{QE}}$ before calibration for both Geant4 subsets and for the measurement, with ML estimates $\pm 1.96$ standard errors (squares); dotted: 1, dashed: 0.867.

for ML, gave an axial FWHM of 12.3–12.4 mm (truth 12.9 mm, ML 12.2 mm) and left 3.5–3.9% of the activity more than one voxel outside the vial, against 4.1–4.4% for ML; the standard prior had narrowed the transverse profile further (5.5–5.9 mm) but shortened the axial profile (11.9 mm) and left about 11% of the activity outside the vial. The random fraction was 0.091 by ML, close to the 0.098 implied by the flat tail of the timing histogram, and 0.092 by the floor-free posterior (truth 0.097; standard prior 0.073, which underestimates the randoms as in Section IV).

Table S16: Geant4 simulation of the F-18 measurement (entangled photons, $C_{\mathrm{QE}} = 1$) and the measurement, analysed identically (Bayes: floor-free image prior): modulation ratio $R = F(90^\circ)/F(0^\circ)$ in the prompt window, entanglement degree and image summaries

| | Geant4, set 1 | Geant4, set 2 | Measured |
| --- | --- | --- | --- |
| Prompt events ($\lvert\Delta t\rvert < 4$ ns) | 207,724 | 207,828 | 157,301 |
| True fraction in the prompt window | 0.968 | 0.968 | 0.927 |
| $R$, $C_{\mathrm{QE}} = 1$, measured angles | 1.84 | 1.84 | 1.86 |
| $\times$ crystal-size dilution | 1.44 | 1.44 | 1.49 |
| $\times$ prompt randoms | 1.42 | 1.42 | 1.44 |
| $R$, fitted (direct) | 1.35 | 1.37 | 1.41 |
| $R$, raw count ratio 80–90$^\circ$ / 0–10$^\circ$ | 1.36 | 1.36 | 1.37 |
| Bayes $\bar{C}_{\mathrm{QE}}$ (95% CrI) | 0.878 [0.855, 0.903] | 0.883 [0.860, 0.904] | 0.917 [0.900, 0.933] |
| ML $C_{\mathrm{QE}}$ ($\pm 1.96$ SE) | $0.870 \pm 0.024$ | $0.875 \pm 0.024$ | $0.919 \pm 0.023$ |
| Random fraction, Bayes / ML | 0.092 / 0.091 | 0.092 / 0.091 | 0.128 / 0.127 |
| NRMSE vs. true vial, ML | 0.156 | 0.158 | – |
| NRMSE vs. true vial, Penalized ML | 0.128 | 0.128 | – |
| NRMSE vs. true vial, Bayes | 0.140 | 0.141 | – |
| Axial FWHM (mm), ML (truth 12.9) | 12.2 | 12.2 | – |
| Axial FWHM (mm), Penalized ML (truth 12.9) | 12.0 | 12.0 | – |
| Axial FWHM (mm), Bayes (truth 12.9) | 12.3 | 12.4 | – |

Table S17: Measured data, prompt window ($|\Delta t| < 4$ ns, 157,301 events): modulation amplitude $a$ of $1 - a\cos 2\Delta\phi$ and ratio $R = F(90^\circ)/F(0^\circ) = (1 + a)/(1 - a)$, from the ideal value to the measurement

| | $a$ | $R$ |
| --- | --- | --- |
| Ideal: $C_{\mathrm{QE}} = 1$, $\theta_A = \theta_B = 82^\circ$, point detectors | 0.479 | 2.84 |
| $C_{\mathrm{QE}} = 1$, measured Compton angles, ordering prior | 0.302 | 1.86 |
| $\times$ crystal-size dilution $\kappa_{io}$ | 0.196 | 1.49 |
| $\times$ true fraction in the prompt window (0.927) | 0.182 | 1.44 |
| $\times$ posterior mean $\bar{C}_{\mathrm{QE}} = 0.917$ | 0.167 | 1.40 |
| Measured (conventional order, direct fit) | 0.171 | 1.41 |

# S14 F-18 measurement in detail

Fig. S4 shows the two marks that drive the model. The folded EMG with a flat random component fits $|\Delta t|$ better than a folded Gaussian (AIC lower by 133), with a time-walk scale of 3.44 ns. The apparent $C_{\mathrm{QE}}$ falls as $|\Delta t|$ grows, as expected when random pairs dilute the modulation: a maximum-likelihood fit gives $C_{\mathrm{QE}} = 0.97 \pm 0.02$ in the prompt window $|\Delta t| < 4$ ns but only $0.51 \pm 0.06$ for $|\Delta t| > 14$ ns.

Table S17 follows the modulation from the ideal ratio to the measurement. For maximal entanglement, the spread of the measured Compton angles alone lowers $R$ from 2.84 to 1.86 (the mean of $A_A A_B$ is 0.63 of its maximum), the finite crystals lower it to 1.49 ($\kappa$ keeps a fraction 0.65 of the modulation), and the randoms in the prompt window (a true fraction of 0.93) a little further. With the posterior $\bar{C}_{\mathrm{QE}}$ the model predicts $R = 1.40$; a direct fit of the prompt events gives 1.41 (the uncorrected count ratio of 80–90$^\circ$ to 0–10$^\circ$ is 1.37). The estimate of $C_{\mathrm{QE}}$ is therefore only as good as the calibration of these factors, chiefly $\kappa$: the crystal-size dilution removes about a third of the modulation, and the sensitivity analysis below shows how strongly $C_{\mathrm{QE}}$ depends on it.

Table III summarizes the posterior. The model attributed a fraction 0.128 [0.127, 0.129] of the

events to random coincidences, more than the 0.062 implied by the timing histogram alone, because it also uses where each LOR runs: pairs whose LORs miss the vial are explained as randoms whatever their time difference. The timing parameters of true pairs were $\sigma = 5.34$ ns and $\tau = 2.09$ ns. ML with the same likelihood attributed 0.127 to randoms, the same as the floor-free posterior; the standard prior had attributed only 0.096, as its bias in simulation predicts. Before calibration, the event-weighted entanglement degree was $\bar{C}_{\mathrm{QE}} = 0.917$ [0.900, 0.933] and the hyper-mean 0.96 [0.90, 0.99]; ML gave $0.92 \pm 1.96 \times 0.012$. Divided by the Geant4 analyzing-power scale (Section V), the rescaled working coefficient is 1.05 [1.02, 1.08]; this is not a physical posterior for $C_{\mathrm{QE}}$. The conditional posterior standard deviation of $\bar{C}_{\mathrm{QE}}$, 0.0083, is somewhat below the 0.0126 predicted by the count rule (12) for the 295,659 true events, as expected from the information that the hierarchical prior adds. The effective coefficients differ between ring-pair classes (Fig. 4b and Table S21), above all for R0–R2 pairs, and the same pattern appears in Geant4; Section S16 analyses its consequences for the calibration. The uncalibrated posterior lies above the values that the same analysis gives for maximally entangled Geant4 pairs (0.878 and 0.883) and above the 0.76 predicted by exact Geant4 transfer at $C_{\mathrm{QE}} = 0.867$. Four chains started from dispersed images and scalars gave $\bar{C}_{\mathrm{QE}} = 0.917$ (Monte Carlo standard error 0.0002) with split-$\hat{R} \leq 1.017$ for all monitored quantities; on random subsamples of 25% and 50% of the events the credible interval widened roughly as the inverse square root of the count (Section S6).

The physics inputs move this uncalibrated estimate. In the prompt window the maximum-likelihood $C_{\mathrm{QE}}$ was 0.97 with the default inputs ($\gamma = 9$, 2.5-mm crystals), 0.91 with $\gamma = 3$, 0.85 without the photoabsorption term ($\gamma = 0$), 0.99 with $\gamma = 12$, and 1.09 if the 3.2-mm pitch instead of the 2.5-mm crystal were used for $\kappa_{io}$. These inputs set the scale of the estimate, which is why they must be calibrated on Monte Carlo data of the same scanner; with the Geant4 calibration of Section V the measurement gives a rescaled diagnostic of 1.05 [1.02, 1.08]. Quantitative conclusions about the physical coefficient require an independent scanner-response calibration.

Both reconstructions place the activity on the axis within the nominal liquid extent (Fig. S6). The posterior mean is slightly more compact: the transverse FWHM through the axial maximum was 5.8 mm against 5.8 mm for ML, and the axial FWHM 9.7 mm against 9.8 mm. With a single compact source and 339,043 events the two images differ little, as expected when the data dominate the prior; the posterior standard deviation map adds a voxel-wise uncertainty that ML does not provide.

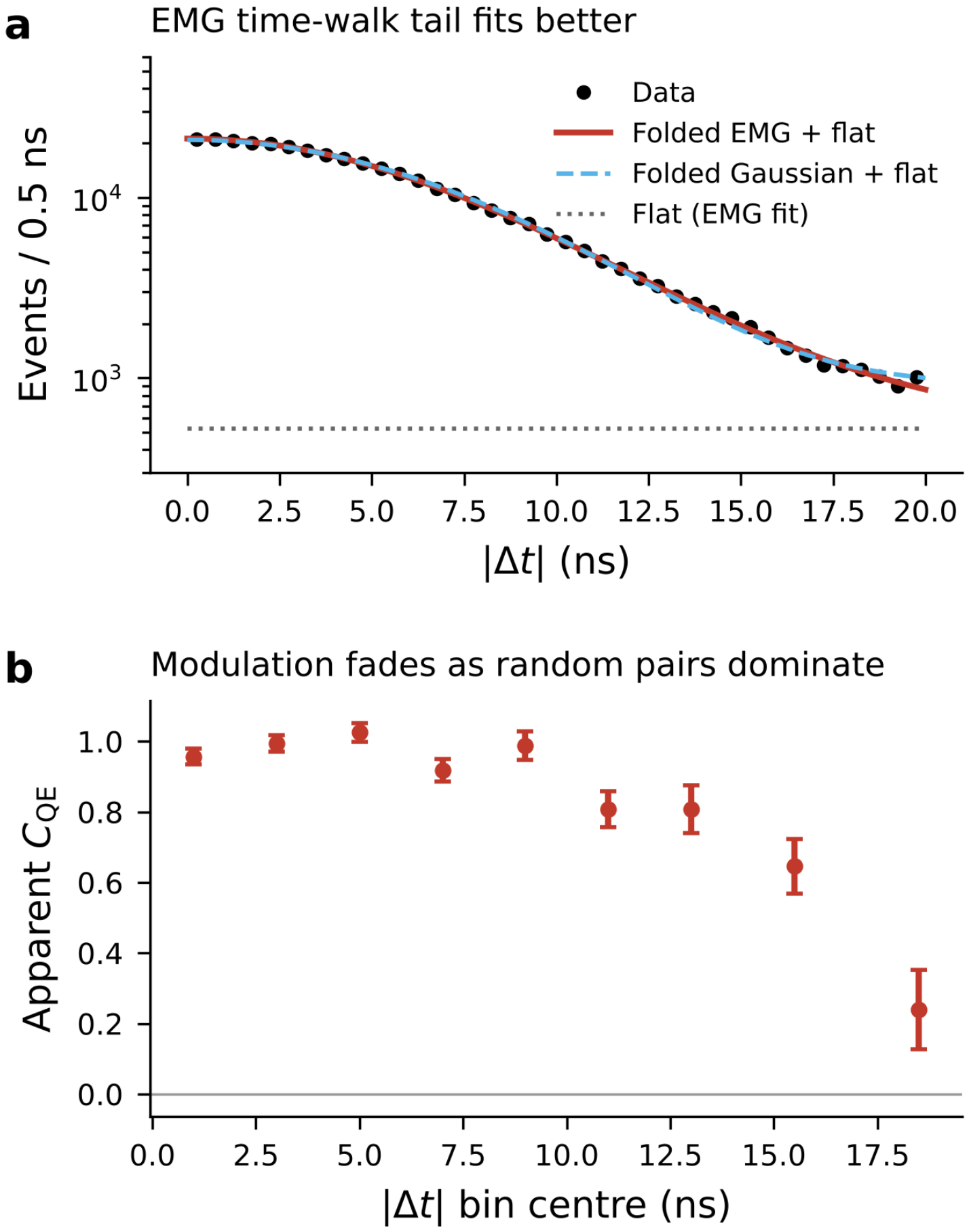


Figure S4: Measured marks. (a) $|\Delta t|$ histogram with folded-EMG + flat and folded-Gaussian + flat maximum-likelihood fits; dotted: flat random component. (b) Apparent entanglement degree: maximum-likelihood $C_{\mathrm{QE}}$ from the azimuthal mark alone (ordering prior and $\kappa_i$ included, $\rho_{io} = 0$, no randoms model), fitted separately in bins of $|\Delta t|$; error bars $\pm 1$ standard error.

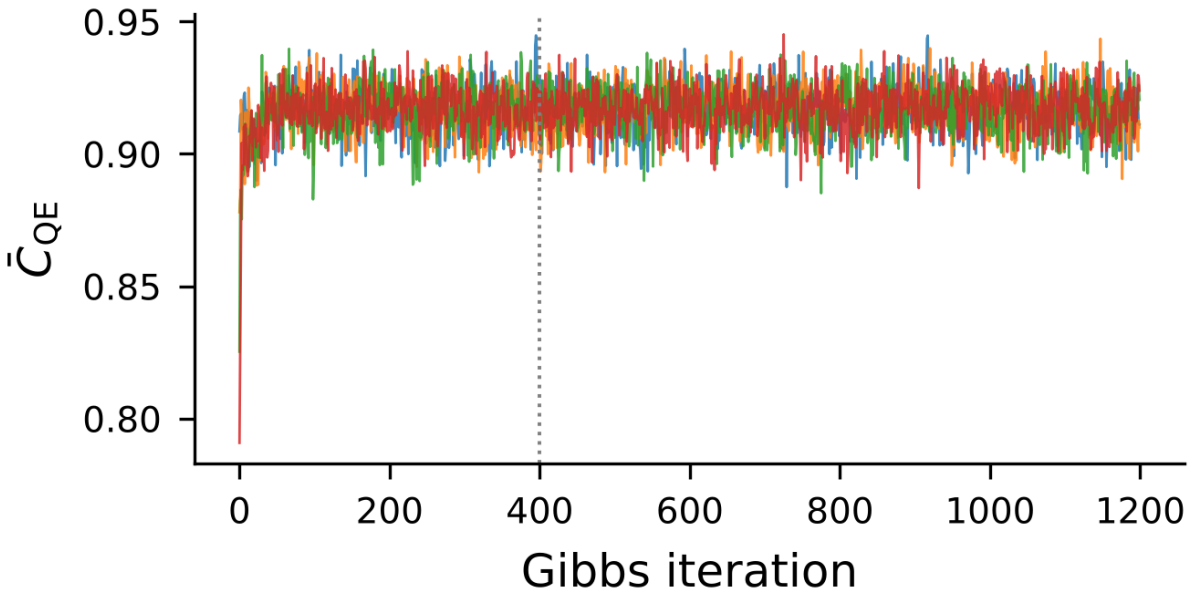


Figure S5: Traces of $\bar{C}_{\mathrm{QE}}$ for the four measured-data chains from dispersed starts; dotted: end of burn-in.

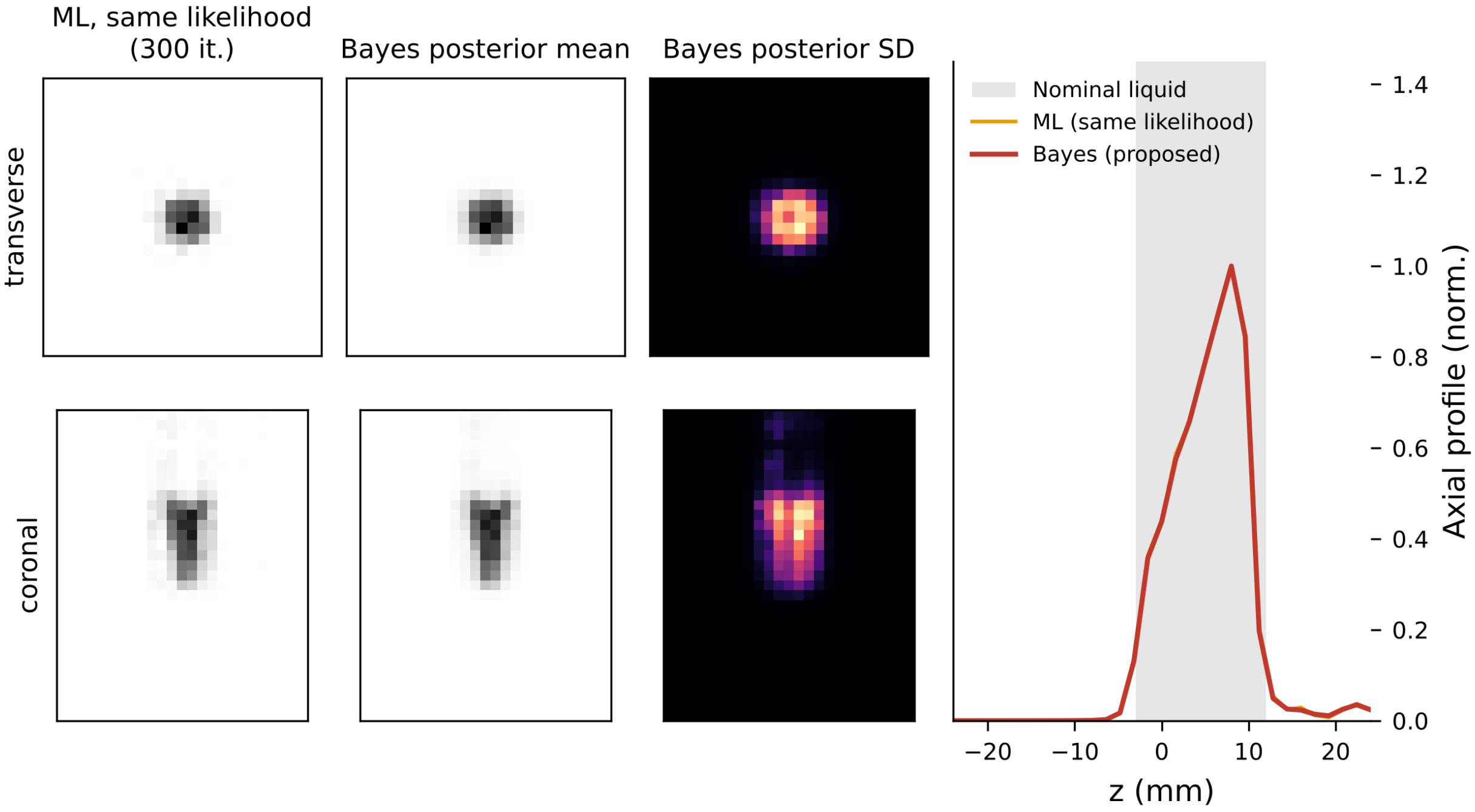


Figure S6: F-18 vial (339,043 QE-PET events, 2 h). Top: transverse slice at $z = 8.0$ mm; bottom: coronal slice at $y = 0$, for ML with the same likelihood (300 iterations), the posterior mean and the posterior standard deviation. Right: axial profile through the vial; the shaded band marks the nominal liquid extent ($-3$ to $+12$ mm).

Table S18: Floor-free method: bias, RMSE and coverage of 95% credible intervals over replicates (coverage as count over replicates, with a Wilson 95% interval) for $C_{\mathrm{QE}}$ and for the ROI contrasts, and mean interval width.

| Setting | Quantity | True | Bias | RMSE | Coverage | 95% CI of coverage | Width |
|---|---|---|---|---|---|---|---|
| $C_{\mathrm{QE}} = 0.50$ | $C_{\mathrm{QE}}$ | 0.500 | +0.036 | 0.041 | 9/20 | [0.26, 0.66] | 0.072 |
| | Hot/background | 4.00 | +1.01 | 1.02 | 0/20 | [0.00, 0.16] | 0.50 |
| | Warm/background | 2.50 | -0.44 | 0.46 | 3/20 | [0.05, 0.36] | 0.59 |
| $C_{\mathrm{QE}} = 0.867$ | $C_{\mathrm{QE}}$ | 0.867 | +0.028 | 0.032 | 15/20 | [0.53, 0.89] | 0.071 |
| | Hot/background | 4.00 | +0.93 | 0.94 | 0/20 | [0.00, 0.16] | 0.52 |
| | Warm/background | 2.50 | -0.54 | 0.55 | 2/20 | [0.03, 0.30] | 0.64 |
| $C_{\mathrm{QE}} = 1.00$ | $C_{\mathrm{QE}}$ | 1.000 | -0.010 | 0.010 | 0/20 | [0.00, 0.16] | 0.026 |
| | Hot/background | 4.00 | +0.99 | 0.99 | 0/20 | [0.00, 0.16] | 0.53 |
| | Warm/background | 2.50 | -0.48 | 0.49 | 3/20 | [0.05, 0.36] | 0.58 |
| Mixed | $C_{\mathrm{QE}}$ (background) | 0.867 | +0.022 | 0.029 | 17/20 | [0.64, 0.95] | 0.076 |
| | $C_{\mathrm{QE}}$ (hot rod) | 0.790 | +0.083 | 0.087 | 15/20 | [0.53, 0.89] | 0.166 |
| | $C_{\mathrm{QE}}$ (warm rod) | 0.890 | -0.013 | 0.024 | 20/20 | [0.84, 1.00] | 0.171 |
| | Hot/background | 4.00 | +1.00 | 1.01 | 0/20 | [0.00, 0.16] | 0.51 |
| | Warm/background | 2.50 | -0.49 | 0.51 | 2/20 | [0.03, 0.30] | 0.60 |
| $C_{\mathrm{QE}} = 0.867$, 70% randoms | $C_{\mathrm{QE}}$ | 0.867 | +0.063 | 0.066 | 11/20 | [0.34, 0.74] | 0.121 |
| | Hot/background | 4.00 | +0.62 | 0.65 | 4/20 | [0.08, 0.42] | 0.85 |
| | Warm/background | 2.50 | -0.61 | 0.63 | 3/20 | [0.05, 0.36] | 0.72 |

# S15 The floor-free method in study A and at 70% randoms

The replicate data sets of study A ($C_{\mathrm{QE}} = 0.50$, 0.867 and 1.00, and the mixed population; 20 each) and of study B at 70% randoms (20) were refitted with the floor-free prior ($\nu = 0$, $\delta = 8$) and the sampler of Section S4 with its joint moves, with and without the azimuthal mark (the mixed population with the hierarchical region model only). Table S18 gives the bias, RMSE and empirical coverage of the 95% credible intervals for $C_{\mathrm{QE}}$ and for the ROI contrasts hot/background and warm/background, with Wilson 95% intervals for the coverage, which with 20 replicates are wide: 19/20 is compatible with coverages from 0.76 to 0.99. At $C_{\mathrm{QE}} = 1$ the equal-tailed posterior intervals under the continuous prior exclude the endpoint $C = 1$ (a one-sided interval with endpoint one would not), so that failure is mechanical and separate from the poor interior coverage at 0.50, 0.867 and 70% randoms, which reflects the bias of the point estimates. Table S19 gives the image error, the contrast recovery and the paired gain $G_{\mathrm{QE}}$ of the azimuthal mark for the floor-free method, and the posterior mean number of events allocated to true pairs divided by the true number (an allocation check; the integrated fitted intensity, used for the counts of Table S8, is a related but distinct summary, and neither is a complete absolute activity calibration). Images share one least-squares scale per setting and method, as in the main text, and $G_{\mathrm{QE}}$ intervals are $t$ intervals over replicates.

**Geant4 chains.** Each Geant4 data set was fitted with two chains of 1200 iterations from dispersed starts. Table S20 gives the split-$\hat{R}$ and bulk effective sample sizes. The quantities that the calibration uses, $\bar{C}_{\mathrm{QE}}$, $R$ and the number of true events, have split-$\hat{R} \leq 1.008$ and bulk effective sample sizes of at least 297. The timing parameters mix slowly on these data (split-$\hat{R}$ up to 1.519 for the mixture): Geant4 adds Gaussian jitter to every hit with no walk tail, so $\tau$ lies near zero (0.2–0.4 ns), where $\sigma$ and $\tau$ trade off along a ridge. The calibration uses $\sigma$ and $\tau$ only through the fitted coefficients; Section S16 (“Stability of the calibration”) shows that these coefficients mix well, are only weakly correlated with $\tau$, and give nearly the same calibrated measured value from either chain alone.

Table S19: Floor-free method: image NRMSE after one least-squares scale per setting and method, hot-rod CRC (truth 1) with and without the $\Delta\phi$ mark, background CoV, paired gain $G_{\mathrm{QE}}$ of the mark with its 95% interval over replicates, and the number of events allocated to true pairs over the true number.

| | Image NRMSE | | Hot-rod CRC | | Background | $G_{\mathrm{QE}}$ (%) | Allocated true |
|---|---|---|---|---|---|---|---|
| Setting | with $\Delta\phi$ | without | with $\Delta\phi$ | without | CoV | (95% CI) | / true |
| $C_{\mathrm{QE}} = 0.50$ | 0.494 | 0.494 | 1.33 | 1.33 | 0.33 | +0.1 [-0.7, +0.8] | 1.002 |
| $C_{\mathrm{QE}} = 0.867$ | 0.495 | 0.497 | 1.31 | 1.32 | 0.33 | +0.4 [-0.5, +1.2] | 1.003 |
| $C_{\mathrm{QE}} = 1.00$ | 0.492 | 0.489 | 1.33 | 1.33 | 0.32 | -0.5 [-1.2, +0.1] | 1.003 |
| Mixed | 0.496 | – | 1.33 | – | 0.34 | – | 1.003 |
| $C_{\mathrm{QE}} = 0.867$, 70% randoms | 0.497 | 0.497 | 1.21 | 1.22 | 0.36 | +0.1 [-0.7, +1.0] | 0.988 |

Table S20: Geant4 data sets, two chains each: rank-normalized split-$\hat{R}$ (bulk effective sample size) after burn-in.

| Data set | $\bar{C}_{\mathrm{QE}}$ | $R$ | $\sigma$ | $\tau$ | True events |
|---|---|---|---|---|---|
| $C_{\mathrm{QE}} = 1$, set 1 | 1.001 (788) | 1.001 (1413) | 1.058 (40) | 1.072 (35) | 1.000 (684) |
| $C_{\mathrm{QE}} = 1/2$, set 1 | 1.002 (979) | 1.000 (1450) | 1.013 (76) | 1.013 (76) | 1.001 (778) |
| $C_{\mathrm{QE}} = 1$, set 2 | 1.003 (657) | 1.001 (1124) | 1.073 (27) | 1.078 (26) | 1.008 (297) |
| $C_{\mathrm{QE}} = 1/2$, set 2 | 1.000 (1172) | 1.000 (1559) | 1.073 (49) | 1.073 (49) | 1.001 (973) |
| Mixture 0.867 | 1.003 (1067) | 1.000 (1529) | 1.327 (6) | 1.519 (4) | 1.004 (996) |

Table S21: Ring-pair classes: event numbers and proportions, posterior mean class coefficients $C_c$ (before calibration) and class scales $\eta_c$ fitted through the origin on Geant4 calibration set 1.

| | R0–R0 | R0–R1 | R0–R2 | R1–R1 | R1–R2 | R2–R2 |
|---|---|---|---|---|---|---|
| Events, measurement | 913 | 8,175 | 74,307 | 140,172 | 110,168 | 5,308 |
| Fraction, measurement | 0.003 | 0.024 | 0.219 | 0.413 | 0.325 | 0.016 |
| Fraction, Geant4 set 1 ($C_{\mathrm{QE}} = 1$) | 0.004 | 0.020 | 0.306 | 0.261 | 0.399 | 0.010 |
| Measurement | 0.94 | 0.93 | 0.66 | 0.99 | 0.99 | 0.96 |
| Geant4 $C_{\mathrm{QE}} = 1$, set 1 | 0.87 | 0.87 | 0.70 | 0.96 | 0.96 | 0.89 |
| Geant4 $C_{\mathrm{QE}} = 1$, set 2 | 0.89 | 0.88 | 0.71 | 0.95 | 0.98 | 0.88 |
| Geant4 $C_{\mathrm{QE}} = 1/2$, set 1 | 0.49 | 0.50 | 0.21 | 0.51 | 0.54 | 0.52 |
| Geant4 $C_{\mathrm{QE}} = 1/2$, set 2 | 0.53 | 0.48 | 0.15 | 0.55 | 0.54 | 0.50 |
| Geant4 mixture 0.867 | 0.78 | 0.78 | 0.55 | 0.86 | 0.88 | 0.78 |
| Class scale $\eta_c$ (set 1) | 0.89 | 0.89 | 0.65 | 0.97 | 0.98 | 0.90 |

## S16 Ring-pair classes and calibration

The hierarchy estimates one effective coefficient $C_c$ for each of the six ring-pair classes. These classes view a common source, so their differences measure class-dependent detector response and model behaviour, not heterogeneity of the source. Table S21 gives the class proportions and coefficients for the measurement and the Geant4 data sets, and the class scales $\eta_c$ fitted through the origin on calibration set 1. R0–R2 pairs, whose lines of response are the most oblique, retain only about two thirds of the modulation in both Geant4 and the measurement, whereas R1–R1 and R1–R2 pairs retain nearly all of it. The class spread on the logit scale is $\omega = 1.02$ [0.74, 1.36] on the measured data, far above its prior scale of 0.3. Because the classes differ and the Geant4 and measured events weight them differently (R0–R2: 30.6% against 21.9%; R1–R1: 26.1% against 41.3%), one aggregate

scale compares differently weighted strata. Table S22 compares three calibration rules, each fitted on set 1 and checked on the held-out sets: the aggregate rule of the main text; a standardized rule, in which the class coefficients of every data set are averaged with the measured class proportions before the scale is fitted (standardized Geant4 coefficients: 0.900 and 0.901 for $C_{\mathrm{QE}} = 1$, 0.455 and 0.458 for 1/2); and a class-specific rule, in which each class coefficient is divided by its own $\eta_c$ and the results are averaged with the measured class proportions. Calibration-set rows keep the joint dependence between their draws and the scale; held-out sets and the measurement are independent fits. All three rules use the same weighted least-squares fit through the origin as Table II (weights the inverse posterior variances of the set-1 estimates) and the same pairing of posterior draws, so they differ only in how the classes are combined. The standardized rule recovers the held-out sets as well as the aggregate rule (largest error 0.017 against 0.017), the class-specific rule slightly less well (0.020). Class standardization and class-specific scaling reduce the aggregate excess, to 1.017 [0.988, 1.046] and 1.024 [0.990, 1.059]. Their rescaled intervals overlap one, but their means remain above one and the intervals extend beyond the admissible range. These exploratory results remain calibration-transfer diagnostics: they were chosen after the aggregate result was seen, they correct only the observable class composition, not differences of response within a class, their transfer to the scanner is not verified, and they do not establish maximal entanglement.

Table S22: Calibration rules fitted on Geant4 set 1: scale, largest error on the three held-out Geant4 sets and the calibrated measured coefficient (posterior mean and 95% interval).

| Calibration rule | Scale | Largest held-out error | Measurement, calibrated |
| --- | --- | --- | --- |
| Aggregate (main text) | 0.875 | 0.017 | 1.048 [1.016, 1.079] |
| Standardized to measured class mix | 0.902 | 0.017 | 1.017 [0.988, 1.046] |
| Class-specific $\eta_c$ | per class | 0.020 | 1.024 [0.990, 1.059] |

**Stability of the calibration.** The timing parameters mix slowly on the Geant4 data (Table S20), so we checked the quantities that the calibration rules use. The class coefficients of all five Geant4 data sets have split-$\hat{R} \leq 1.009$ and bulk effective sample sizes of at least 373 (Table S23), and within chains their correlation with $\tau$ is at most 0.20 in absolute value. Recomputed from each Geant4 chain alone, the calibrated measured coefficient changes by at most 0.001 under any of the three rules (Table S24). In a sensitivity analysis with the walk tail constrained near the Geant4 truth by a narrow prior ($\log \tau \sim N(\log 0.3, 0.01^2)$, $\sigma$ free; one chain of 600 iterations, 200 burn-in, for the two halves of calibration set 1), $\bar{C}_{\mathrm{QE}}$ was 0.878 and 0.430 for the set-1 data with true coefficients 1 and 1/2 (0.878 and 0.430 with the timing free, Table II), and, with the scales refitted on these two fits, the calibrated measured coefficient was 1.048 (aggregate), 1.018 (standardized) and 1.026 (class-specific); the held-out errors in the last row of Table S24 are computed from the timing-free fits of the held-out sets. The posterior mean of $\sigma$ was 4.21 ns, and the walk tail is nearly inactive at $\tau = 0.30$ ns. The calibration estimates were therefore stable in these checks; they do not show that the calibration is independent of the timing model in general.

Table S23: Geant4 class coefficients, two chains per data set: split-$\hat{R}$ (bulk effective sample size) after burn-in.

| Data set | R0–R0 | R0–R1 | R0–R2 | R1–R1 | R1–R2 | R2–R2 |
| --- | --- | --- | --- | --- | --- | --- |
| $C_{\mathrm{QE}} = 1$, set 1 | 1.005 (461) | 1.008 (399) | 1.000 (1355) | 1.000 (633) | 1.001 (753) | 1.000 (508) |
| $C_{\mathrm{QE}} = 1/2$, set 1 | 1.005 (645) | 1.002 (557) | 1.001 (1017) | 1.006 (959) | 1.001 (1013) | 1.000 (635) |
| $C_{\mathrm{QE}} = 1$, set 2 | 1.003 (542) | 1.007 (546) | 1.000 (1470) | 1.003 (776) | 1.003 (554) | 1.001 (546) |
| $C_{\mathrm{QE}} = 1/2$, set 2 | 1.004 (373) | 1.005 (545) | 1.002 (1169) | 1.003 (970) | 1.001 (1168) | 1.003 (616) |
| Mixture 0.867 | 1.006 (675) | 1.004 (413) | 0.999 (1292) | 1.002 (950) | 1.009 (943) | 1.002 (689) |

Table S24: Calibrated measured coefficient (posterior mean [95% interval]; largest held-out Geant4 error) under the three rules, with the Geant4 fits pooled over both chains, taken from one chain only, or refitted with the walk tail constrained by a narrow prior.

| Geant4 fits | Aggregate | Standardized | Class-specific |
| --- | --- | --- | --- |
| Two chains pooled (main) | 1.048 [1.016, 1.079]; 0.017 | 1.017 [0.988, 1.046]; 0.017 | 1.024 [0.990, 1.059]; 0.020 |
| Geant4 chain 1 only | 1.048 [1.016, 1.079]; 0.017 | 1.017 [0.987, 1.045]; 0.016 | 1.024 [0.990, 1.060]; 0.020 |
| Geant4 chain 2 only | 1.048 [1.015, 1.083]; 0.017 | 1.018 [0.987, 1.049]; 0.017 | 1.024 [0.989, 1.063]; 0.020 |
| Timing tail constrained ($\tau \approx 0.3$ ns) | 1.048 [1.017, 1.082]; 0.017 | 1.018 [0.989, 1.050]; 0.017 | 1.026 [0.991, 1.063]; 0.021 |

## S17 Blind off-axis Geant4 test

After the analysis above was complete, the detector group simulated a point source of positrons at rest at $(5, 0, 7)$ mm in air, 5 mm off the scanner axis, with the same scanner, detector response and event selection as the calibration runs (55.2 min from 2.86 MBq). One run used entangled photons with the polarized Livermore physics ($C_{\mathrm{QE}} = 1$; 464,311 events); the other used the unpolarized Livermore physics, in which the two photons scatter without azimuthal correlation ($C_{\mathrm{QE}} = 0$; 461,980 events). The second run tests directly the through-origin form of the calibration and the flat acceptance, which the on-axis runs (truths 1/2 and 1) could test only by extrapolation.

*Frozen plan.* Before any off-axis fit was run, we recorded the analysis plan, the data checksums and the calibration scales (10 December 2026, 02:38 UTC): random subsets of 339,043 events per run, as for the calibration sets; the pipeline of Section S13 unchanged ($\gamma = 9$, flat acceptance, ML for 300 iterations, floor-free prior with joint moves); one chain of 600 iterations with 200 burn-in per run, because of compute time; the on-axis scales unchanged ($\eta = 0.875$, the standardized and class-specific scales of Section S16, and the ML scale); and a tolerance of 0.034 on the absolute error of the primary (aggregate) calibrated estimate, twice the largest held-out error on axis. Nothing was changed after the results were seen.

*Results.* Table S25 gives the estimates. The entangled run was recovered within the tolerance under every rule: 0.990 [0.951, 1.029] with the aggregate scale (error $-0.010$), 0.978 standardized, 0.995 class-specific and 0.976 by ML. The unpolarized run read 0.035 [0.016, 0.062] (error $+0.035$), 0.0008 above the tolerance. The pre-specified criterion required both runs to be within the tolerance, so it was narrowly not met. The excess is about one Monte Carlo standard error of the estimate (0.0009, from the effective sample size of 186 draws), so the single pre-specified chain cannot resolve whether the offset lies above or below the tolerance; we report the nominal outcome as pre-specified. The other rules and ML agreed (0.037, 0.036 and 0.035); the similar ML estimate indicates that the offset is not solely attributable to the Bayesian priors. About a third of it comes from the three sparsely populated ring-pair classes R0–R0, R0–R1 and R2–R2 (4.6% of the events), whose coefficients (0.25–0.29) are poorly determined, with 95% intervals reaching 0.76–0.86; the three main

classes give a calibrated 0.022. Because the coefficients are constrained to $[0, 1]$, errors at $C_{\mathrm{QE}} = 0$ can only be positive. In the data themselves, true pairs of the unpolarized run have a mean recorded $\cos 2\Delta\phi$ of $+0.021$, against $+0.004$ at the true interaction points, so the off-axis detector acceptance is not flat; extrapolating the two on-axis runs to $C_{\mathrm{QE}} = 0$ gives $+0.010$. The random fraction was 0.124 (Bayes) and 0.122 (ML) against a true 0.134, the same underestimation by about one point as on axis.

*Convergence.* The frozen plan specified one chain per run. Within it, $\bar{C}$ had a split-$\hat{R}$ of at most 1.004 and an effective sample size of at least 125, but a split-$\hat{R}$ that compares two halves of one chain is not a substitute for chains from dispersed starts [3]. After review, and outside the frozen plan, we ran a second chain per run from a dispersed start (the ML image after one iteration, a different seed). The second chains gave 0.989 and 0.035; across the two chains split-$\hat{R} \leq 1.002$, and the pooled estimates were 0.990 [0.953, 1.027] and 0.035 [0.016, 0.061] (Monte Carlo standard error 0.0006 at $C_{\mathrm{QE}} = 0$). With both chains the error at $C_{\mathrm{QE}} = 0$ remains 0.0011 above the tolerance, about two Monte Carlo standard errors, so the small excess is not an artefact of the single chain. The pre-specified outcome above is based on the first chain only.

*Interpretation.* The test is preliminary. A 5-mm displacement of the source changed the calibrated coefficient at $C_{\mathrm{QE}} = 1$, the regime of the measurement, by about 0.01, and the calibration has a small positive intercept of about 0.03 at $C_{\mathrm{QE}} = 0$. The test shows how $\eta$ transfers across source positions within the simulated scanner. It does not test the transfer from Geant4 to the scanner. A separable run at the same position, which uses the same physics as the separable calibration runs, and other source positions would extend it.

Table S25: Blind off-axis Geant4 test (point source at 5 mm radius, 339,043 events per run, frozen on-axis scales). Bayes: posterior mean [95% interval]. Upper block: the pre-specified single chain of 600 iterations (200 burn-in) per run; lower block: a second chain from a dispersed start, added after review.

| | Entangled ($C_{\mathrm{QE}} = 1$) | Unpolarized ($C_{\mathrm{QE}} = 0$) |
| --- | --- | --- |
| True random fraction | 0.134 | 0.135 |
| Random fraction, Bayes / ML | 0.124 / 0.122 | 0.125 / 0.123 |
| $\bar{C}$ uncalibrated, Bayes | 0.866 [0.837, 0.890] | 0.031 [0.014, 0.055] |
| $\bar{C}$ uncalibrated, ML | 0.847 | 0.030 |
| Calibrated, aggregate (primary) | 0.990 [0.951, 1.029] | 0.035 [0.016, 0.062] |
| Calibrated, standardized | 0.978 [0.941, 1.013] | 0.037 [0.017, 0.065] |
| Calibrated, class-specific | 0.995 [0.955, 1.035] | 0.036 [0.016, 0.064] |
| Calibrated, ML | 0.976 | 0.035 |
| Error of the primary estimate | $-0.010$ | $+0.035$ |
| Split-$\hat{R}$ / ESS of $\bar{C}$ (one chain) | 1.004 / 125 | 1.002 / 186 |
| MCSE of the primary estimate | 0.0014 | 0.0009 |
| *Second chain, dispersed start (added after review)* | | |
| Calibrated, aggregate, chain 2 | 0.989 [0.954, 1.025] | 0.035 [0.016, 0.058] |
| Calibrated, aggregate, both chains | 0.990 [0.953, 1.027] | 0.035 [0.016, 0.061] |
| Split-$\hat{R}$ (2 chains) / ESS / MCSE | 1.002 / 400 / 0.0007 | 1.000 / 336 / 0.0006 |

# S18 Sensitivity to the random-pair azimuth

The likelihood takes the azimuthal density of random pairs as flat, but Geant4 random pairs have a mean $\cos 2\Delta\phi$ of $+0.091$ ($C_{\mathrm{QE}} = 1$) and $+0.093$ ($C_{\mathrm{QE}} = 1/2$) from the truth (Table S15), and random-dominated measured events ($|\Delta t| > 14$ ns) $+0.013$. We refitted the Geant4 calibration set 1

and the measurement by ML (same likelihood, 150 ECM iterations) with the random azimuthal density $(1 + b\cos 2\Delta\phi)/(2\pi)$, $b = 2\langle\cos 2\Delta\phi\rangle$: $b = 0.18$ for the Geant4 law and $b = 0.026$ for the measured tail (Table S26). The Geant4 estimates rose by 2–4%, because the modulation of the random pairs is no longer attributed to the true pairs, and with the scale refitted the calibrated measured coefficient fell by about 0.02. The effect is comparable to the class-composition effect of Section S16, of the same sign, and the two were not combined; a background angular law estimated from delayed coincidences of the scanner would be needed to model it in the measurement.

Table S26: ML $C_{\mathrm{QE}}$ (before calibration) with a random azimuthal density $\propto 1 + b\cos 2\Delta\phi$, and the measured coefficient divided by the aggregate scale fitted on Geant4 set 1 under the same assumption.

| Data | flat ($b = 0$) | $b = 0.026$ | $b = 0.18$ |
| --- | --- | --- | --- |
| Geant4 $C_{\mathrm{QE}} = 1$, set 1 | 0.870 | – | 0.890 |
| Geant4 $C_{\mathrm{QE}} = 1/2$, set 1 | 0.429 | – | 0.444 |
| Measurement | 0.919 | 0.921 | 0.925 |
| Calibrated measurement (scale from set 1) | 1.058 | 1.035[a] | 1.039[b] |

[a] Geant4 sets with $b = 0.18$, measurement with $b = 0.026$; [b] both with $b = 0.18$.

# S19 Extended discussion

*What the study establishes.* The model replaces the hard $\Delta\phi$ window by a per-event probability that an event is a true pair, computed from all four marks: the LOR, the time difference, the scattering angles through $A(\theta_A)A(\theta_B)$ and $\Delta\phi$. Four findings stand out. First, with the likelihood held fixed, the prior removes most of the noise of ML run to convergence, and posterior averaging smooths further; the costs are contrast loss at the rods and a random fraction about 30% too low, both caused by the pseudo-counts of the image prior rather than by averaging, since penalized ML with the same image-prior kernel shares them. Over replicates the image error fell to 0.38 of that of ML in every setting of study A, mostly through a lower variance; but the standard prior's voxel factor acts like twelve pseudo-counts per voxel, which inflates the activity scale 2.6- to 6.5-fold and absorbs random pairs, lowering the estimated random fraction and $C_{\mathrm{QE}}$. The floor-free member of the same prior family, which cross-validation on thinned data selected in every test, largely avoids the scale and random-fraction bias and avoids the contrast loss of the standard prior, but over-recovers contrast and gives a noisier background (studies B and C). Second, the window keeps only about a quarter of the events and gave worse images than single-order MLEM with all events at every iteration (Table S4); this is consistent with Proposition S5: per event, $\Delta\phi$ carries about 53 times less information about the origin of a pair than the time difference does on this scanner, and its value lies in identifying $C_{\mathrm{QE}}$. This is the quantitative counterpart of the observation of Romanchek *et al.* that event-by-event $\Delta\phi$ discrimination is poor [4]. Third, the dynamic time-over-threshold readout produces an exponential time-walk tail, which a folded EMG describes and a Gaussian does not; without it the tail of true pairs would be counted as randoms. Fourth, $C_{\mathrm{QE}}$ is identified only when the crystal-size dilution and the unknown Compton order are modelled; both are physics inputs, and they are where the systematic error enters.

*Relevance for theranostic imaging.* Romanchek *et al.* established that QE filtering is worth pursuing for prompt-gamma and dual-emission isotopes [4]; the present model is a reconstruction that uses QE information without discarding events, models the detector effects that their study quantified, and reports uncertainty. Three uses follow for radiotheranostics. (i) For non-pure positron

emitters ($^{124}$I, $^{86}$Y, $^{89}$Zr) and post-therapy $^{90}$Y PET, where spurious coincidence backgrounds may be substantial [12–15], the same likelihood can carry an additional background component with a flat $\Delta\phi$ and its own time and LOR distributions, so that random and prompt-gamma coincidences are separated probabilistically rather than cut. In our measurement 12.8% of the events were attributed to random pairs. In study B the azimuthal mark gave no resolved image-error improvement even at 70% randoms, in the tested random-only simulations; the stronger marginal timing discrimination offers a plausible explanation, not a proof of conditional redundancy; what the hierarchical model adds there is the entanglement degree with its uncertainty, provided the image prior does not absorb random pairs, which the standard gamma-MRF prior does at high random fractions (Section IV). This is not a universal claim about azimuthal selection. In high-activity phantom studies, Makek *et al.* reported a 12–18% higher signal-to-random ratio in the coincidence-time spectrum for polarization-correlated events than for single-pixel events and estimated a potential sensitivity gain of up to 10% from combining both event classes, after delayed-window randoms subtraction [9]. That comparison is distinct from adding $\Delta\phi$ to an already timing-aware likelihood on a fixed QE-event set. These observations answer a different question from ours. We compare, for the same events, reconstructions with and without the $\Delta\phi$ mark once the time difference is modelled for every event; they compare QE-PET with standard PET, whose event sets, resolution and random fractions differ. Compton-selected events can carry fewer random pairs than single-pixel events (Makek *et al.*: a 12–18% higher signal-to-random ratio), and in their data narrowing the $\Delta\phi$ window from $\pm 45^\circ$ to $\pm 20^\circ$ raised that ratio only from 1.14 to 1.17 times that of single-pixel events [9], which agrees with the small per-event information of $\Delta\phi$ about the origin of a pair that we find. Our results therefore concern the information that $\Delta\phi$ adds within a timing-aware likelihood; this paper does not assess the image signal-to-background or signal-to-noise ratio of QE-PET relative to standard PET, which depends on the detector, the event selection and the randoms correction. Object scatter can overlap the prompt timing distribution, and pile-up can distort both timing and polarization marks; neither mechanism is represented by our random-only simulator. The supplied 20, 50 and 100 MBq Geant4 acquisitions are reserved for later validation and are not analysed here. The better $\Delta\phi$ resolution of CZT detectors [4] raises the information per event and is a further case. (ii) Posterior standard deviation maps and credible intervals are the kind of output that dosimetry and treatment decisions need [10, 11], but ours describe dispersion under the working model and undercover in simulation (Section S15); they require calibration and validation before such use. (iii) If $C_{\mathrm{QE}}$ proves to be a hypoxia biomarker [1], the idealized count rule (12) gives a statistical precision benchmark: about 4,700 true QE-PET events per region for a standard deviation of 0.1 on this scanner, fewer with detectors whose finer pixels raise $\kappa_i$.

*What it does not establish.* The system matrix is a ray-sampled path-length model without attenuation, positron range, crystal penetration or detection-efficiency normalization; the randoms LOR model is a singles product; and the ordering prior uses a power-law photoabsorption term rather than tabulated cross sections. The dilution factors are fixed inputs computed for uniform interaction depth: by Remark S1 an error in $\kappa$ passes one-to-one into $C_{\mathrm{QE}}$, so the absolute $C_{\mathrm{QE}}$ of the measurement is a detector-model-dependent estimate (Table S2), and a calibration model with uncertain $\kappa$, informed by independent detector measurements or Geant4 simulations with entangled-photon physics [8, 41], is needed before $C_{\mathrm{QE}}$ can be compared across scanners. The absolute scale of $C_{\mathrm{QE}}$ is the least certain output (Proposition S6). Its main bias came from the acceptance correction of the first specification: estimated by event mixing, the acceptance moment added modulation that does not depend on $C_{\mathrm{QE}}$, which overestimated $C_{\mathrm{QE}} = 0.867$ by about 0.06 on our simulator and compressed the range on Geant4 data (Section V). With flat acceptance and $\gamma = 9$ the estimates were proportional to the truth on Geant4, and one analyzing-power scale fitted on one set of Geant4 data recovered held-out data sets with $C_{\mathrm{QE}} = 1/2$, 0.867 and 1 to within 0.017. The single-side

Monte Carlo conditions the acceptance on the geometry of each event and removed the position-dependent offset on our simulator, but its simplified photon transport over-corrects Geant4 data, so the scanner analysis still relies on a calibration made with an on-axis source; the dilution error also depends on the obliquity of the line of response (Section III), so a single scale holds only when calibration and measurement share the geometry. A blind test with a point source 5 mm off axis and settings fixed beforehand (Section S17) recovered $C_{\mathrm{QE}} = 1$ within its tolerance (0.990) but read 0.035 for $C_{\mathrm{QE}} = 0$, slightly above it, so its pre-specified criterion was narrowly not met; separable runs off axis and other source positions remain to be tested. The Geant4-rescaled measurement (1.05 [1.02, 1.08]) instead diagnoses an unresolved response discrepancy. The Geant4 and measured event yields, recorded hit order and energy scale differ (Section V). With the true Compton order, the Geant4 estimates for $C_{\mathrm{QE}} = 1$ and $1/2$ kept their ratio (0.48) but fell by 11–13%, so the ordering prior partly offsets the attenuation of the detector response; true-order data of the scanner itself do not exist. A paired XAD-4/aqueous-solution comparison could reduce common systematic errors, but different source geometry, radionuclides, energy spectra and count rates can prevent cancellation. The XAD-4 experiment of Moskal *et al.* [42] motivates this test, not a fixed calibration truth. The likelihood has no object-scatter or prompt-gamma component (Section III); for patients, where first in-human QE-PET reported random and scatter fractions of 30.6% and 32.7% [2], separate components with their own timing, LOR and polarization laws are required. The mixed-population model assumes the segmentation is known; the effect of segmentation error is untested. The standard prior ($\nu = \delta/2$, $\delta = 4$), whose $\delta$ was chosen by a sensitivity analysis on one simulated data set, is kept as a diagnostic comparison in studies A–C; the floor-free prior is the primary estimator in study A (Section S15), studies B and C and the Geant4 and measured fits. Its voxel factor acts like pseudo-counts in every voxel, so the model inflates the activity scale, attributes some random pairs that cross the field of view to the image and underestimates the random fraction; the floor-free member selected by cross-validation substantially reduces this activity-scale and random-fraction bias, but over-recovers contrast, gives a noisier background, overestimates $C_{\mathrm{QE}}$ at high random fractions and has undercovering intervals (Sections III-F, IV and S15); on the Geant4 calibration set it estimated a random fraction of 9.2% against a true 9.7%. The cross-validation was run on three simulated data sets, one per random fraction; its replicate behaviour, a hyperprior on $\delta$ [43], and floors that adapt to a pilot image are next steps. The simulations use a simplified event simulator that shares several approximations of the model; the Geant4 runs with entangled-photon physics and the true Compton order test the analysis of a simulated scanner, not of the real one, and no prompt-gamma isotope and no in-vivo data were measured.

*Next steps.* Simulate theranostic emitters with prompt gammas and high random fractions on this scanner and on CZT geometries; extend the region-level model to a voxel-level $C_{\mathrm{QE}}$ map with a spatial prior on $\operatorname{logit} C_j$, keeping in mind that the predicted differences between tissues (0.784–0.890) and with oxygenation (below 0.03) [1] require, by the count rule (12) with $\mathbb{E}m^2 = 0.043$, about $5 \times 10^4$ true events per region to separate tissue types ($\sigma_C \approx 0.03$) and more than $10^6$ for the largest predicted oxygenation effect ($\sigma_C \lesssim 0.005$); and apply the method to the mouse data of the Tokyo group once their energy calibration is complete.



\end{document}